\documentclass[aps,prd,amssymb,amsmath,amsfonts,superscriptaddress,nofootinbib,eqsecnum,reprint,showpacs,longbibliography]{revtex4-2}
\usepackage{graphicx}
\usepackage{bm}
\usepackage{color}
\usepackage{commath}
\usepackage{dcolumn}
\usepackage{xcolor}
\usepackage{orcidlink}
\usepackage{hyperref}
\usepackage{cleveref}
\usepackage{orcidlink}
\usepackage{tensor}
\usepackage{acronym}

\newcommand{\iu}{\mathrm{i}\mkern1mu}

\begin{document}
\newacro{adm}[ADM]{Arnowitt-Deser-Misner}
\newacro{bbh}[BBH]{binary black hole}
\newacroplural{bbh}[BBHs]{binary black holes}
\newacro{bh}[BH]{black hole}
\newacroplural{bh}[BHs]{black holes}
\newacro{bhns}[BHNS]{black hole-neutron star}
\newacro{bhpt}[BHPT]{black hole perturbation theory}
\newacro{bns}[BNS]{binary neutron star}
\newacro{bf}[BF]{Bayes factor}
\newacro{cbc}[CBC]{compact binary coalescence}
\newacro{ce}[CE]{Cosmic Explorer}
\newacro{da}[DA]{data analysis}
\newacro{et}[ET]{Einstein Telescope}
\newacro{eob}[EOB]{Effective-One-Body}
\newacro{eom}[EOM]{equations of motion}
\newacro{fd}[FD]{frequency domain}
\newacro{fft}[FFT]{Fast Fourier transform}
\newacro{gw}[GW]{gravitational wave}
\newacroplural{gw}[GWs]{gravitational waves}
\newacro{gr}[GR]{general relativity}
\newacro{grb}[GRB]{gamma-ray burst}
\newacro{grhd}[GRHD]{general-relativistic hydrodynamics}
\newacro{gwosc}[GWOSC]{Gravitational Wave Open Science Center}
\newacro{gwtc1}[GWTC-1]{the first gravitational-wave transients catalog}
\newacro{gsf}[GSF]{Gravitational Self Force}
\newacro{hm}[HM]{Higher mode}
\newacroplural{hm}[HMs]{Higher modes}
\newacro{ifo}[IFO]{interferometer}
\newacro{imr}[IMR]{inspiral-merger-ringdown}
\newacro{im}[IMR]{inspiral-to-merger}
\newacro{kagra}[KAGRA]{Kamioka Gravitational Wave Detector}
\newacro{ligo}[LIGO]{Laser Interferometer Gravitational-Wave Observatory}
\newacro{lisa}[LISA]{Laser Interferometer Space Antenna}
\newacro{lr}[LR]{Light Ring}
\newacro{lso}[LSO]{Last Stable Orbit}
\newacro{lvc}[LVC]{LIGO-Virgo Collaboration}
\newacro{lvk}[LVK]{LIGO-Virgo-KAGRA}
\newacro{lo}[LO]{leading order}
\newacro{ns}[NS]{neutron star}
\newacroplural{ns}[NSs]{neutron stars}
\newacro{nr}[NR]{numerical relativity}
\newacro{nqc}[NQC]{next-to-quasicircular}
\newacro{nlo}[NLO]{next-to-leading order}
\newacro{nnlo}[NNLO]{next-to-next-to-leading order}
\newacro{n3lo}[N3LO]{next-to-next-to-next-to-leading order}
\newacro{n4lo}[N3LO]{next-to-next-to-next-to-next-to-leading order}
\newacro{ode}[ODE]{Ordinary Differential Equation}
\newacroplural{ode}[ODEs]{Ordinary Differential Equations}
\newacro{pn}[PN]{post-Newtonian}
\newacro{pm}[PM]{post-Minkowskian}
\newacro{pe}[PE]{parameter estimation}
\newacro{psd}[PSD]{power spectral density}
\newacroplural{psd}[PSD]{power spectral densities}
\newacro{pa}[PA]{post-adiabatic}
\newacro{qnm}[QNM]{quasi-normal mode}
\newacro{qc}[QC]{quasi-circular}
\newacro{snr}[SNR]{signal-to-noise ratio}
\newacro{spa}[SPA]{stationary-phase approximation}
\newacro{sxs}[SXS]{Simulating eXtreme Spacetimes}
\newacro{td}[TD]{time domain}
\newacro{ng}[NG]{Nect Generation}
\newacro{dcs}[dCS]{dynamical Chern-Simons}
\newacro{bgr}[beyond-GR]{beyond-\ac{gr}}
\newacro{spec}[SpEC]{Spectral Einstein Code}
\newacro{edgb}[EdGB]{Einstein-dilaton-Gauss-Bonnet}
\newacro{emri}[EMRI]{extreme mass-ratio inspiral}
\newacro{gwtc}[GWTC]{Gravitational-Wave Transient Catalog}
\newacro{far}[FAR]{false alarm rate}
\newacro{ci}[CI]{credible interval}
\newacro{bs}[BS]{boson star}
\newacro{rr}[RR]{radiation reaction}
\newacro{com}[COM]{center-of-mass}

\title{Adiabatic tidal effects for generic orbits in the effective-one-body formalism}
\author{Tamanna Jain}%
 \email{tj317@cam.ac.uk}
\affiliation{%
 Department of Applied Mathematics and Theoretical Physics,University of Cambridge, Wilberforce Road CB3 0WA Cambridge, United Kingdom
}%
\affiliation{%
LPENS, Département de physique, Ecole normale supérieure, Université PSL, Sorbonne Université, Université Paris Cité, CNRS, 75005 Paris
}%
\author{Rossella Gamba}
\email{rgamba@berkeley.edu}
\affiliation{Department of Physics, University of California, Berkeley, CA 94720, USA}
\date{\today}

\begin{abstract}
        Although binaries containing neutron stars are usually studied along quasicircular orbits, eccentricity effects could play a significant role in future gravitational wave detections. Within the effective-one-body (EOB) formalism, the tidal radiation-reaction force and waveform have so far been restricted to quasicircular orbits. We derive the radiation reaction force to generic (bound and unbound) orbits in minimal gauge and waveform modes for nonspinning binaries in the tidal sector, up to 2PN order and 1PN order, respectively. We implement the resulting noncircular tidal corrections, up to 1PN order, in the \texttt{TEOBResumS-Dal\'i} model, and compare it with numerical-relativity simulations of binary neutron stars and of an eccentric black hole–neutron star binary. Our tidal models agree well with the simulations, and much better than the corresponding binary black hole, while the explicit noncircular tidal terms have only a small effect on the waveforms. {Finally, we find that eccentricities $e \gtrsim 0.5$ at 10~Hz make tidal effects noticeably easier to detect with ET and CE, decreasing the critical signal-to-noise ratio by about 50--75\% at $e = 0.8$.}
\end{abstract}

\maketitle
\acresetall
\section{Introduction}
\label{sec:intro}

The first detection of \acp{gw} by the \ac{lvk} collaboration~\cite{LIGOScientific:2016aoc} opened the possibility of studying the dynamics of compact binaries in the strong-gravity regime. 
Over the past decade, the number of observations from the \ac{lvk}~\cite{LIGOScientific:2014pky,  VIRGO:2014yos, KAGRA:2020tym} has grown into the hundreds~\cite{LIGOScientific:2026wfs, LIGOScientific:2026sit}, and next generation detectors, such as the \ac{et}~\cite{Maggiore:2019uih} and the \ac{ce}~\cite{Evans:2021gyd}, 
are expected to increase these figures dramatically.

Extracting the physical information contained in these signals relies on accurate waveform templates, against which the detector data are matched-filtered. Among the semi-analytical approaches used to construct such templates, the \ac{eob} formalism~\cite{Buonanno:1998gg,Buonanno:2000ef} plays a crucial role. The main idea of \ac{eob} is to resum the \ac{pn} description of the two-body dynamics and of the emitted radiation, and complement it with information from \ac{nr} simulations, thereby providing accurate waveforms up to merger.

For binaries containing \acp{ns}, the waveform also depends on the internal structure of the stars through tidal interactions. The leading tidal effects enter the dynamics at 5PN order and are described by the tidal polarizabilities of the two bodies~\cite{Flanagan:2007ix, Binnington:2009bb, Damour:2009wj}. Within the \ac{eob} formalism, adiabatic and dynamical tidal effects are included in the \ac{eob} potentials~\cite{Bini:2012gu, Vines:2010ca, Gamba:2023mww, Schulze:2026ewu, Steinhoff:2016rfi, Steinhoff:2021dsn, Yu:2025ptm} and in the waveform and flux~\cite{Damour:2012yf, Henry:2020ski, Dones:2024odv, Dietrich:2017feu, Yu:2025ptm}. However, the \ac{eob} description of the tidal \ac{rr} force and waveform has so far been limited to quasicircular orbits.

While most systems containing at least one \ac{ns} are expected to circularize efficiently before reaching the low-frequency end of the \ac{lvk} sensitivity band, binaries formed dynamically could retain a significant eccentricity~\cite{Lee:2009ca,Samsing:2013kua}. Recently, a nonzero eccentricity has been claimed for the \ac{bhns} event GW200105~\cite{LIGOScientific:2021qlt} by several analyses~\cite{Morras:2025xfu, Planas:2025plq, Kacanja:2025kpr, Jan:2025fps}. Although the Bayes factors of these analyses only weakly favor the eccentric scenario over the quasicircular one, follow-up studies have shown that hierarchical triples in field binaries could form systems retaining a measurable eccentricity close to merger~\cite{Stegmann:2025clo}, and that the \ac{lvk} detectors might be able to measure eccentricities as low as $\mathcal{O}(0.01)$ at 10~Hz for systems with similar properties~\cite{Romero-Shaw:2025otx}. Eccentricity effects could therefore play a significant role in future \ac{gw} detections.

For point-particle dynamics, the \ac{eob} \ac{rr} force and waveform have already been extended to generic orbits~\cite{Bini:2012ji,Placidi:2021rkh,Gamboa:2024imd}, and are implemented in the two state-of-the-art \ac{eob} models, \texttt{TEOBResumS-Dal\'i}~\cite{Nagar:2024dzj} and \texttt{SEOBNR}~\cite{Gamboa:2024hli, Gamboa:2026jht, Gamboa:2026ybr}. By contrast, in the tidal sector, the energy and angular-momentum fluxes and the waveform modes along quasi-elliptic orbits have only recently been computed~\cite{Henry:2026bqh}, and only in harmonic coordinates.

The aim of this paper is to extend, within the \ac{eob} formalism, the tidal \ac{rr} force and waveform from quasicircular to generic orbits. Our derivation proceeds in four steps: (i) we include the 2PN correction to the tidal Lagrangian pointed out in the erratum to Ref.~\cite{Henry:2020ski}, and derive the corresponding ordinary Hamiltonian (Sec.~\ref{sec:lag_ham}); (ii) we construct the canonical transformation from \ac{adm}-like to \ac{eob} coordinates for the tidal sector, up to 2PN order (Sec.~\ref{sec:trafo}); (iii) using this transformation, we express the tidal fluxes of Ref.~\cite{Henry:2026bqh} in \ac{eob} coordinates, and derive the tidal \ac{rr} force and Schott energy along generic orbits up to 2PN order (Sec.~\ref{sec:flx}); and (iv) we express the tidal waveform modes of the same reference in \ac{eob} coordinates (Sec.~\ref{sec:wf}). We then assess the impact of these noncircular corrections by implementing them, at leading and next-to-leading (1PN) order, in \texttt{TEOBResumS-Dal\'i} (Sec.~\ref{sec:teob}), with the tidal corrections to the waveform and flux taken either in a factorized (multiplicative) form or as additive terms. We compare the resulting waveforms with \ac{nr} simulations of \acp{bns} from the CoRe and SACRA databases and of eccentric \acp{bhns} from Ref.~\cite{Markin:2026qff}, and the scattering angles of \ac{ns} encounters with the \ac{nr} results of Ref.~\cite{Fontbute:2025vdv} (Sec.~\ref{sec:nr}). Finally, we use our model to estimate how eccentricity affects the detectability of tidal effects in GW170817-like and GW200105-like systems (Sec.~\ref{sec:detectability}).

\textit{Notation.} Unless otherwise explicitly stated, we work in geometric units, $G=c=1$. In Secs.~\ref{sec:lag_ham}--\ref{sec:flx} we sometimes leave $c$ explicit, as a bookkeeping parameter for the \ac{pn} order. We denote the masses of the two bodies by $m_1$ and $m_2$, the total mass by $M = m_1+m_2$, the reduced mass by $\mu = m_1 m_2/M$, the symmetric mass ratio by $\nu=\mu/M$, the mass ratio by $q = m_1/m_2 \geq 1$, and $\Delta = (m_1-m_2)/M$.
The tidal response of each body is described by its electric- and magnetic-type tidal polarizabilities $\mu_{1,2}^{(\ell)}$ and $\sigma_{1,2}^{(\ell)}$ (see Sec.~\ref{sec:lag_ham}), or equivalently by the dimensionless tidal deformabilities $\Lambda^{(\ell)}_{1,2}$, defined by $G\mu^{(\ell)}_{1,2} = \Lambda^{(\ell)}_{1,2}\,(G m_{1,2}/c^2)^{2\ell+1}$. Following conventions of \ac{gw} literature, with a small abuse of notation we sometimes write $\Lambda \equiv \Lambda^{(2)}$. 
The subscripts $h$, $a$ and $e$ denote quantities in harmonic, \ac{adm}-like and \ac{eob} coordinates, respectively. Unless stated otherwise, $(r, \phi, p_r, p_\phi)$ are the dimensionless \ac{eob} phase-space variables of Sec.~\ref{sec:trafo}, and $p_{r_*} = (A/B)^{1/2}\,p_r$ is the tortoise radial momentum. Eccentricities are quoted at the initial initial \ac{gw} frequency.
Finally, we decompose the waveform strain as:
\begin{equation}
    h = h_+ - i h_\times = \sum_{\ell m} {}_{-2}Y_{\ell m} h_{\ell m} \, ,
\end{equation}
where ${}_{-2}Y_{\ell m}$ are the spin-weighted spherical harmonics of spin $-2$, and $h_{\ell m}$ are the
waveform multipoles decomposed in this basis.

\section{The tidal Lagrangian: correction and ordinary Hamiltonian}
\label{sec:lag_ham}
The starting point of our analysis is the 2PN tidal-sector Lagrangian given in Eq.~(2.2) of~\cite{Henry:2020pzq}. In this section, we show how the correction to this Lagrangian propagates to the ordinary (reduced) Hamiltonian given in Eq.~(3.5) of the same work.

As clarified in the erratum to~\cite{Henry:2020ski}, the 2PN tidal Lagrangian in Eq.~(2.2) of \cite{Henry:2020pzq} is, in fact, not expressed in harmonic coordinates. The reason is that, in its derivation, the accelerations entering the \ac{pn} potential were replaced by their on-shell values; such a replacement is equivalent to a gauge transformation of the particles' positions. The erratum gives the required acceleration shift to restore the harmonic gauge [Eq.~(1) of the erratum]. Implementing this shift produces one additional 2PN tidal term. The resulting harmonic-gauge Lagrangian in the \ac{com} frame reads
\begin{align}
\label{eq:correctL}
    \frac{L_{\rm harm}}{\mu} = & L^{\rm HFB}_{\rm harm} + \frac{6G^2 M (\Delta {\mu}_- ^{(2)} +{\mu}_+^{(2)})}{c^4r_h^6}\left(\frac{ G^2 M^2 }{r_h^2}+\frac{7 G M\dot{r}_h^2}{r_h}\right.
    \nonumber\\
    &\left.-\frac{G M v_h^2 }{r_h}\right)~,
\end{align}
where $r_h$ is the radial separation, $\dot{r}_h$ the radial velocity, and $v_h$ the relative velocity in harmonic coordinates, while $L^{\rm HFB}_{\rm harm}$ is the Lagrangian given in Eq.~(5.4) of~\cite{Henry:2019xhg}. Here, $\mu^{(2)}_\pm$ is defined as a combination of the tidal polarizabilities $\mu_{1,2}^{(\ell)}$,
\begin{align}
    \mu^{(\ell)}_{\pm} = \frac{1}{2}\left(\frac{m_2}{m_1}\, \mu_1^{(\ell)} \pm \frac{m_1}{m_2}\, \mu_2^{(\ell)}\right)~.
\end{align}

We now obtain the effect of this correction on the \ac{adm}-like (ordinary) Hamiltonian. This is done in two steps: (i) the \ac{adm}-like Lagrangian is obtained from the harmonic-coordinate one by the standard order-reduction procedure, i.e. by using a contact
transformation; and (ii) the ordinary Hamiltonian then follows from a Legendre transformation. 

Both steps are simple for the term of interest. Indeed, the correction term in Eq.~\eqref{eq:correctL} is at 2PN order in the tidal sector and does not depend on accelerations, so that the correction to the ordinary
Lagrangian coincides with the one displayed there. Since the latter is at 2PN order, the highest PN order considered here, it enters the Hamiltonian simply with the opposite sign. Relative to Eq.~(3.5) of~\cite{Henry:2020pzq}, the Hamiltonian in the \ac{com} frame therefore becomes
\begin{align}
\label{eq:correctHADM}
    H_{\rm ADM} = & H_{\rm ADM}^{\rm HFB} - \frac{6G^2 \mu M (\Delta {\mu}_-^{(2)} +{\mu}_+^{(2)})}{c^4r_a^6}\left(\frac{ G^2 M^2 }{r_a^2}\right.
    \nonumber\\
    &\left.+\frac{7 G Mp_{r,a}^2}{\mu^2~r_a}-\frac{G M p_{a}^2 }{\mu^2~r_a}\right)~,
\end{align}
where $r_a$ is the radial separation, $p_{r,a}$ the radial momentum, and $p_{a}$ the total momentum in \ac{adm}-like coordinates, $H_{\rm ADM}^{\rm HFB}$ is the \ac{adm}-like Hamiltonian in the \ac{com} frame given in Eq.~(3.5) of~\cite{Henry:2020pzq}. The explicit expression of $H_{\rm ADM}$ is given as a Mathematica expression in the Supplemental Material. 

\section{Canonical transformation from ADM to EOB coordinates}
\label{sec:trafo}
In this section, we construct the canonical transformation relating the \ac{adm}-like coordinates of Sec.~\ref{sec:lag_ham} to the \ac{eob} ones, and use it to obtain the \ac{eob} Hamiltonian for the tidal sector up to 2PN order, starting from the \ac{adm}-like Hamiltonian of Eq.~\eqref{eq:correctHADM}. The primary motivation for constructing this map is the following. Our ultimate aim is to derive, for tidal interactions, the \ac{rr} force along generic orbits (and hence the waveform) in \ac{eob} coordinates, whereas the energy and angular-momentum fluxes of~\cite{Henry:2026bqh}, from which we start, are given in harmonic coordinates. Once the map from \ac{adm}-like to \ac{eob} coordinates is known, it can be combined with the transformation from harmonic to \ac{adm}-like coordinates obtained in Sec.~\ref{sec:lag_ham}, thereby allowing one to construct the \ac{rr} force directly in \ac{eob} coordinates.

\subsection{Structure of the canonical transformation}
We relate the phase space variables $(q_a, p_a)$ of the real two-body (\ac{adm}-like) Hamiltonian to the \ac{eob} ones, $(q_e, p_e)$, by a general canonical transformation. The latter is defined by a generating function $\mathcal{G}(r_a, p_e)$, which we expand as a \ac{pn} series in powers of $1/c^2$. We start from the 2PN-accurate point-particle canonical transformation, $\mathcal{G}^{\rm pp}$, in \ac{gr}~\cite{Buonanno:1998gg}, and augment it with the tidal contributions up to relative 2PN order. 

The most general structure of the generating function that we consider, which is sufficient to capture all tidal effects up to 2PN order, is 
\begin{align}
\label{eq:gen}
    \frac{\mathcal{G}}{\mu M} &= \frac{\mathcal{G}^{\rm pp}}{\mu M} + \hat{r}_a p_{r,e} \Bigg[  \frac{1}{c^{2}}\left(\frac{a_1}{\hat{r}_a^6} + \frac{b_1 \mathcal{P}^2}{\hat{r}_a^5} + \frac{c_1 \hat{p}_{r,e}^2}{\hat{r}_a^5}\right)  + \frac{1}{c^{4}}\left(\frac{d_1}{\hat{r}_a^7} 
    \right.
    \nonumber\\
    &\left.+ \frac{e_1 \mathcal{P}^2}{\hat{r}_a^6} + \frac{f_1 \hat{p}_{r,e}^2}{\hat{r}_a^6}+ \frac{g_1 \mathcal{P}^4}{\hat{r}_a^5} + \frac{h_1 \hat{p}_{r,e}^2 \mathcal{P}^2}{\hat{r}_a^5} + \frac{j_1 \hat{p}_{r,e}^4}{\hat{r}_a^5} \right)\Bigg],
\end{align}
where $\mathcal{P}^2 = \hat{p}_{r,e}^2 + \hat{p}_{\phi,e}^2/\hat{r}_a^2$, and where $a_1, b_1, \dots, j_1$ are unknown dimensionless coefficients, which may depend on the symmetric mass ratio $\nu$ and on the tidal deformability parameters. Here and below, a ``~$\hat{}$~" denotes the dimensionless variables,
\begin{align}
    \hat{r}_{a/e} = \frac{r_{a/e}}{G M}~,\quad \hat{p}_{r, a/e} =  \frac{p_{r,a/e}}{\mu}~,\quad \hat{p}_{\phi, a/e} =  \frac{p_{\phi,a/e}}{G \mu M}~.
\end{align}

The canonical transformation generated by $\mathcal{G}$ reads,
\begin{align}
    \hat{r}_{e} &= \hat{r}_a + \frac{\partial \mathcal{G}}{\partial \hat{p}_{r,e}},\quad
    \hat{p}_{r,a} = \hat{p}_{r,e} + \frac{\partial \mathcal{G}}{\partial \hat{r}_a},\quad\nonumber \\
    \phi_{e} &= \phi_a + \frac{\partial \mathcal{G}}{\partial \hat{p}_{\phi,e}},\quad \hat{p}_{\phi,a} = \hat{p}_{\phi, e} + \frac{\partial \mathcal{G}}{\partial \phi_a}. \label{eq:pphitrans}
\end{align}

Note that, for the non-spinning binaries, the generating function does not depend on the $\phi$, so that $\hat{p}_{\phi,a} = \hat{p}_{\phi,e}$, i.e. the angular momentum is left unchanged by the transformation. In the next subsection, we shall use the Eqs.~\eqref{eq:pphitrans} to express both the real and the effective
Hamiltonian in the intermediate coordinates $(q_a, p_e)$, in order to match the two Hamiltonians.

We shall henceforth work only with dimensionless variables and, for simplicity, drop the ``~$\hat{}$~".

\subsection{\ac{eob} Hamiltonian with tidal interactions}
\label{sec:eob_ham}
Within the \ac{eob} approach, the real two-body (ordinary) Hamiltonian ($\hat{H}_{\rm real}$) is related to the effective Hamiltonian by the energy map~\cite{Buonanno:1998gg},
\begin{align}
\label{eq:match}
    \hat{H}_{\rm real} = \frac{H_{\rm real}}{\mu}= \frac{1}{\nu} \sqrt{1 + 2\nu\left(\frac{H_{\rm eff}}{\mu} - 1\right)},
\end{align}
where $\hat{H}_{\rm eff}\equiv H_{\rm eff}/{\mu}$. The effective Hamiltonian describes the motion of a test particle in a deformed Schwarzschild-like metric. Explicitly,
\begin{align}
\label{eq:HEOB}
    \hat{H}_{\rm eff} = \sqrt{A(r_e) \left(1 + \frac{p_{r,e}^2}{B(r_e) c^2} + \frac{p_{\phi, e}^2}{r_e^2 c^2} + Q(r_e, p_e)\right)}.
\end{align}
Here, $(r_e, p_e)$ denote the canonical variables in \ac{eob} coordinates, while ($A(r_e)$, $B(r_e)$, $Q$) are the three \ac{eob} potentials. The Finsler potential $Q$ encodes the higher-order momentum dependence of the mass-shell condition, beyond the geodesic approximation. Following~\cite{Damour:2000we}, we work in the $p_r$ gauge, in which $Q$ depends on momenta only through the radial momentum, so that it vanishes along circular orbits. In this gauge, the three \ac{eob} potentials, augmented with tidal corrections up to 2PN order are,
\begin{align}
    A(r_e) &= 1 - \frac{2}{c^2 r_e} + \frac{2\nu}{c^6 r_e^3}
    + \frac{\alpha_5}{c^2r_e^6} + \frac{\alpha_6}{c^4r_e^7} + \frac{\alpha_7}{c^6r_e^8},\\
    B(r_e) &= 1 + \frac{2}{c^2 r_e} + \frac{2(2-3\nu)}{c^4r_e^2 }
    + \frac{\beta_4}{r_e^5} + \frac{\beta_5}{c^2r_e^6} + \frac{\beta_6}{c^4r_e^7},\\
    Q(r_e, p_{r,e})&= q_1\frac{p_{r,e}^{12}}{c^6 r_e^2} + q_2\frac{p_{r,e}^{10}}{c^6r_e^3}+ q_3\frac{p_{r,e}^8}{c^6r_e^4} + q_4\frac{p_{r,e}^6}{c^6r_e^5} + q_5\frac{p_{r,e}^4}{c^6r_e^6},
\end{align}
where $\alpha_i$, $\beta_i$ and $q_i$ are dimensionless constants dependent on $\nu$ and on the tidal deformability parameters. Note that, with a slight abuse of notation, we have factored out the overall $1/c^{10}$ of the leading (5PN) tidal order, so as to express the tidal terms in relative \ac{pn} order.

We now compute the tidal contributions $(\alpha_i, \beta_i, q_i)$ to the \ac{eob} potentials up to 2PN order by matching the real and effective Hamiltonians through Eq.~\eqref{eq:match}. The matching proceeds as follows. Our two inputs are (i) the \ac{adm}-like Hamiltonian $H_{\rm ADM}(r_a, p_a)$, which includes the corrected 2PN tidal term of Eq.~\eqref{eq:correctHADM}; and (ii) the \ac{eob} Hamiltonian~\eqref{eq:HEOB}. Using the canonical transformation~\eqref{eq:pphitrans}, we express both of them in the intermediate coordinates $(r_a, p_e)$. We then match the transformed $H_{\rm ADM}(r_a, p_e)$ to the \ac{pn} expansion of $\hat{H}_{\rm real}$, obtained from Eq.~\eqref{eq:match} with $\hat{H}_{\rm eff}(r_a, p_e)$. Solving order by order yields a unique solution for $\alpha_i$, $\beta_i$, $q_i$ and for the generating-function coefficients $a_1, \dots, j_1$ up to 2PN order in the tidal sector.

The coefficients of the generating function are found to be
\begin{align}
    a_1 &= -\frac{3}{4}\left[5\Delta\bar{\mu}^{(2)}_- +(8\nu-3)\bar{\mu}^{(2)}_+ -32 \bar{\sigma}^{(2)}_+\right], ~ b_1=0, ~ c_1=0, \nonumber\\
    d_1 & = \frac{1}{16} \left[(573-150 \nu ) \Delta \bar{\mu}^{(2)}_- + \left(84 \nu ^2-662 \nu +237\right) \bar{\mu}^{(2)}_+ \right.
    \nonumber\\ 
    &\left.+ 544 \Delta \bar{\sigma}^{(2)}_- - 32 (42 \nu +31) \bar{\sigma}^{(2)}_+ \right],
    \nonumber\\
    e_1& =\frac{3}{16} \left[(23-22 \nu ) \Delta \bar{\mu}^{(2)}_-  + \left(71-58\nu-32 \nu ^2\right) \bar{\mu}^{(2)}_+ 
    \right. 
    \nonumber\\
    &\left.+ 32 \Delta  \bar{\sigma}^{(2)}_- +32 (2 \nu +5) \bar{\sigma}^{(2)}_+\right],\nonumber\\
    f_1& = \left(6 \nu -\frac{27}{8}\right) \Delta \bar{\mu}^{(2)}_- + \left(\frac{69}{8}-6 \nu ^2\right) \bar{\mu}^{(2)}_+ -6 \Delta \bar{\sigma}^{(2)}_-  
    \nonumber\\
    & +(8 \nu +26) \bar{\sigma}^{(2)}_+, \nonumber\\
    j_1&=0, \quad g_1=0, \quad h_1=0~,
    \label{eq:gensol}
\end{align}
where 
\begin{align}
    \bar{\mu}^{(\ell)} _{\pm} &= \left(\frac{c^2}{G M} \right)^{2\ell+1} G{\mu}^{(\ell)} _{\pm}~, \\
    \bar{\sigma}^{(\ell)} _{\pm} &= \left(\frac{c^2}{G M} \right)^{2\ell+1} G{\sigma}^{(\ell)} _{\pm}~,\\
    \sigma^{(\ell)}_{\pm} &=\frac{1}{2}\left(\frac{m_2}{m_1}\, \sigma_1^{(\ell)} \pm \frac{m_1}{m_2}\, \sigma_2^{(\ell)}\right)~.
\end{align}

When expressed in terms of the standard tidal parameters $\kappa^{T}_{\ell}$, the resulting metric coefficients $\alpha_i$, $\beta_i$, and $q_i$ reproduce the results known in the literature for the tidal \ac{eob} potentials up to 2PN order~\cite{Damour:2009wj,Bini:2012gu,Schulze:2026ewu}. Notably, all coefficients in the general ansatz for $Q$ vanish except $q_5$. This agreement provides a consistency check both of the corrected ordinary Lagrangian (and hence Hamiltonian) of Sec.~\ref{sec:lag_ham} and of the canonical transformation between \ac{adm}-like and \ac{eob} coordinates.

\section{Tidal radiation reaction and waveform for generic orbits}
\label{sec:flx}
The previous sections dealt with the conservative part of the dynamics: the \ac{eob} Hamiltonian $\hat{H}_{\rm real}$ of Eq.~\eqref{eq:match} (hereafter simply denoted by $H$) describes the conservative dynamics of binary systems along generic orbits, both bound and unbound. By contrast, the current \ac{eob} description of the dissipative part of the tidal sector, namely the \ac{rr} force and the emitted waveform, is limited to quasicircular orbits. The main aim of our study is to extend the \ac{rr} force and the waveform to general orbits, for nonspinning, tidally interacting compact objects.

Various approaches have been developed in \ac{gr} to model gravitational \ac{rr}. 
Here, we adopt the \textit{balance} framework of~\cite{Iyer:1993xi,Iyer:1995rn}, in which the losses of energy and angular momentum of the binary system are related to the corresponding fluxes of gravitational radiation at infinity.
For nonprecessing (planar) motion, Hamilton's equations take the form
\begin{align}
\label{eq:Heq}
\dot{r} &= \frac{\partial {H}}{\partial p_r}~,\quad 
\dot{p} _r= -\frac{\partial {H}}{\partial r} + \mathcal{F}_r~,\nonumber\\
\dot{\phi} &= \frac{\partial {H}}{\partial p_{\phi}}~,\quad 
\dot{p} _{\phi}= -\frac{\partial {H}}{\partial \phi} + \mathcal{F}_{\phi}\,,
\end{align}
where an overdot denotes a time derivative, and where the \ac{rr} force, with components $(\mathcal{F}_r,\mathcal{F}_\phi)$~\cite{Buonanno:2000ef,Buonanno:2005xu}, has been added to the conservative equations of motion.

The components $\mathcal{F}_{\phi}$ and $\mathcal{F}_r$ are determined by computing the rate of change of energy of the system,
\begin{align}
E_{\rm {system}} = H (r,p_r, p_{\phi}) - \frac{(m_1+ m_2)}{\mu}  c^2~,
\end{align}
and of its angular momentum,
\begin{align}
J_{\rm {system}}  = p_{\phi}~,
\end{align}
using Hamilton's equations~\eqref{eq:Heq}, and by relating them to the fluxes of energy, $\Phi_E$, and of angular momentum, $\Phi_J$, carried away by \acp{gw} at infinity. However, because of the interaction of the system with the radiation field, one cannot simply equate the rates of change of the energy and of the angular momentum of the system to $-\Phi_E$ and $-\Phi_J$, respectively: one must also take into account additional contributions, called Schott terms~\cite{Schott}.

Using Eqs.~\eqref{eq:Heq}, and the fact that $H$ does not dependent on $\phi$, we get
\begin{align}
\label{eq:EandJsys}
\dot{E}_{\rm {system}}& =\dot{r}\, \mathcal{F}_{r}+\dot{\phi}\,\mathcal{F}_{\phi}~,\nonumber\\
\dot{J}_{\rm {system}}&=\mathcal{F}_{\phi}~.
\end{align}

Including the Schott contributions, the balance equations read
\begin{align}
\label{eq:EandJbalancelaw}
\dot{E}_{\rm {system}}+ \dot{E}_{\rm {Schott}}+\Phi_E&=0~,\nonumber\\
\dot{J}_{\rm {system}}+ \dot{J}_{\rm {Schott}}+\Phi_J&=0~.
\end{align}
Combining Eqs.~\eqref{eq:EandJbalancelaw} and~\eqref{eq:EandJsys} yields the equations that determine the two components of the \ac{rr} force,
\begin{align}
\label{eq:rrforceecc}
\mathcal{F}_{r}\dot{r}&=-\mathcal{F}_{\phi}\dot{\phi}- \dot{E}_{\rm {Schott}}-\Phi_E~,\nonumber\\
\mathcal{F}_{\phi}&=- \dot{J}_{\rm {Schott}}-\Phi_J~.
\end{align}

While the far-zone energy and angular-momentum fluxes are gauge invariant, the components $\mathcal{F}_{r}$ and $\mathcal{F}_{\phi}$ of the \ac{rr} force, as well as the Schott terms, can be gauge dependent. The gauge freedom in the \ac{rr} force at leading order in \ac{gr} (2.5PN) was first analyzed in~\cite{Iyer:1993xi, Iyer:1995rn}, where it was shown to be related to the freedom to perform coordinate transformations. Reference~\cite{Bini:2012ji} subsequently showed that this gauge freedom is also related to the definition of the Schott terms; in particular, one can choose a gauge in which $J_{\rm Schott}$ vanishes. This is the gauge we shall use henceforth:
\begin{align}
    J_{\rm Schott} = 0.
    \label{eq:vanishing_schott_angular_momentum}
\end{align}
With this (particularly convenient) choice, the angular-momentum balance equation directly determines the azimuthal component of the \ac{rr} force in terms of the angular-momentum flux,
\begin{align}
    {\cal F}_\phi = -\Phi_J.
    \label{eq:azimuthal_rr_force}
\end{align}

\subsection{Combined flux}
The remaining balance equation determines the radial component of the
\ac{rr} force together with the Schott energy. Substituting
Eq.~\eqref{eq:azimuthal_rr_force} into the first of Eqs.~\eqref{eq:rrforceecc},
we obtain
\begin{align}
    \dot{r}\,{\cal F}_r + \dot{E}_{\rm Schott}
    = -\Phi_{EJ},
    \label{eq:radial_balance}
\end{align}
where the combined flux is defined by
\begin{align}
    \Phi_{EJ}
    \equiv \Phi_E - \dot{\phi}\,\Phi_J.
    \label{eq:combined_flux}
\end{align}
Here, $\dot{\phi}=\partial H/\partial p_\phi$ is the \ac{eob}
orbital frequency. Note that, contrary to $\Phi_E$ and $\Phi_J$, which are invariant
fluxes, the combination $\Phi_{EJ}$ depends,
away from circular orbits, on the coordinate choice through the definition of $\dot{\phi}$.
Consequently, after transforming the harmonic-coordinate fluxes to \ac{eob}
variables, the combination in Eq.~\eqref{eq:combined_flux} must be
obtained using the \ac{eob} Hamiltonian.

Along the circular motion one has $\Phi_E=\Omega\Phi_J$, with
$\Omega=\dot{\phi}$, so the combined flux vanished:
\begin{align}
    \Phi_{EJ}^{\rm circ}=0.
\end{align}
For generic orbits, $\Phi_{EJ}$ can therefore be written as a
combination of quantities that vanish in the circular limit. A
convenient choice is
\begin{align}
    Z_1 &= p_r^2, \label{eq:Z1_def}\\
    Z_2 &= r\frac{\partial H}{\partial r}
    = -r\dot{p}_r + {\cal O}({\cal F}_r).
    \label{eq:Z2_def}
\end{align}
Since the dissipative contribution in the second equality of
Eq.~\eqref{eq:Z2_def} enters at 2.5PN order in the balance calculation, it
can consistently be neglected when computing the tidal \ac{rr} force up to 2PN order. The combined flux can thus be decomposed as
\begin{align}
    \Phi_{EJ} 
    = \Phi_1 (r,p_r,p_\phi)\, Z_1
    + \Phi_2(r,p_r,p_\phi)\, Z_2.
    \label{eq:combined_flux_decomposition}
\end{align}

The functions $\Phi_1$ and $\Phi_2$ are not
unique. Indeed, a term proportional to $Z_1 Z_2$ can be assigned either
to the first or to the second contribution in
Eq.~\eqref{eq:combined_flux_decomposition}. This ambiguity is the manifestation, at the balance-law level, of the usual \ac{rr} gauge
freedom. We fix it by adopting the minimal decomposition of~\cite{Bini:2012ji}, in which all terms containing an explicit
factor of $p_r^2$ are assigned to the $Z_1$ contribution. With this
choice, the coefficient multiplying $Z_2$ can be taken to be
independent of $p_r^2$.

Using the conservative radial equation of motion
Eq.~\eqref{eq:Z2_def}, the decomposition
Eq.~\eqref{eq:combined_flux_decomposition} can be rewritten as a sum of a total derivative term and of an additional term, namely,
\begin{align}
    \Phi_{EJ}
    = p_r\left[
        p_r \Phi_1
        + \frac{d}{dt}\left(r\Phi_2\right)
    \right]
    - \frac{d}{dt}\left(r p_r \Phi_2\right).
    \label{eq:combined_flux_by_parts}
\end{align}
Comparing the latter with the balance equation
\eqref{eq:radial_balance}, we can identify,
\begin{align}
    {\cal F}_r
    &= -\frac{p_r}{\dot{r}}
    \left[
        p_r\Phi_1
        + \frac{d}{dt}\left(r\Phi_2\right)
    \right],
    \label{eq:radial_rr_force}\\
    E_{\rm Schott}
    &= r p_r \Phi_2.
    \label{eq:tidal_schott_energy}
\end{align}
At the 2PN order accuracy, considered in this work, it is sufficient to use only the conservative equations of motion to evaluate the time derivative entering Eq.~\eqref{eq:radial_rr_force}.

Equations~\eqref{eq:azimuthal_rr_force},
\eqref{eq:radial_rr_force}, and \eqref{eq:tidal_schott_energy} constitute our
 prescription for the \ac{rr} force along generic
orbits. The resulting force is valid both for noncircular bound motion
and for unbound encounters, and reduces to the usual
flux-balanced azimuthal force in the circular limit.

\subsection{Tidal implementation}
Let us now apply the general prescription of the previous subsection to the tidal sector. We start by recalling the \ac{pn} structure of the tidal fluxes. The leading tidal contributions to the energy and angular-momentum fluxes enter at 5PN order relative to the Newtonian point-particle flux, and are followed by subleading contributions at 6PN and 7PN orders. As in Sec.~\ref{sec:eob_ham}, we display the 5PN, 6PN, and 7PN tidal terms, respectively, as the coefficients of $c^{0}$, $c^{-2}$, and $c^{-4}$.

Our inputs are the tidal fluxes derived in harmonic coordinates in~\cite{Henry:2026bqh}, together with the point-particle fluxes. We express these in terms of the \ac{eob} variables $(r_e,p_e)$ by using the point-particle coordinate transformation of~\cite{Bini:2012ji}, complemented, for the tidal dynamics, by the transformation given in Appendix~\ref{app:coordinate_transformations}.

It is convenient to work with the rescaled fluxes,
\begin{align}
     \hat{\Phi}_E =  \frac{c^5}{\nu}G\Phi_E,\quad \hat{\Phi}_J =  \frac{c^5}{\nu}\frac{\Phi_J}{M}~.
\end{align}

In \ac{eob} coordinates, and in the presence of tidal interactions, they have the following (schematic) structure:
\begin{align}
    \hat{\Phi}_E
    &= \hat{\Phi}_E^{\rm pp, 2PN} + \hat{\Phi}_E^{\rm (tid, 5{\rm PN})}
    + \frac{1}{c^{2}}\hat{\Phi}_E^{\rm (tid,6{\rm PN})}
    + \frac{1}{c^{4}}\hat{\Phi}^{\rm(tid,7{\rm PN})} \\
    \hat{\Phi}_J
    &= \hat{\Phi}_J^{\rm pp, 2PN} + \hat{\Phi}_J^{\rm (tid, 5{\rm PN})}
    + \frac{1}{c^{2}}\hat{\Phi}_J^{\rm (tid,6{\rm PN})}
    + \frac{1}{c^{4}}\hat{\Phi}_J^{\rm(tid,7{\rm PN})},
\end{align}
where $\Phi_{E,J}^{\rm (tid, n{\rm PN})}$ denotes the $n$PN tidal contribution to the corresponding flux, while $\Phi_{E,J}^{\rm pp, 2PN}$ denotes the point-particle fluxes up to 2PN order, given in Eq.~(3.30) of~\cite{Bini:2012ji}. The explicit expressions of the tidal parts of $\Phi_{E,J}$ in \ac{eob} coordinates are provided (as Mathematica expression) in the Supplemental Material. 

We then compute the combined flux
\begin{align}
    \hat{\Phi}_{EJ}
    = \hat{\Phi}_E
    - G M \frac{\partial H}{\partial p_\phi}\,
    \hat{\Phi}_J,
\end{align}
and decompose it according to
Eq.~\eqref{eq:combined_flux_decomposition}.
In doing so, the tidal terms entering the \ac{eob} potentials $A(r)$, $B(r)$, and $Q(r,p_r)$ must also be retained when expressing $Z_2$ and $\dot{r}$ up to 2PN order. Finally, Eqs.~\eqref{eq:azimuthal_rr_force}, \eqref{eq:radial_rr_force}, and \eqref{eq:tidal_schott_energy} yield the azimuthal and radial components of the \ac{rr} force, as well as the Schott energy $E_{\rm Schott}$, along generic orbits. In the limit of vanishing tidal parameters, our results reproduce the point-particle ones of~\cite{Bini:2012ji}. The tidal part is then obtained by subtracting the latter point-particle contribution from the complete \ac{rr} force and Schott energy. We display here only the leading-order and 1PN terms, which are the ones implemented in Sec.~\ref{sec:teob}; the 2PN terms are provided in the Supplemental Material. The tidal part reads
\begin{widetext}
\begin{align}
    E_{\rm Schott} = {}& -\frac{36\,p_r\,p_\phi^2}{5\,r^{10}}\Big[(\bar\mu_+ + \Delta\,\bar\mu_-)\big(9r - 5p_\phi^2\big) - 8\,\nu\,\bar\mu_+\,r\Big]  + \frac{2\,p_r}{105\,c^2\,r^{12}}\Big[\bar\mu_+\,\mathcal{E}_{\mu_+} + \Delta\,\bar\mu_-\,\mathcal{E}_{\mu_-}
   + \bar\sigma_+\,\mathcal{E}_{\sigma_+} + \Delta\,\bar\sigma_-\,\mathcal{E}_{\sigma_-}\Big]~,\\
    {\cal F}_{r}^{\rm tidal}={}& -\frac{24\,p_{r_\ast}}{5\,r^{11}}\Big[(\bar\mu_+ + \Delta\,\bar\mu_-)\Big(15\,p_\phi^4
   - 3\,p_\phi^2 r\,\big(3 + 20\,p_{r_\ast}^2 r\big) + 2\,r^2\big(7 + 10\,p_{r_\ast}^2 r\big)\Big)
   - 8\,\nu\,\bar\mu_+\, r\,\big(9\,p_\phi^2 + 2r\big)\Big] \nonumber\\
 & + \frac{2\,p_{r_\ast}}{105\,c^2\, r^{13}}\Big[\bar\mu_+\,\mathcal{F}_{\mu_+} + \Delta\,\bar\mu_-\,\mathcal{F}_{\mu_-}
   + \bar\sigma_+\,\mathcal{F}_{\sigma_+} + \Delta\,\bar\sigma_-\,\mathcal{F}_{\sigma_-}\Big],\\
   F_\phi^{\rm tidal} ={}& -\frac{12\,p_\phi}{5\,r^{11}}\Big[(\bar\mu_+ + \Delta\,\bar\mu_-)\big(15p_\phi^4+18p_\phi^2 r-17r^2-180p_\phi^2p_{r_*}^2r^2-39p_{r_*}^2r^3+120p_{r_*}^4r^4\big) +24\,\nu\,\bar\mu_+\, r\,\big(p_\phi^2+2r-3p_{r_*}^2r^2\big)\Big] \nonumber\\
&+\frac{2\,p_\phi}{105\,c^2\,r^{13}}\Big[\bar\mu_+\,\mathcal{G}_{\mu_+}+\Delta\,\bar\mu_-\,\mathcal{G}_{\mu_-}+\bar\sigma_+\,\mathcal{G}_{\sigma_+}+\Delta\,\bar\sigma_-\,\mathcal{G}_{\sigma_-}\Big],\label{eq:Fr_tidal}
\end{align}  
\end{widetext}

with
\begin{widetext}
\begin{align}
\mathcal{E}_{\mu_+} ={}& (270 - 17325\,\nu)\,p_\phi^6
 + (-21939 + 42141\,\nu - 8136\,\nu^2)\,p_\phi^4 r
 - 1890\,(1+\nu)\,p_\phi^4 p_r^2 r^2 + (28059 - 41958\,\nu - 2736\,\nu^2)\,p_\phi^2 r^2
 \nonumber\\
 &+ (-3969 + 2079\,\nu - 1512\,\nu^2)\,p_\phi^2 p_r^2 r^3  + 144\,\nu\,(1 - 4\nu)\,r^3
 + (5103 - 34965\,\nu + 48384\,\nu^2)\,p_r^2 r^4~,\nonumber\\
 \mathcal{E}_{\mu_-} ={}& (270 + 45\,\nu)\,p_\phi^6
 - (21939 + 4995\,\nu)\,p_\phi^4 r
 - 1890\,(1+\nu)\,p_\phi^4 p_r^2 r^2  + (28059 + 8694\,\nu)\,p_\phi^2 r^2
 - (3969 - 3591\,\nu)\,p_\phi^2 p_r^2 r^3\nonumber\\
 & - 1056\,\nu\, r^3
 + (5103 - 1701\,\nu)\,p_r^2 r^4~,\nonumber\\
\mathcal{E}_{\sigma_+} ={}& -26880\,\nu\,p_\phi^6 + (1120 + 87360\,\nu)\,p_\phi^4 r
 - 40320\,\nu\,p_\phi^2 r^2 - 120960\,\nu\,p_r^2 r^4~,\nonumber\\
\mathcal{E}_{\sigma_-} ={}& 1120\,p_\phi^4 r~,\nonumber\\
\mathcal{F}_{\mu_+} ={}& (-27135 + 79695\,\nu)\,p_\phi^6
 + (143529 - 126291\,\nu - 102672\,\nu^2)\,p_\phi^4 r
 + (112320 - 315000\,\nu)\,p_\phi^4 p_{r_\ast}^2 r^2 \nonumber\\
 & + (-53511 + 120684\,\nu - 190584\,\nu^2)\,p_\phi^2 r^2
 + (-384606 + 247230\,\nu + 37296\,\nu^2)\,p_\phi^2 p_{r_\ast}^2 r^3 \nonumber\\
 & + (-50760 + 7560\,\nu)\,p_\phi^2 p_{r_\ast}^4 r^4
 + (9933 - 130725\,\nu + 146880\,\nu^2)\,r^3  + (61020 - 292284\,\nu + 368928\,\nu^2)\,p_{r_\ast}^2 r^4\nonumber\\
 &
 + (27000 + 9000\,\nu)\,p_{r_\ast}^4 r^5~,\nonumber\\
 \end{align}
\end{widetext}

\begin{widetext}
\begin{align}
\mathcal{F}_{\mu_-} ={}& -(27135 + 38385\,\nu)\,p_\phi^6
 + (143529 + 85833\,\nu)\,p_\phi^4 r
 + (112320 + 157320\,\nu)\,p_\phi^4 p_{r_\ast}^2 r^2 - (53511 + 36348\,\nu)\,p_\phi^2 r^2
 \nonumber\\
 & - (384606 + 227250\,\nu)\,p_\phi^2 p_{r_\ast}^2 r^3
 - (50760 + 70200\,\nu)\,p_\phi^2 p_{r_\ast}^4 r^4  + (9933 + 3375\,\nu)\,r^3  + (61020 + 10980\,\nu)\,p_{r_\ast}^2 r^4 \nonumber\\
 & + (27000 + 17640\,\nu)\,p_{r_\ast}^4 r^5~,\nonumber\\
\mathcal{F}_{\sigma_+} ={}& 208320\,\nu\,p_\phi^6
 + (42560 - 325248\,\nu)\,p_\phi^4 r
 - 833280\,\nu\,p_\phi^4 p_{r_\ast}^2 r^2
 + (-30464 + 763392\,\nu)\,p_\phi^2 r^2  + (-53760 + 877632\,\nu)\,p_\phi^2 p_{r_\ast}^2 r^3
 \nonumber\\
 &+ 161280\,\nu\,p_\phi^2 p_{r_\ast}^4 r^4
 - 368928\,\nu\, r^3
 - 967680\,\nu\, p_{r_\ast}^2 r^4~,\nonumber\\
\mathcal{F}_{\sigma_-} ={}& 42560\,p_\phi^4 r - 30464\,p_\phi^2 r^2 - 53760\,p_\phi^2 p_{r_\ast}^2 r^3~,\\
\mathcal{G}_{\mu_+} ={}& (17325\nu-270)\,p_\phi^6+(15369+654\nu+8136\nu^2)\,p_\phi^4 r+(36045-281925\nu)\,p_\phi^4p_{r_*}^2r^2+(23328-18459\nu+37728\nu^2)\,p_\phi^2r^2 \nonumber\\
&+(-141021+19575\nu+17712\nu^2)\,p_\phi^2p_{r_*}^2r^3 +(-131220+296100\nu)\,p_\phi^2p_{r_*}^4r^4+(-15147+58896\nu-16488\nu^2)\,r^3 \nonumber\\
&+(-51327-22356\nu+48348\nu^2)\,p_{r_*}^2r^4+(86265-52299\nu-50904\nu^2)\,p_{r_*}^4r^5+(50760-7560\nu)\,p_{r_*}^6r^6, \nonumber\\
\mathcal{G}_{\mu_-} ={}& -(270+45\nu)\,p_\phi^6+(15369+21780\nu)\,p_\phi^4 r+(36045+44595\nu)\,p_\phi^4p_{r_*}^2r^2+(23328-23541\nu)\,p_\phi^2r^2 \nonumber\\
&-(141021+82701\nu)\,p_\phi^2p_{r_*}^2r^3-(131220+176220\nu)\,p_\phi^2p_{r_*}^4r^4-(15147+3444\nu)\,r^3 -(51327-16716\nu)\,p_{r_*}^2r^4\nonumber\\
&+(86265-10611\nu)\,p_{r_*}^4r^5+(50760+70200\nu)\,p_{r_*}^6r^6, \nonumber\\
\mathcal{G}_{\sigma_+} ={}& 26880\nu\,p_\phi^6+(2240-20160\nu)\,p_\phi^4 r-530880\nu\,p_\phi^4p_{r_*}^2r^2-(2016+65856\nu)\,p_\phi^2r^2 +(-10080+36288\nu)\,p_\phi^2p_{r_*}^2r^3\nonumber\\
&+833280\nu\,p_\phi^2p_{r_*}^4r^4-1344\nu\,r^3+153888\nu\,p_{r_*}^2r^4+36288\nu\,p_{r_*}^4r^5-161280\nu\,p_{r_*}^6r^6, \nonumber\\
\mathcal{G}_{\sigma_-} ={}& 224\,p_\phi^2 r\,\big(10p_\phi^2-45p_{r_*}^2r^2-9r\big).
 \end{align}
\end{widetext}
Here the reduced (tortoise coordinate) radial momentum $p_{r_*}$ relates to the ordinary radial momentum $p_r$ through  $p_{r*} = \sqrt{A/B}\, p_r$, up to 1PN order yields,
\begin{align}
    p_r=p_{r_*}\big[1+c^{-2}\big(2/r+(30\bar\mu_+-45\nu\bar\mu_++120\bar\sigma_+)/r^6\big)\big]~.
\end{align} 
This completes our derivation of the tidal \ac{rr} force along generic orbits within the \ac{eob} formalism.

\subsection{Tidal waveform modes}
\label{sec:wf}
To obtain the waveform multipoles $h_{\ell m}$ at infinity, we transform the harmonic-coordinate tidal waveform modes from Ref.~\cite{Henry:2026bqh} to \ac{eob} coordinates using the coordinate transformation of Appendix~\ref{app:coordinate_transformations}. Together with the point-particle modes, this gives the full modes $h_{\ell m}$, including tidal effects, at 2PN order along generic orbits. The explicit expressions for the $(2,0)$, $(2,1)$, $(2,2)$, $(3,0)$, $(3,1)$, $(3,2)$, $(3,3)$, $(4,0)$, $(4,1)$, $(4,2)$, $(4,3)$, $(4,4)$ modes are given (as Mathematica expressions) in the Supplemental Material.

As a check of the transformation and of the modes, we have computed the angular-momentum flux independently from the \ac{eob}-coordinate tidal modes,
\begin{equation}
\Phi_J=\frac{1}{16\pi}\sum_{\ell m} m\,{\rm Im}\big(\dot h_{\ell m}h^*_{\ell m}\big),
\end{equation}
summing over all modes with $\ell\le4$ and taking the time derivatives along the conservative tidal \ac{eob} dynamics. At leading and next-to-leading order in the tides, the result coincides with the harmonic-coordinate flux of Ref.~\cite{Henry:2026bqh} transformed to \ac{eob} coordinates with the map of Appendix~\ref{app:coordinate_transformations}, and hence it also conicides with the azimuthal \ac{rr} force $-F_\phi^{\rm tidal}$ of Eq.~\eqref{eq:Fr_tidal}. The comparison involves only the instantaneous parts of the flux and modes up to 1PN order.

\section{Implementation and applications}
\label{sec:teob}
In this section, we assess the impact of the noncircular tidal corrections computed above. This is done in three steps: (i) we include them in a state-of-the-art \ac{eob} model for compact binary mergers (Sec.~\ref{sec:implementation}); (ii) we compare the resulting models with \ac{nr} simulations of \ac{bns} and \ac{bhns} systems on quasicircular~\cite{Dietrich:2017aum,Dietrich:2018phi,Gonzalez:2022mgo,Kiuchi:2017pte}, eccentric~\cite{Chaurasia:2018zhg, Markin:2026qff}, and unbound~\cite{Fontbute:2025vdv} orbits (Sec.~\ref{sec:nr}); and (iii) we use them to estimate how eccentricity affects the detectability of tidal effects (Sec.~\ref{sec:detectability}).

\subsection{Tidal effective-one-body models}
\label{sec:implementation}

\subsubsection{Point mass and quasicircular limit}

Within the \ac{eob} formalism, one of the standard approaches to constructing gravitational waveforms relies on a multiplicative factorization of the multipolar modes
$h_{\ell m}$~\cite{Damour:2007xr,Damour:2008gu,Pan:2010hz}. Following the approach introduced in~\cite{Chiaramello:2020ehz}, for \acp{bbh}  on generic equatorial orbits, the waveform can be written as~\cite{Chiaramello:2020ehz,Nagar:2021gss,Nagar:2024dzj, Albanesi:2025txj} 
\begin{align}
    h_{\ell m}^{\rm pp} 
    = h_{\ell m}^{(N,\epsilon)} \, \hat{h}_{\ell m}^{(\epsilon)},
    \label{eq:h_pp_factorized_generic}
\end{align}
where $h_{\ell m}^{(N,\epsilon)}$ is the Newtonian prefactor for generic (eccentric) motion, $\hat{h}_{\ell m}^{(\epsilon)}$ contains the \ac{pn} corrections with a $1+\mathcal{O}(1/c^2)$ structure, and where the superscript $\epsilon$ denotes the parity of the mode ($\epsilon = 0$ when $\ell+m$ is even, and $\epsilon = 1$ when $\ell+m$ is odd). %
The waveform is further decomposed into circular and noncircular contributions as \cite{Placidi:2021rkh},
\begin{align}
    h_{\ell m}^{\rm pp} 
    = h_{\ell m}^{(N,\epsilon)_c}  h_{\ell m}^{(N,\epsilon)_{nc}}  \, \hat{h}_{\ell m}^{(\epsilon)_c} \, \hat{h}_{\ell m}^{(\epsilon)_{nc}},
    \label{eq:h_pp_factorized}
\end{align}
where $h_{\ell m}^{(N,\epsilon)_c}$ is the Newtonian circular prefactor, $h_{\ell m}^{(N,\epsilon)_{nc}}$ is the Newtonian noncircular correction, $ \hat{h}_{\ell m}^{(\epsilon)_c}$ is the \ac{pn} residual circular correction, which is resummed using the analytical description \cite{Damour:2008gu}, and $ \hat{h}_{\ell m}^{(\epsilon)_{nc}}$ is the \ac{pn} residual noncircular correction computed up to 2PN order in~\cite{Placidi:2021rkh}.

The circular correction $\hat{h}_{\ell m}^{(\epsilon)_c}$ is written as the product of three terms:
\begin{equation}
    \hat{h}_{\ell m}^{(\epsilon)_c} = \hat{S}_{\rm eff}^{(\epsilon)} \, T_{\ell m} \, f_{\ell m} \, ,
    \label{eq:h_circ_resummed}
\end{equation}
where $\hat{S}_{\rm eff}^{(\epsilon)}$ is the effective source term, $T_{\ell m}$ is the tail factor, and $f_{\ell m}$ is the residual amplitude correction, resummed using inverse-Taylor series or Padé approximants~\cite{Damour:2008gu,Nagar:2016ayt,Messina:2018ghh,Nagar:2019wds,Nagar:2020pcj}. Further details about the resummation of the noncircular terms will be provided in forthcoming works~\cite{Rettegno:inprep}. 

The \ac{rr} force is usually built following the same structure as the waveform modes: its azimuthal component is written as a sum over multipoles,
\begin{align}
    \mathcal{F}_\phi = \sum_{\ell m}\mathcal{F}_{\ell m}~,
\end{align}
and each point-particle multipole is factorized in the same way as the waveform~\cite{Chiaramello:2020ehz,Placidi:2021rkh,Albanesi:2022xge,Nagar:2024dzj},
\begin{align}
    \mathcal{F}_{\ell m}^{\rm pp} = \mathcal{F}_{\ell m}^{(N,\epsilon)_c}\,f_{\ell m}^{(N,\epsilon)_{nc}}\,\hat{f}_{\ell m}^{(\epsilon)_c}\,\hat{f}_{\ell m}^{(\epsilon)_{nc}}~,
    \label{eq:flux_pp_factorized}
\end{align}
where $\mathcal{F}_{\ell m}^{(N,\epsilon)_c}$ is the Newtonian circular flux, $f_{\ell m}^{(N,\epsilon)_{nc}}$ the Newtonian noncircular factor, $\hat{f}_{\ell m}^{(\epsilon)_c}$ the resummed circular correction and $\hat{f}_{\ell m}^{(\epsilon)_{nc}}$ the \ac{pn} noncircular one. The Newtonian noncircular factors are written in terms of $r$, $\Omega$ and their time derivatives~\cite{Chiaramello:2020ehz,Placidi:2021rkh}; for the $(2,2)$ mode,
\begin{align}
    h_{22}^{(N,0)_{nc}} = 1 - \frac{\dot{r}^2 + r\,\ddot{r}}{2\,r^2\,\Omega^2} + \iu\left(\frac{2\,\dot{r}}{r\,\Omega} + \frac{\dot{\Omega}}{2\,\Omega^2}\right),
    \label{eq:hN22_nc_dot}
\end{align}
and $f_{22}^{(N,0)_{nc}}$ is the analogous expression in $\dot{r}$, $\ddot{r}$, $\dddot{r}$, $\dot{\Omega}$ and $\ddot{\Omega}$. In the model, these time derivatives are those of the full \ac{eob} dynamics, not their Newtonian values. Replacing them with the latter, and evaluating the circular prefactor at $x = 1/r$, the Newtonian point-particle $(2,2)$ flux and mode along generic orbits read, in terms of the phase-space variables,
\begin{align}
    \mathcal{F}_{22}^{\rm pp,N} = {}& -\frac{32}{5}\,\frac{\nu\,p_\phi}{r^4}\,f_{22}^{(N,0)_{nc}}, \label{eq:FN22}\\
    f_{22}^{(N,0)_{nc}} = {}& \frac{1}{4}\Big(2 + \frac{2\,p_\phi^2}{r} - r\,p_{r_\ast}^2\Big), \\
    h_{22}^{\rm pp,N} = {}& h_{22}^{(N,0)_c}\,h_{22}^{(N,0)_{nc}}, \label{eq:hN22}\\
    h_{22}^{(N,0)_{nc}} = {}& \frac{1}{2}\Big(1 + \frac{p_\phi^2}{r} - p_{r_\ast}^2 r\Big) + \iu\,p_\phi\,p_{r_\ast},
\end{align}
where the Newtonian circular prefactor $h_{22}^{(N,0)_c} \propto x$ of Eq.~\eqref{eq:h_pp_factorized} is evaluated at $x = 1/r$. Note that both noncircular factors reduce to one along a Newtonian circular orbit.

Along quasicircular orbits, tidal effects are included in the modes of current \ac{eob} models in two different ways: (i) additively, as in \texttt{TEOBResumS}~\cite{Damour:2012yf,Bernuzzi:2014owa,Nagar:2018zoe,Akcay:2018yyh,Gamba:2023mww} and \texttt{SEOBNRv4T}~\cite{Hinderer:2016eia,Steinhoff:2016rfi}, where the \ac{pn}-expanded tidal amplitudes are added to the factorized point-particle modes,
\begin{align}
    h_{\ell m} = h_{\ell m}^{\rm pp} + h_{\ell m}^{T,c}~,
    \label{eq:h_circular}
\end{align}
where $h_{\ell m}^{T,c}$ is the product of the Newtonian prefactor, of the tail factor, and of a \ac{pn}-expanded tidal amplitude depending only on the orbital frequency; and (ii) multiplicatively, as in \texttt{SEOBNRv5THM}~\cite{Haberland:2025luz, Haberland:2026xvj}, where the tidal terms are factorized in the same way as the point-particle ones, and enter the residual amplitude corrections $f_{\ell m}$ of Eq.~\eqref{eq:h_circ_resummed}.  In \texttt{TEOBResumS-Dal\'i}, the circular tidal amplitudes enter the flux together with the point-particle ones, and are dressed by the point-particle noncircular factors as follows:
\begin{align}
    \mathcal{F}_{\ell m} = \mathcal{F}_{\ell m}^{(N,\epsilon)_c}\,f_{\ell m}^{(N,\epsilon)_{nc}}\Big(|\hat{h}_{\ell m}^{(\epsilon)_c}|\sqrt{\hat{f}_{\ell m}^{(\epsilon)_{nc}}} + |\hat{h}_{\ell m}^{T,c}|\Big)^2~,
    \label{eq:flux_circular}
\end{align}
with
\begin{align}
    \hat{h}_{\ell m}^{T,c} = \frac{h_{\ell m}^{T,c}}{h_{\ell m}^{(N,\epsilon)_c}}~.
\end{align}
Here, we extend the first approach so as to include the noncircular tidal corrections computed in the previous sections, and also consider a multiplicative variant in te same spirit as the second (in which tidal terms multiply the point-particle mode and flux as a \ac{pn}-expanded factor). We shall only consider the simplest factorizations of the tidal terms, leaving a more systematic study to future work.

\subsubsection{Extension to noncircular orbits}
Starting from the complete modes of Sec.~\ref{sec:wf}, we isolate the tidal sector in two ways, which generalize the two approaches recalled above. The first one is multiplicative: following the same factorization philosophy as for the point-particle sector, we write the complete waveform as the product of a point-particle part and of a tidal correction,
\begin{align}
    h_{\ell m} = h_{\ell m}^{\rm pp} \, h_{\ell m}^{T_\times},
    \label{eq:h_factorization}
\end{align}
with
\begin{align}
    h_{\ell m}^{T_\times} 
    = T_{\rm 2PN}\left[\frac{h_{\ell m}}{h_{\ell m}^{\rm pp}}\right],
    \label{eq:h_tides_def}
\end{align}
where the operator $T_{\rm 2PN}$ indicates that the expression within the square brackets is expanded at 2PN order, $h_{\ell m}$ is the full waveform including tidal effects and $h_{\ell m}^{\rm pp}$ is the point-particle waveform (obtained by setting all tidal deformability parameters to zero). This definition ensures that $h_{\ell m}^{T_\times} = 1 + \mathcal{O}(\kappa)$, $\kappa$ denoting the tidal deformability parameters. In the same way, the angular-momentum flux carried by each multipole is written as
\begin{align}
    \mathcal{F}_{\ell m} = {}& \mathcal{F}_{\ell m}^{\rm pp}\,f_{\ell m}^{T_\times}, \label{eq:flux_multiplicative}\\
    f_{\ell m}^{T_\times} = {}& T_{\rm 2PN}\left[\frac{\mathcal{F}_{\ell m}}{\mathcal{F}_{\ell m}^{\rm pp}}\right].
\end{align}
The second one is additive: as in Eq.~\eqref{eq:h_circular}, the tidal correction is added to the point-particle waveform,
\begin{align}
    h_{\ell m}^{T_+} 
    = T_{\rm 2PN}\left[h_{\ell m} - h_{\ell m}^{\rm pp}\right],
    \label{eq:h_T_def}
\end{align}
and to the point-particle flux,
\begin{align}
    \mathcal{F}_{\ell m} = {}& \mathcal{F}_{\ell m}^{\rm pp} + \mathcal{F}_{\ell m}^{T_+}, \label{eq:flux_additive}\\
    \mathcal{F}_{\ell m}^{T_+} = {}& T_{\rm 2PN}\left[\mathcal{F}_{\ell m} - \mathcal{F}_{\ell m}^{\rm pp}\right].
\end{align}
{Note that, in all cases, $h_{\ell m}^{\rm pp}$ and $\mathcal{F}_{\ell m}^{\rm pp}$ are evaluated along the complete (tidally perturbed) dynamics, so that they acquire tidal corrections through the time derivatives of the phase-space variables, through $r_\omega$, and through the source term. The ratios and differences defined above therefore also correct for the tidal terms that the point-particle waveform and flux already contain through the equations of motion.}

As an illustration, let us consider the $(2,2)$ mode. At leading order, the tidal parts of the complete mode and flux read
\begin{align}
    h_{22}^{T,{\rm LO}} = {}& \frac{h_{22}^{(N,0)_c}}{r^5}\bigg[\frac{\bar\mu_+ + \Delta\,\bar\mu_-}{4\,\nu}\Big(\frac{21\,p_\phi^2}{r} - 9 - 36\,p_{r_\ast}^2 r \nonumber\\
    & - 48\,\iu\,p_\phi\,p_{r_\ast}\Big) + 9\,\bar\mu_+\bigg], \label{eq:h22T_raw}\\
    \mathcal{F}_{22}^{T,{\rm LO}} = {}& -\frac{32}{5}\,\frac{\nu\,p_\phi}{r^9}\bigg[\frac{\bar\mu_+ + \Delta\,\bar\mu_-}{8\,\nu\,r^2}\Big(45\,p_\phi^4 + 54\,p_\phi^2 r - 51\,r^2 \nonumber\\
    & - 540\,p_\phi^2 p_{r_\ast}^2 r^2 - 117\,p_{r_\ast}^2 r^3 + 360\,p_{r_\ast}^4 r^4\Big) \nonumber\\
    & + 9\,\bar\mu_+\Big(2 + \frac{p_\phi^2}{r} - 3\,p_{r_\ast}^2 r\Big)\bigg], \label{eq:F22T_LO}
\end{align}
where $h_{22}^{(N,0)_c}$ is that of Eq.~\eqref{eq:hN22}. At the same order, the tidal terms acquired by the point-particle mode and flux of Eqs.~\eqref{eq:h_pp_factorized} and~\eqref{eq:flux_pp_factorized} along the tidal dynamics have two origins, both related to the tidal part of the $A$ potential: (i) the latter adds to the radial acceleration the term $\ddot{r}^T$, which enters the Newtonian noncircular factors through the $\ddot{r}$ of Eq.~\eqref{eq:hN22_nc_dot}; and (ii) it shifts the radius $r_\omega$ (defined from $dA/dr$~\cite{Damour:2006tr}), which enters the frequency variable of the circular prefactors. Explicitly,
\begin{align}
    \ddot{r}^T = -\frac{18\,\bar\mu_+}{r^7}, \qquad r_\omega = r\Big(1 - \frac{6\,\bar\mu_+}{r^5}\Big).
\end{align}
By contrast, the tidal terms of $\Omega$, of $H_{\rm eff}$, and of the \ac{pn} factors only start at \ac{nlo}. Altogether, we get
\begin{align}
    h_{22}^{{\rm pp},T,{\rm LO}} = {}& \frac{h_{22}^{(N,0)_c}}{r^5}\Big(9\,\bar\mu_+ - 12\,\bar\mu_+\,h_{22}^{(N,0)_{nc}}\Big),\\
    \mathcal{F}_{22}^{{\rm pp},T,{\rm LO}} = {}& -\frac{32}{5}\,\frac{\nu\,p_\phi}{r^9}\Big[9\,\bar\mu_+\Big(2 + \frac{p_\phi^2}{r} - 3\,p_{r_\ast}^2 r\Big) \nonumber\\
    & - 24\,\bar\mu_+\,f_{22}^{(N,0)_{nc}}\Big],
\end{align}
where, in each line, the first term comes from $\ddot{r}^T$ and the second one from $r_\omega$. Note that the terms coming from $\ddot{r}^T$ coincide with the $\bar\mu_+$ terms of Eqs.~\eqref{eq:h22T_raw} and~\eqref{eq:F22T_LO}. They therefore cancel in the additive terms which, according to Eqs.~\eqref{eq:h_T_def} and~\eqref{eq:flux_additive}, are given by the differences
\begin{align}
    h_{22}^{T_+,{\rm LO}} = {}& h_{22}^{T,{\rm LO}} - h_{22}^{{\rm pp},T,{\rm LO}}, \label{eq:h22T}\\
    \mathcal{F}_{22}^{T_+,{\rm LO}} = {}& \mathcal{F}_{22}^{T,{\rm LO}} - \mathcal{F}_{22}^{{\rm pp},T,{\rm LO}},
\end{align}
so that only the $r_\omega$ terms remain (with the opposite sign), namely $12\,\bar\mu_+\,h_{22}^{(N,0)_{nc}}$ and $24\,\bar\mu_+\,f_{22}^{(N,0)_{nc}}$. The multiplicative terms are then obtained as the ratios of the latter to the Newtonian point-particle mode and flux of Eqs.~\eqref{eq:hN22} and~\eqref{eq:FN22},
\begin{align}
    h_{22}^{T_\times,{\rm LO}} = {}& \frac{h_{22}^{T_+,{\rm LO}}}{h_{22}^{\rm pp,N}}, \label{eq:h22tides}\\
    f_{22}^{T_\times,{\rm LO}} = {}& \frac{\mathcal{F}_{22}^{T_+,{\rm LO}}}{\mathcal{F}_{22}^{\rm pp,N}}.
\end{align}
The next-to-leading-order terms are obtained in the same way (and, for the multiplicative forms, by expanding the ratios); they are given in the Supplemental Material.

\begin{table*}[t]
\caption{The models considered in Secs.~\ref{sec:nr} and~\ref{sec:detectability}. Numbers in parentheses are equations, ``--'' means that the term is absent; ``nc'' is the point-particle noncircular factor, at 2PN or Newtonian (N) order, and ``subtr.'' the subtraction of the tidal terms already generated by $\mathcal{F}_r^{\rm pp}$. The first three models are used for bound orbits, the last three for scattering.}
\label{tab:models}
\begin{ruledtabular}
\small
\setlength{\tabcolsep}{3pt}
\begin{tabular}{lcccccccc}
 & tidal $A$ & tidal $B$, $Q$ & $\mathcal{F}_\phi^{\rm pp}$ & $\mathcal{F}_r^{\rm pp}$ & tidal $h_{22}$ & tidal $\mathcal{F}_{22}$ & $\mathcal{F}_r^{T}$ & other modes \\
\hline
Baseline & GSF~\cite{Akcay:2018yyh} & 3PN~\cite{Schulze:2026ewu} & \eqref{eq:flux_pp_factorized}, 2PN nc~\cite{Rettegno:inprep} & 2PN~\cite{Rettegno:inprep} & \eqref{eq:h_circular} & \eqref{eq:flux_circular} & -- & \eqref{eq:flux_circular} \\
Additive & GSF~\cite{Akcay:2018yyh} & 3PN~\cite{Schulze:2026ewu} & \eqref{eq:flux_pp_factorized}, 2PN nc~\cite{Rettegno:inprep} & 2PN~\cite{Rettegno:inprep} & \eqref{eq:h_additive} & \eqref{eq:flux_additive}, NLO & \eqref{eq:Fr_tidal}, NLO, subtr. & \eqref{eq:flux_circular} \\
Multiplicative & GSF~\cite{Akcay:2018yyh} & 3PN~\cite{Schulze:2026ewu} & \eqref{eq:flux_pp_factorized}, 2PN nc~\cite{Rettegno:inprep} & 2PN~\cite{Rettegno:inprep} & \eqref{eq:h_factorization} & \eqref{eq:flux_multiplicative}, NLO & \eqref{eq:Fr_tidal}, NLO, subtr. & \eqref{eq:flux_circular} \\
\hline
Resummed & NNLO~\cite{Bini:2012gu, Bernuzzi:2012ci} & 3PN~\cite{Schulze:2026ewu} & \eqref{eq:flux_pp_factorized}, N nc & LO & -- & \eqref{eq:flux_additive}, LO & \eqref{eq:Fr_tidal}, LO & \eqref{eq:flux_circular} \\
Newtonian & NNLO~\cite{Bini:2012gu, Bernuzzi:2012ci} & 3PN~\cite{Schulze:2026ewu} & Newtonian $(2,2)$ & LO & -- & \eqref{eq:F22T_LO} & \eqref{eq:Fr_tidal}, LO & -- \\
Conservative & NNLO~\cite{Bini:2012gu, Bernuzzi:2012ci} & 3PN~\cite{Schulze:2026ewu} & -- & -- & -- & -- & -- & -- \\
\end{tabular}
\end{ruledtabular}
\end{table*}

\subsubsection{Models}
Although the flux and waveform in Sec.~\ref{sec:flx} are available up to 2PN order, we implement here a preliminary version of them, restricted to leading and next-to-leading (1PN) order, in \texttt{TEOBResumS-Dal\'i}; Table~\ref{tab:models} summarizes the combinations considered in this work, and the order used for each term.

Let us first describe the conservative sector. For bound orbits (both quasicircular and eccentric), the point-particle sector is the one presented in Ref.~\cite{Nagar:2018zoe} for \acp{bns}. In all models, the conservative dynamics includes tidal terms in the $A$, $B$, and $Q$ potentials. For bound orbits, the tidal part of $A$ is the resummed expression of~\cite{Akcay:2018yyh} (informed by gravitational self-force results), while for scattering we use its \ac{pn}-expanded next-to-next-to-leading-order form~\cite{Bini:2012gu, Bernuzzi:2012ci}. In the latter choice, we follow~\cite{Fontbute:2025vdv}, which found that the resummed potential yields too strong tides for these encounters. The tidal parts of $B$ and $Q$ are the \ac{pn} expressions of~\cite{Schulze:2026ewu} through 3PN order. Finally, the gravitomagnetic quadrupolar tides enter $A$ at next-to-leading order and next-to-next-to-leading order (i.e. through the $u^7$ and $u^8$ terms~\cite{Bini:2012gu}), and $B$ and $Q$ through 3PN order~\cite{Schulze:2026ewu}.

Let us now turn to the waveform. In the \textit{Baseline} model, all modes are given by Eq.~\eqref{eq:h_circular}, i.e. by circular tidal amplitudes added to point-particle modes which include the full noncircular corrections of Eq.~\eqref{eq:h_pp_factorized}. The \textit{Additive} and \textit{Multiplicative} models differ from the latter only in the $(2,2)$ mode, for which they use Eqs.~\eqref{eq:h_T_def} and~\eqref{eq:h_factorization}, respectively; the other modes keep their circular tidal amplitudes. In the \textit{Additive} model, the tidal term is dressed by the tail factor $T_{22}$ and by the circular residual phase $\delta_{22}$ of the point-particle mode~\cite{Damour:2008gu} (as is done for the circular tidal amplitudes in the Baseline model), namely
\begin{align}
    h_{22} = h_{22}^{\rm pp} + T_{22}\,e^{\iu\delta_{22}}\,h_{22}^{T_+}~.
    \label{eq:h_additive}
\end{align}
By contrast, the noncircular residual phase $\delta_{22}^{nc}$ of the point-particle mode~\cite{Placidi:2021rkh} is not included in any of our models.

\begin{figure*}[t]
    \centering
    \includegraphics[width=\textwidth]{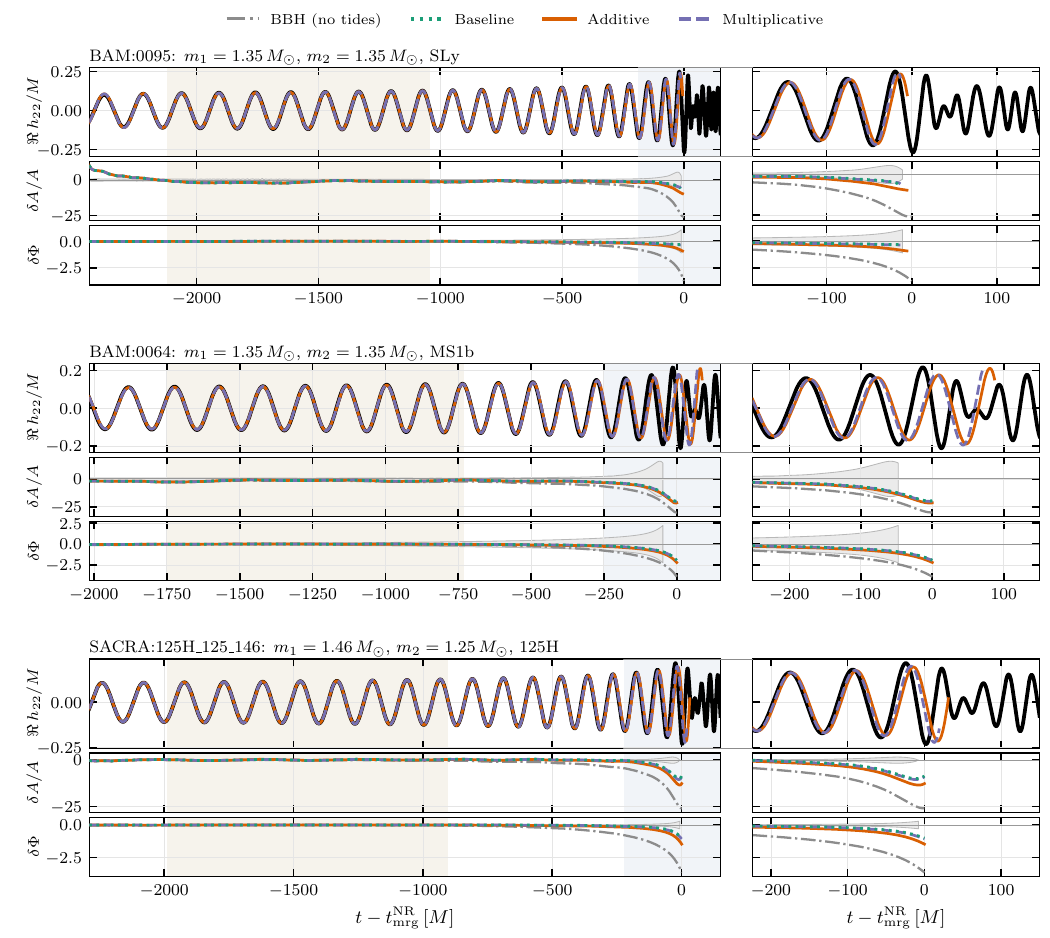}
    \caption{Real part of the $(2,2)$ mode (top panel), relative amplitude difference in percent (middle panel) and phase difference in radians (bottom panel) of our models against quasicircular \ac{nr} simulations from the CoRe and SACRA databases (black lines). Gray lines represent the \ac{bbh} with the same point-particle sector, green the Baseline model (Eq.~\eqref{eq:h_circular}), orange the Additive model (Eq.~\eqref{eq:h_additive}) and purple the Multiplicative model (Eq.~\eqref{eq:h_factorization}). The gray band is the \ac{nr} error.}
    \label{fig:nr_qc}
\end{figure*}

Concerning the flux, the multipoles with $(\ell,m)\neq(2,2)$ are given by Eq.~\eqref{eq:flux_circular} in all models, while the $(2,2)$ multipole is given by Eq.~\eqref{eq:flux_additive} or by Eq.~\eqref{eq:flux_multiplicative}, with the tidal terms taken at next-to-leading order. In both cases, the tidal term of the $(2,2)$ flux replaces the resummed circular tidal amplitude of~\cite{Damour:2012yf}, to which it reduces, at next-to-leading order, in the circular limit. In the Multiplicative model, we systematically replace $1/f_{22}^{(N,0)_{nc}}$ by its expansion in powers of the deviation from a Newtonian circular orbit, truncated at fifth order:
\begin{align}
    \frac{1}{f_{22}^{(N,0)_{nc}}} \to \sum_{k=0}^{5}\Big(\frac{1}{2} - \frac{p_\phi^2}{2\,r} + \frac{p_{r_\ast}^2 r}{4}\Big)^k,
\end{align}
where the quantity within parentheses is $1 - f_{22}^{(N,0)_{nc}}$. The reason for this replacement is that $f_{22}^{(N,0)_{nc}}$ crosses zero along any hyperbolic orbits, so that its inverse has a pole there. Along bound orbits, by contrast, $f_{22}^{(N,0)_{nc}}$ stays positive, and the expansion differs from the exact ratio only by terms of sixth order in the eccentricity.

Finally, concerning the radial force, we add the leading- and next-to-leading-order terms of $\mathcal{F}_r^{\rm tidal}$, Eq.~\eqref{eq:Fr_tidal}, to the point-particle radial force:
\begin{align}
    \mathcal{F}_r = \mathcal{F}_r^{\rm pp} + \mathcal{F}_r^{T}~.
\end{align}
A subtlety arises here. The point-particle radial force $\mathcal{F}_r^{\rm pp}$, taken at 2PN~\cite{Rettegno:inprep}, is proportional to the total $\mathcal{F}_\phi$, so that it inherits the tidal terms contained in the latter. To once more avoid double counting, we therefore subtract from $\mathcal{F}_r^{T}$ the tidal terms that $\mathcal{F}_r^{\rm pp}$ already generates, at leading and next-to-leading order, through Eq.~\eqref{eq:flux_additive} or Eq.~\eqref{eq:flux_multiplicative}, and through the tidal parts of $\dot{p}_{r_*}$ and of $\sqrt{A/B}$ that enter its noncircular factor; the resulting expression is given in the Supplemental Material. The Baseline model, by contrast, has no tidal radial force.

\begin{figure*}[t]
    \centering
    \includegraphics[width=\textwidth]{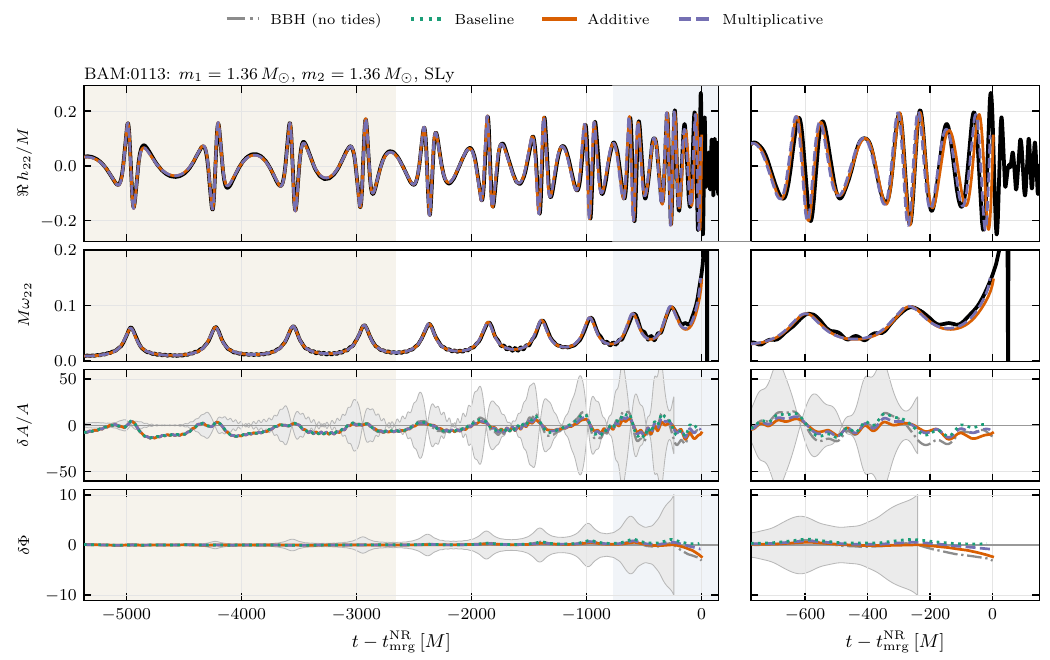}
    \caption{Real part of the $(2,2)$ mode (top panel), its frequency (second panel), relative amplitude difference in percent (third panel) and phase difference in radians (bottom panel) of the \ac{bbh} with the same point-particle sector (gray) and of our models (Baseline green, Additive orange, Multiplicative purple) against the eccentric \ac{nr} simulation BAM:0113 (black lines). The shaded region at early times is the fit window, and the right column zooms on the last radial periods.}
    \label{fig:nr_ecc}
\end{figure*}

{Along hyperbolic orbits, however, the models described above cannot be used as such: the point-particle radial force also involves a division by $f_{22}^{(N,0)_{nc}}$ (through the \ac{pn} ratio $\mathcal{F}_r/\mathcal{F}_\phi$), and therefore has the same pole.  For scattering, we therefore consider three simpler prescriptions for the \ac{rr}, in which the tidal terms are taken at leading order. In the \textit{Resummed} model, the point-particle flux is that of Eq.~\eqref{eq:flux_pp_factorized} with the Newtonian noncircular factor only (i.e. with $\hat{f}_{\ell m}^{(\epsilon)_{nc}}=1$), the point-particle radial force is the leading-order one~\cite{Bini:2012ji},
\begin{align}
    \mathcal{F}_r^{\rm pp,LO} = \frac{\nu\,p_{r_\ast}}{r^4}\Big(-\frac{8}{15} + \frac{56}{5}\,\frac{p_\phi^2}{r}\Big),
\end{align}
and the tidal flux enters as in the \textit{Additive} model, at leading order. 
In the \textit{Newtonian} model, the azimuthal force only contains the Newtonian $(2,2)$ flux (without any resummed \ac{pn} correction and without higher multipoles), together with the LO tidal flux,
\begin{align}
    \mathcal{F}_\phi = \mathcal{F}_{22}^{\rm pp,N} + \mathcal{F}_{22}^{T,{\rm LO}},
\end{align}
and the radial force is the same as in the Resummed model. In both models, the leading-order term of Eq.~\eqref{eq:Fr_tidal} is added without any subtraction, since $\mathcal{F}_r^{\rm pp,LO}$ is not proportional to $\mathcal{F}_\phi$. Finally, the \textit{Conservative} model has no \ac{rr}.}

\subsection{Comparison with numerical relativity}
\label{sec:nr}

Let us now compare the models of Table~\ref{tab:models} with \ac{nr} simulations, considering successively quasicircular orbits, eccentric orbits, and scattering encounters. Two types of differences are of interest for us: (i) the difference between our tidal models and the corresponding \ac{bbh} (i.e., with the same mass and no tidal effects), which, where it is shown, measures the size of tidal effects; and (ii) the difference between \textit{Additive} (or \textit{Multiplicative}) model and the \textit{Baseline} model, which isolates the effect of our noncircular tidal terms in the waveform and in the \ac{rr}, since the three models share the same conservative dynamics. 

\begin{figure*}[t]
    \centering
    \includegraphics[width=\textwidth]{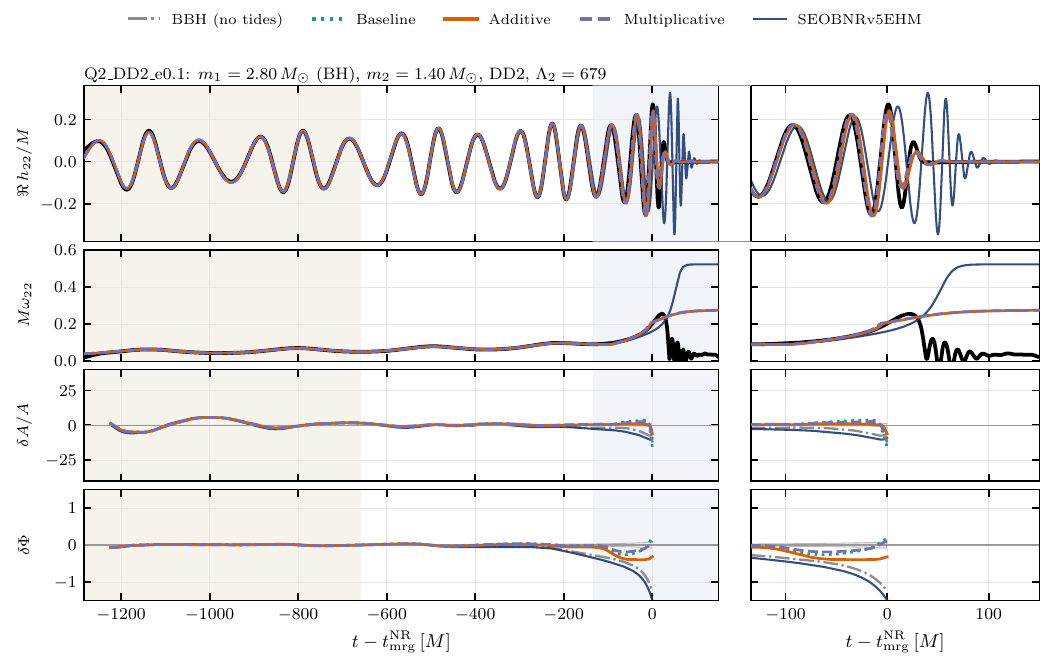}
    \caption{Real part of the $(2,2)$ mode (top panel), its frequency (second panel), relative amplitude difference in percent (third panel) and phase difference in radians (bottom panel) of our models, of the \ac{bbh} with the same point-particle sector and of \texttt{SEOBNRv5EHM}~\cite{Gamboa:2024hli} against the eccentric \ac{bhns} simulation Q2\_DD2\_e0.1 of Ref.~\cite{Markin:2026qff} (black lines). The right column zooms on the last radial period and the merger.}
    \label{fig:nr_bhns}
\end{figure*}

We start by considering three quasicircular, nonspinning \ac{bns} simulations: BAM:0095 (SLy) and BAM:0064 (MS1b) of the CoRe database~\cite{Dietrich:2018phi,Gonzalez:2022mgo}, both with two $1.35\,M_\odot$ stars, and the unequal-mass SACRA simulation 125H\_125\_146, with masses $1.46\,M_\odot$ and $1.25\,M_\odot$~\cite{Kiuchi:2017pte}. The \ac{eob} waveforms are aligned to \ac{nr} over the window where $M\omega_{22}$ goes from 0.04 to 0.05. The results are shown in Fig.~\ref{fig:nr_qc}. The corresponding \ac{bbh} accumulates a dephasing of several radians by merger, while our three tidal models stay much closer to \ac{nr}: the tides are therefore clearly resolved.  
By contrast, the noncircular tidal terms, have a relatively small impact on the dynamics and waveform: the \textit{Multiplicative} model stays very close to the \textit{Baseline} one, while the \textit{Additive} model departs from it close to merger. We attribute the latter differences to the higher-order tidal terms that are generated in \textit{Multiplicative} model when the tidal factor multiplies the full point-particle mode and flux, i.e. to the products of the tidal terms with the \ac{pn} corrections of the point-particle piece. Such terms are absent in the \textit{Additive} model, while similar products are present in the \textit{Baseline} model contains through the square in Eq.~\eqref{eq:flux_circular}. 
All tidal models broadly agree with one another, and lie within the \ac{nr} error for two of the three simulations. Qualitatively, the noncircular corrections have a \textit{repulsive} effect on the waveform, i.e. they delay the merger with respect to the \textit{Baseline} model.

\begin{figure}[tp]
    \centering
    \includegraphics[width=\columnwidth]{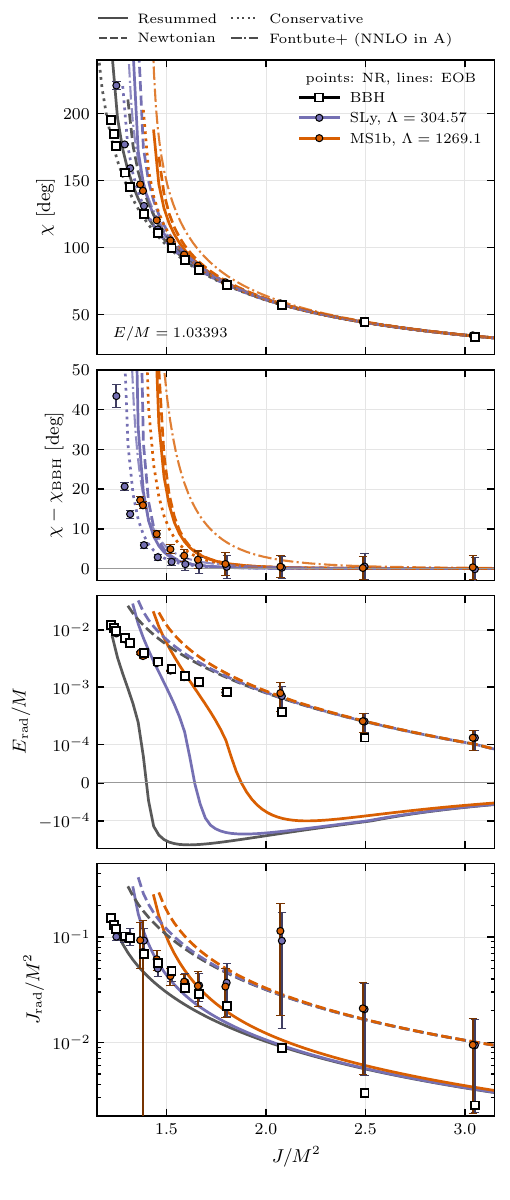}
    \caption{Scattering angle $\chi$, its difference from the \ac{bbh} one, and radiated energy and angular momentum as functions of the angular momentum, at $E/M = 1.034$. Points are the \ac{nr} sequences of Ref.~\cite{Fontbute:2025vdv}, without the encounters in which the stars come into contact or are captured. Lines are the Resummed (solid), Newtonian (dashed) and Conservative (dotted) models of Table~\ref{tab:models}, for SLy (purple) and MS1b (orange). Dash-dotted lines are the angles of the \texttt{TEOBResumS-Dal\'i} model of Ref.~\cite{Fontbute:2025vdv}.}
    \label{fig:scattering}
\end{figure}

We then consider the eccentric simulation BAM:0113 of the CoRe database, with two $1.36\,M_\odot$ stars and the SLy equation of state, which has an eccentricity of about 0.5 and twelve periastron passages before merger. Each \ac{eob} evolution starts at the first clean \ac{nr} apastron, and its initial eccentricity and frequency are fitted to the \ac{nr} phase over the first four radial periods (shaded region in Fig.~\ref{fig:nr_ecc}). All models follow the simulation closely, with phase and amplitude differences well below the \ac{nr} error. Note, however, that the latter is large enough that even the corresponding \ac{bbh} stays within it wherever it is available; this simulation therefore constrains the tidal terms only weakly. The \textit{Additive} model describes the inspiral slightly better than the other \ac{eob} models (as is especially visible in the phase difference around $-600\,M$ from merger), but, once more, appears to be too repulsive close to merger.

Eccentric \ac{bhns} binaries allow one to test the same terms in the presence of a black-hole companion. We consider the simulation Q2\_DD2\_e0.1 of~\cite{Markin:2026qff}, which describes a $2.80\,M_\odot$ black hole and a $1.40\,M_\odot$ star with the DD2 equation of state ($\Lambda_2 = 679$), with an eccentricity of about 0.15 (see Fig.~\ref{fig:nr_bhns}). Each model starts at an apastron of the \ac{nr} orbit, and its eccentricity, frequency, and start time are fitted to the \ac{nr} phase over the first two radial periods. We attach the \ac{bhns} merger and ringdown of~\cite{Gonzalez:2025xba} and, for comparison, also show \texttt{SEOBNRv5EHM}~\cite{Gamboa:2024hli} (fitted in the same way).

Reference~\cite{Markin:2026qff} also compared these simulations with the \ac{pn} models \texttt{pyEFPE}~\cite{Morras:2025nlp} and \texttt{pyEFPEHM}~\cite{Morras:2026fho}. For the run considered here, \texttt{SEOBNRv5EHM} (which has no tidal terms) leaves the \ac{nr} error band about six \ac{gw} cycles before merger, \texttt{pyEFPE} dephases right after the alignment window, and the dephasing of \texttt{pyEFPEHM} oscillates, with the radial period, with an amplitude larger than the \ac{nr} error. The latter behavior is also found in the variants of \texttt{pyEFPEHM} with quasicircular and eccentric adiabatic tides (the eccentric ones being built on the same tidal modes of Ref.~\cite{Henry:2026bqh} that we use here).

Our models perform considerably better. At $50\,M$ before the \ac{nr} merger, the dephasings of the Baseline and Multiplicative models are 0.26 and 0.19~rad, respectively, to be compared with 0.52~rad for the corresponding \ac{bbh} and 0.66~rad for \texttt{SEOBNRv5EHM}. Moreover, they peak about 8--$9\,M$ before \ac{nr}, while the \ac{bbh} and \texttt{SEOBNRv5EHM} peak 45--$50\,M$ after it. Note that the \ac{nr} error is very small for this run (0.05~rad at that time), so that all models lie outside it close to merger. Once more, the noncircular tidal terms do not appear to alter the waveform significantly: the dephasing of the \textit{Additive} model is 0.39~rad, while the \textit{Multiplicative} model stays close to the Baseline one. This indicates again that factorization and resummation have a larger impact than the explicit terms added.

Finally, we consider scattering encounters. We compare our models with the scattering angles, and with the radiated energy and angular momentum, of the equal-mass encounters of~\cite{Fontbute:2025vdv} at $E/M = 1.034$, for the SLy and MS1b equations of state and for \acp{bbh} (see Fig.~\ref{fig:scattering}). At large angular momentum, the scattering angle is primarly determined by the conservative dynamics, and all the models agree with one another.  Our three models also give nearly the same tidal shift of the angle, $\chi-\chi_{\rm BBH}$, which follows the \ac{nr} points down to $J/M^2\sim1.5$: since they differ only in the radiation reaction, this shift is set by the conservative tidal sector. The \texttt{TEOBResumS-Dal\'i} model of~\cite{Fontbute:2025vdv}, which includes the \ac{nnlo} tidal terms only in the $A$ potential, overestimates the tidal shift for both equations of state, most visibly for MS1b. Our improvement over it is consistent with the additional conservative tidal terms in $B$ and $Q$ and the gravitomagnetic tides of~\cite{Schulze:2026ewu}, which all our models include.

The radiated quantities instead distinguish the radiation reactions. The \textit{Resummed} model follows the \ac{nr} angles down to $J/M^2\sim1.45$, but its radiated energy is negative over most of the sequence and turns positive only close to capture, so this agreement is not physically meaningful. Its radial and azimuthal forces are built from different fluxes: the angular momentum it loses is given directly by its azimuthal flux, and indeed remains positive, but the energy it loses does not correspond to any flux at infinity. On circular orbits this mismatch is harmless, and on bound eccentric orbits it is small, but along hyperbolic orbits it dominates the energy losses and can make them negative. Nor can this be cured by using \ac{pn}-truncated fluxes beyond Newtonian order as the true flux at infinity is a sum of squares of the modes and therefore always positive, whereas its \ac{pn} truncation is not, and in close encounters it can change sign near periastron. At Newtonian order, instead, the flux is still positive, and the \textit{Newtonian} model, whose radial and azimuthal forces both follow from the same Newtonian fluxes, always radiates: its radiated energy and angular momentum lie within the \ac{nr} errors for $J/M^2\gtrsim2$, while closer to capture it overestimates both, and hence the angles. The \textit{Conservative} model, which has no radiation reaction, is closest to the \ac{nr} angles there only because of a compensation: the energy and angular momentum radiated in \ac{nr} increase the angle by several degrees, so its conservative sector must be correspondingly too attractive, i.e., too strong \ac{nnlo} tides.

\subsection{Eccentricity and the measurability of tides}
\label{sec:detectability}
Let us finally use our models to estimate how eccentricity affects the measurability of tidal effects in \ac{bns} and \ac{bhns} binaries. We consider two classes of systems: (i) GW170817-like binaries~\cite{TheLIGOScientific:2017qsa}, with masses $1.46\,M_\odot$ and $1.27\,M_\odot$ and equal tidal deformabilities $\Lambda = 300$, 700, and 1500; and (ii) GW200105-like binaries~\cite{LIGOScientific:2021qlt}, made of an $8.9\,M_\odot$ black hole and of a $1.9\,M_\odot$ neutron star with $\Lambda_2 = 300$, 800, and 1500. We recall that, for GW200105, Ref.~\cite{Morras:2025xfu} {measured an eccentricity of about 0.15 at a \ac{gw} frequency of 20~Hz, i.e.\ of about 0.27 at 10~Hz (evolving it back with our model, or with the leading-order evolution of Ref.~\cite{Peters:1964zz}).} For each system, we compare the \textit{Multiplicative} model\footnote{The \textit{Additive} model
gives similar results.} 
with the corresponding {\ac{bbh}, both evolutions starting at 10~Hz} with the same eccentricity and the same initial mean anomaly. We compute two quantities: the tidal phase difference at merger, $\Delta\Phi^T = \Phi^{\rm BNS, BHNS} - \Phi^{\rm BBH}$, and the critical \ac{snr}
\begin{equation}
    \rho_{\rm crit} = (2 \bar{\mathcal{F}})^{-1/2},
    \label{eq:rho_crit}
\end{equation}
where $\bar{\mathcal{F}}$ is the mismatch between the two $(2,2)$ waveforms, computed for face-on sources {from 10~Hz with the sensitivities of the 10~km triangular \ac{et}~\cite{Branchesi:2023mws} and of the 40~km \ac{ce}~\cite{Evans:2021gyd}. Each waveform ends at its own merger (the peak of the orbital frequency), and is tapered over $40\,M$ at both ends.} The latter quantity measures the \ac{snr} above which the tidal waveform can be distinguished from the \ac{bbh} one~\cite{Lindblom:2008cm}: the smaller $\rho_{\rm crit}$, the easier it is to detect the tides. At fixed eccentricity, both quantities depend on the point of the orbit at which the evolution starts, as the latter determines the periastron passage that triggers the merger. {We therefore average both over 8 evenly spaced values of the initial mean anomaly, and display $\Delta\Phi^T$ relative to its value at $e = 10^{-3}$.}

\begin{figure*}[t]
    \centering
    \includegraphics[width=\textwidth]{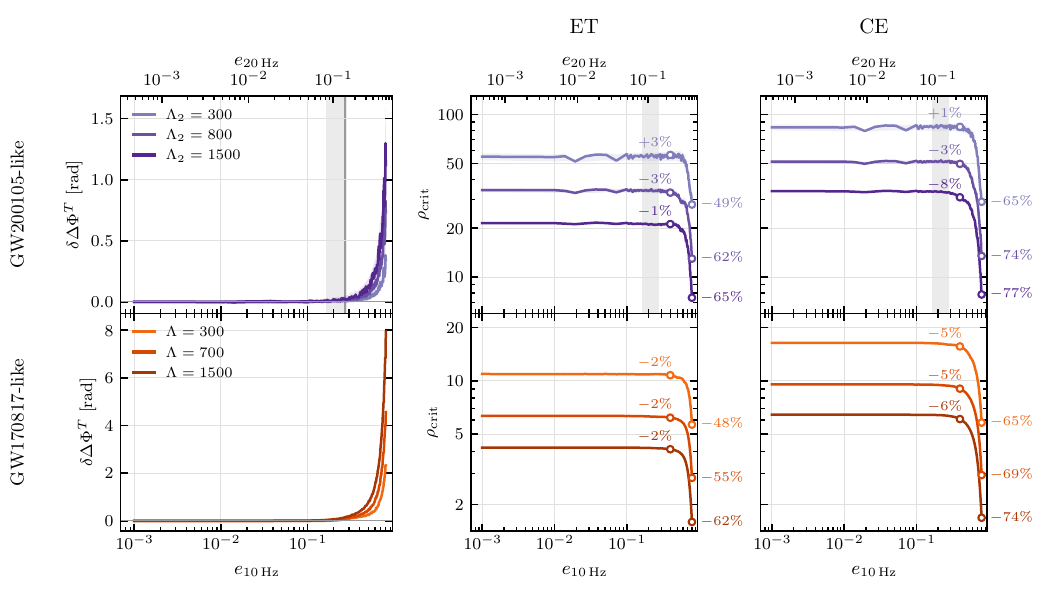}
    \caption{{Change of the tidal phase difference at merger, $\delta\Delta\Phi^T = \Delta\Phi^T - \Delta\Phi^T_0$, where the subscript 0 denotes the value at $e = 10^{-3}$ (left), and critical \ac{snr} of Eq.~\eqref{eq:rho_crit} for \ac{et} (middle) and \ac{ce} (right), for a GW200105-like (top) and a GW170817-like (bottom) binary, as a function of the eccentricity at 10~Hz, $e_{10\,{\rm Hz}}$ (the upper axis gives the same eccentricity at 20~Hz, $e_{20\,{\rm Hz}}$, from the leading-order evolution of Ref.~\cite{Peters:1964zz}). Lines are averages over the initial mean anomaly, and shaded regions their full range. The numbers next to the open points give the relative change of $\rho_{\rm crit}$ from $e = 10^{-3}$, at $e = 0.4$ and $e = 0.8$. The vertical band denotes the eccentricity of GW200105 measured in Ref.~\cite{Morras:2025xfu}, evolved back to 10~Hz.}
    {Large eccentricities ($e \gtrsim 0.5$) enhance the detectability of tidal effects, with critical \acp{snr} decreasing by about $50$--$75\%$ at $e = 0.8$.}}
    \label{fig:phase_difference}
\end{figure*}

The results are shown in Fig.~\ref{fig:phase_difference}. {At small eccentricity, $\rho_{\rm crit}$ decreases with $\Lambda$, from 83 to 34 (GW200105-like) and from 16 to 6.4 (GW170817-like) with \ac{ce}, and is about 1.5 times smaller with \ac{et}. Up to $e \sim 0.4$, the eccentricity barely changes either quantity: the tidal dephasing by at most 0.4~rad, and $\rho_{\rm crit}$ by less than 10\%.} For the GW200105-like binary, this range covers the measured eccentricity, so that, at that eccentricity, the tidal signal is indistinguishable from the quasicircular one. For larger eccentricities, by contrast, the effect grows quickly: {at $e = 0.8$, the tidal dephasing increases by 2.3--7.9~rad for the GW170817-like binary and by 0.3--1.1~rad for the GW200105-like one, while $\rho_{\rm crit}$ decreases by 65--74\% for the former and by 65--77\% for the latter with \ac{ce} (48--62\% and 49--65\% with \ac{et}, depending on $\Lambda$). We conclude that, for binaries with $e \gtrsim 0.5$ at 10~Hz, the eccentricity makes tidal effects noticeably easier to detect, the more so with \ac{ce}.}

\section{Conclusions}
\label{sec:conclusions}

In this work, we extended the tidal \ac{rr} force and waveform of the \ac{eob} formalism from quasicircular to generic orbits, for nonspinning binaries and up to 2PN order and 1PN order, respectively. This was done in four steps: (i) we included the 2PN correction to the tidal Lagrangian pointed out in the erratum to Ref.~\cite{Henry:2020ski}, and derived the corresponding ordinary Hamiltonian; (ii) we constructed the canonical transformation from \ac{adm}-like to \ac{eob} coordinates, and recovered the known tidal \ac{eob} potentials up to 2PN order, which provides a consistency check both of the corrected Hamiltonian and of the transformation; (iii) using the balance equations, supplemented by the Schott terms, we expressed the tidal fluxes of Ref.~\cite{Henry:2026bqh} in \ac{eob} coordinates, and derived the radial and azimuthal components of the tidal \ac{rr} force, as well as the Schott energy, along generic (bound and unbound) orbits; and (iv) we transformed the tidal waveform modes of the same reference to \ac{eob} coordinates, which yields the complete modes up to $\ell = 4$ at 2PN order. All the corresponding expressions are provided in the Supplemental Material.

To assess the impact of the noncircular tidal terms, we implemented a preliminary version of them, restricted to leading and next-to-leading (1PN) order, in \texttt{TEOBResumS-Dal\'i}. These terms enter the $(2,2)$ mode and flux, and are either added to the point-particle ones (\textit{Additive} model) or factorized on them (\textit{Multiplicative} model). 
Our comparisons with \ac{nr} lead to two main conclusions. First, for quasicircular and eccentric \acp{bns}, as well as for an eccentric \ac{bhns}, our tidal models agree well with \ac{nr}, and much better than the corresponding \ac{bbh}: the tides are therefore clearly resolved. Second, the noncircular tidal terms only weakly affect the waveforms: the \textit{Multiplicative} model is very close to the Baseline one (which only uses circular tidal amplitudes), while the \textit{Additive} model departs from both close to merger, without getting closer to \ac{nr}. Moreover, for the eccentric \ac{bhns}, our models appear to perform better than other state-of-the-art approximants. A more systematic investigation, however, will be needed to thoroughly assess the robustness of these results. 

For scattering encounters, by contrast, the tidal shift of the scattering angle mostly comes from the conservative sector, while the radiated energy and angular momentum are only reproduced by the simplest (Newtonian) \ac{rr}, and only far from capture. Finally, we used the \textit{Multiplicative} model to estimate how eccentricity affects the measurability of tides. For GW170817-like and GW200105-like systems, {eccentricities up to $e \sim 0.4$ at 10~Hz leave} the tidal dephasing and the critical \ac{snr} essentially unchanged; in particular, at the eccentricity measured for GW200105, the tidal signal is indistinguishable from the quasicircular one. {For $e \gtrsim 0.5$, by contrast, eccentricity makes the tides noticeably easier to detect with \ac{et} and \ac{ce}. It should however be noted that it is unclear whether astrophysical \acp{bns} and \acp{bhns} can retain such large eccentricities as they enter the band of ground-based interferometers~\cite{Lee:2009ca,Samsing:2013kua,Ye:2019xvf}.}

Several aspects of this work deserve further investigation. First, we only considered the simplest factorizations of the tidal terms; a systematic study of their resummation, together with that of the point-particle noncircular factors, is left to future work. Second, along hyperbolic orbits, the Newton-factorized point-particle fluxes and radial forces in the minimal gauge have a zero where the Newtonian noncircular factor changes sign. A description of the \ac{rr} that is accurate both for bound orbits and for close encounters is therefore still missing. Third, our results are limited to nonspinning binaries and to adiabatic tides. Including spin-tidal couplings and dynamical tides~\cite{Steinhoff:2016rfi,Gamba:2022mgx} is a natural next step, since the latter are important close to merger and along eccentric orbits, where periastron passages can excite the $f$-mode~\cite{Gold:2011df,Chirenti:2016xys}. Finally, the eccentric \ac{nr} simulations of \acp{bns} and \acp{bhns} available today constrain the noncircular tidal terms only weakly, and more accurate simulations will be needed to test them.

\begin{acknowledgments}
The authors warmly thank J.~Fontbut\'e and S.~Bernuzzi for sharing the \ac{bbh} scattering data behind Fig.~4. R.~G. is also grateful to A.~Nagar, D.~Chiaramello, J.~Fontbut\'e and S.~Bernuzzi for insightful discussions, and to all the \texttt{TEOBResumS} developers for their continued collaboration. 
T.~J acknowledges support from LabEx Junior Research Chair Fellowship at ENS, Paris and Junior Research Fellowship at King's College, University of Cambridge.
R.~G. acknowledges support from NSF Grant PHY-2020275
(Network for Neutrinos, Nuclear Astrophysics, and Symmetries (N3AS)).
\paragraph*{Data availability} The code used to generate the results presented in this work is publicly available at \url{https://github.com/teobresums/teobresums}, tagged with the arXiv number of this work.
\paragraph*{AI statement} AI tools were used by the authors to assist in the porting of the noncircular corrections from \texttt{Mathematica} to \texttt{C}, and cross-checking the various factorizations investigated.

\paragraph*{Software} This work made use of the following software packages: \texttt{numpy}~\cite{Harris:2020xlr}, \texttt{scipy}~\cite{Virtanen:2019joe}, \texttt{matplotlib}~\cite{Hunter:2007ouj}, \texttt{PyART}~\cite{PyART}, \texttt{pycbc}~\cite{pycbc}, \texttt{lalsuite}~\cite{lalsuite,Wette:2020air}, \texttt{pyseobnr}~\cite{Mihaylov:2023bkc}.
\end{acknowledgments}

\appendix
\section{Coordinate transformation}
\label{app:coordinate_transformations}
The fluxes and waveform modes of Ref.~\cite{Henry:2026bqh} are given in harmonic coordinates, while the radiation-reaction force must be expressed in \ac{eob} coordinates. We therefore combine two maps:
(i) the transformation between harmonic and ADM-like coordinates, which for the point-mass part is the standard 2PN contact transformation~\cite{deAndrade:2000gf}, and which for the tidal part follows from the order-reduction of the corrected tidal Lagrangian of Sec.~\ref{sec:lag_ham}~\cite{Henry:2020ski};
(ii) the canonical transformation from ADM-like to \ac{eob} coordinates of Sec.~\ref{sec:trafo}, generated by Eq.~\eqref{eq:gen} with the coefficients of Eq.~\eqref{eq:gensol}.
Composing the two gives the harmonic variables as functions of the \ac{eob} phase-space variables. At leading order in the tides, the tidal parts of this map are
\begin{align}
r_h &= r_e + \cdots + \frac{3}{4\,r_e^5}\Big[5\Delta\,\bar\mu_- + (8\nu-3)\,\bar\mu_+ - 32\,\bar\sigma_+\Big], \\
p_{r,h} &= p_{r,e} + \cdots - \frac{3\,p_{r,e}}{4\,r_e^6}\Big[25\Delta\,\bar\mu_- + (61-12\nu)\,\bar\mu_+ + 160\,\bar\sigma_+\Big], \\
\dot\phi_h &= \frac{p_{\phi,e}}{r_e^2} + \cdots - \frac{3(1+5\nu)\,\bar\mu_+\,p_{\phi,e}}{r_e^8},
\end{align}
where the dots denote the point-mass terms. The tidal correction to $\phi_h$ starts at next-to-leading order. The radial part reproduces $-a_1/r^5$, with $a_1$ the generating-function coefficient of Eq.~\eqref{eq:gensol}. The full maps, including the point-mass terms through 2PN and the tidal terms at next-to-leading order, are given in the Supplemental Material. The time derivatives of the harmonic variables entering the fluxes and modes, such as $\dot r_h$ and $\ddot r_h$, are obtained by differentiating these expressions along the conservative tidal \ac{eob} equations of motion.
\bibliography{refs}

\begin{thebibliography}{95}%
\makeatletter
\providecommand \@ifxundefined [1]{%
 \@ifx{#1\undefined}
}%
\providecommand \@ifnum [1]{%
 \ifnum #1\expandafter \@firstoftwo
 \else \expandafter \@secondoftwo
 \fi
}%
\providecommand \@ifx [1]{%
 \ifx #1\expandafter \@firstoftwo
 \else \expandafter \@secondoftwo
 \fi
}%
\providecommand \natexlab [1]{#1}%
\providecommand \enquote  [1]{``#1''}%
\providecommand \bibnamefont  [1]{#1}%
\providecommand \bibfnamefont [1]{#1}%
\providecommand \citenamefont [1]{#1}%
\providecommand \href@noop [0]{\@secondoftwo}%
\providecommand \href [0]{\begingroup \@sanitize@url \@href}%
\providecommand \@href[1]{\@@startlink{#1}\@@href}%
\providecommand \@@href[1]{\endgroup#1\@@endlink}%
\providecommand \@sanitize@url [0]{\catcode `\\12\catcode `\$12\catcode
  `\&12\catcode `\#12\catcode `\^12\catcode `\_12\catcode `\%12\relax}%
\providecommand \@@startlink[1]{}%
\providecommand \@@endlink[0]{}%
\providecommand \url  [0]{\begingroup\@sanitize@url \@url }%
\providecommand \@url [1]{\endgroup\@href {#1}{\urlprefix }}%
\providecommand \urlprefix  [0]{URL }%
\providecommand \Eprint [0]{\href }%
\providecommand \doibase [0]{https://doi.org/}%
\providecommand \selectlanguage [0]{\@gobble}%
\providecommand \bibinfo  [0]{\@secondoftwo}%
\providecommand \bibfield  [0]{\@secondoftwo}%
\providecommand \translation [1]{[#1]}%
\providecommand \BibitemOpen [0]{}%
\providecommand \bibitemStop [0]{}%
\providecommand \bibitemNoStop [0]{.\EOS\space}%
\providecommand \EOS [0]{\spacefactor3000\relax}%
\providecommand \BibitemShut  [1]{\csname bibitem#1\endcsname}%
\let\auto@bib@innerbib\@empty
\bibitem [{\citenamefont {Abbott}\ \emph {et~al.}(2016)\citenamefont {Abbott}
  \emph {et~al.}}]{LIGOScientific:2016aoc}%
  \BibitemOpen
  \bibfield  {author} {\bibinfo {author} {\bibfnamefont {B.~P.}\ \bibnamefont
  {Abbott}} \emph {et~al.} (\bibinfo {collaboration} {LIGO Scientific,
  Virgo}),\ }\bibfield  {title} {\bibinfo {title} {{Observation of
  Gravitational Waves from a Binary Black Hole Merger}},\ }\href
  {https://doi.org/10.1103/PhysRevLett.116.061102} {\bibfield  {journal}
  {\bibinfo  {journal} {Phys. Rev. Lett.}\ }\textbf {\bibinfo {volume} {116}},\
  \bibinfo {pages} {061102} (\bibinfo {year} {2016})},\ \Eprint
  {https://arxiv.org/abs/1602.03837} {arXiv:1602.03837 [gr-qc]} \BibitemShut
  {NoStop}%
\bibitem [{\citenamefont {Aasi}\ \emph {et~al.}(2015)\citenamefont {Aasi} \emph
  {et~al.}}]{LIGOScientific:2014pky}%
  \BibitemOpen
  \bibfield  {author} {\bibinfo {author} {\bibfnamefont {J.}~\bibnamefont
  {Aasi}} \emph {et~al.} (\bibinfo {collaboration} {LIGO Scientific}),\
  }\bibfield  {title} {\bibinfo {title} {{Advanced LIGO}},\ }\href
  {https://doi.org/10.1088/0264-9381/32/7/074001} {\bibfield  {journal}
  {\bibinfo  {journal} {Class. Quant. Grav.}\ }\textbf {\bibinfo {volume}
  {32}},\ \bibinfo {pages} {074001} (\bibinfo {year} {2015})},\ \Eprint
  {https://arxiv.org/abs/1411.4547} {arXiv:1411.4547 [gr-qc]} \BibitemShut
  {NoStop}%
\bibitem [{\citenamefont {Acernese}\ \emph {et~al.}(2015)\citenamefont
  {Acernese} \emph {et~al.}}]{VIRGO:2014yos}%
  \BibitemOpen
  \bibfield  {author} {\bibinfo {author} {\bibfnamefont {F.}~\bibnamefont
  {Acernese}} \emph {et~al.} (\bibinfo {collaboration} {VIRGO}),\ }\bibfield
  {title} {\bibinfo {title} {{Advanced Virgo: a second-generation
  interferometric gravitational wave detector}},\ }\href
  {https://doi.org/10.1088/0264-9381/32/2/024001} {\bibfield  {journal}
  {\bibinfo  {journal} {Class. Quant. Grav.}\ }\textbf {\bibinfo {volume}
  {32}},\ \bibinfo {pages} {024001} (\bibinfo {year} {2015})},\ \Eprint
  {https://arxiv.org/abs/1408.3978} {arXiv:1408.3978 [gr-qc]} \BibitemShut
  {NoStop}%
\bibitem [{\citenamefont {Akutsu}\ \emph {et~al.}(2021)\citenamefont {Akutsu}
  \emph {et~al.}}]{KAGRA:2020tym}%
  \BibitemOpen
  \bibfield  {author} {\bibinfo {author} {\bibfnamefont {T.}~\bibnamefont
  {Akutsu}} \emph {et~al.} (\bibinfo {collaboration} {KAGRA}),\ }\bibfield
  {title} {\bibinfo {title} {{Overview of KAGRA: Detector design and
  construction history}},\ }\href {https://doi.org/10.1093/ptep/ptaa125}
  {\bibfield  {journal} {\bibinfo  {journal} {PTEP}\ }\textbf {\bibinfo
  {volume} {2021}},\ \bibinfo {pages} {05A101} (\bibinfo {year} {2021})},\
  \Eprint {https://arxiv.org/abs/2005.05574} {arXiv:2005.05574
  [physics.ins-det]} \BibitemShut {NoStop}%
\bibitem [{\citenamefont {Abac}\ \emph
  {et~al.}(2026{\natexlab{a}})\citenamefont {Abac} \emph
  {et~al.}}]{LIGOScientific:2026wfs}%
  \BibitemOpen
  \bibfield  {author} {\bibinfo {author} {\bibfnamefont {A.~G.}\ \bibnamefont
  {Abac}} \emph {et~al.} (\bibinfo {collaboration} {LIGO Scientific, VIRGO,
  KAGRA}),\ }\bibfield  {title} {\bibinfo {title} {{GWTC-5.0: Observations from
  the Second Part of the Fourth LIGO-Virgo-KAGRA Observing Run and Updates to
  the Gravitational-Wave Transient Catalog}},\ }\href@noop {} {\  (\bibinfo
  {year} {2026}{\natexlab{a}})},\ \Eprint {https://arxiv.org/abs/2605.27225}
  {arXiv:2605.27225 [gr-qc]} \BibitemShut {NoStop}%
\bibitem [{\citenamefont {Abac}\ \emph
  {et~al.}(2026{\natexlab{b}})\citenamefont {Abac} \emph
  {et~al.}}]{LIGOScientific:2026sit}%
  \BibitemOpen
  \bibfield  {author} {\bibinfo {author} {\bibfnamefont {A.~G.}\ \bibnamefont
  {Abac}} \emph {et~al.} (\bibinfo {collaboration} {LIGO Scientific, VIRGO,
  KAGRA}),\ }\bibfield  {title} {\bibinfo {title} {{GWTC-5.0: An Introduction
  to Version 5.0 of the Gravitational-Wave Transient Catalog}},\ }\href@noop {}
  {\  (\bibinfo {year} {2026}{\natexlab{b}})},\ \Eprint
  {https://arxiv.org/abs/2605.27223} {arXiv:2605.27223 [gr-qc]} \BibitemShut
  {NoStop}%
\bibitem [{\citenamefont {Maggiore}\ \emph {et~al.}(2020)\citenamefont
  {Maggiore} \emph {et~al.}}]{Maggiore:2019uih}%
  \BibitemOpen
  \bibfield  {author} {\bibinfo {author} {\bibfnamefont {M.}~\bibnamefont
  {Maggiore}} \emph {et~al.},\ }\bibfield  {title} {\bibinfo {title} {{Science
  Case for the Einstein Telescope}},\ }\href
  {https://doi.org/10.1088/1475-7516/2020/03/050} {\bibfield  {journal}
  {\bibinfo  {journal} {JCAP}\ }\textbf {\bibinfo {volume} {03}},\ \bibinfo
  {pages} {050}},\ \Eprint {https://arxiv.org/abs/1912.02622} {arXiv:1912.02622
  [astro-ph.CO]} \BibitemShut {NoStop}%
\bibitem [{\citenamefont {Evans}\ \emph {et~al.}(2021)\citenamefont {Evans}
  \emph {et~al.}}]{Evans:2021gyd}%
  \BibitemOpen
  \bibfield  {author} {\bibinfo {author} {\bibfnamefont {M.}~\bibnamefont
  {Evans}} \emph {et~al.},\ }\bibfield  {title} {\bibinfo {title} {{A Horizon
  Study for Cosmic Explorer: Science, Observatories, and Community}},\
  }\href@noop {} {\  (\bibinfo {year} {2021})},\ \Eprint
  {https://arxiv.org/abs/2109.09882} {arXiv:2109.09882 [astro-ph.IM]}
  \BibitemShut {NoStop}%
\bibitem [{\citenamefont {Buonanno}\ and\ \citenamefont
  {Damour}(1999)}]{Buonanno:1998gg}%
  \BibitemOpen
  \bibfield  {author} {\bibinfo {author} {\bibfnamefont {A.}~\bibnamefont
  {Buonanno}}\ and\ \bibinfo {author} {\bibfnamefont {T.}~\bibnamefont
  {Damour}},\ }\bibfield  {title} {\bibinfo {title} {{Effective one-body
  approach to general relativistic two-body dynamics}},\ }\href
  {https://doi.org/10.1103/PhysRevD.59.084006} {\bibfield  {journal} {\bibinfo
  {journal} {Phys. Rev.}\ }\textbf {\bibinfo {volume} {D59}},\ \bibinfo {pages}
  {084006} (\bibinfo {year} {1999})},\ \Eprint
  {https://arxiv.org/abs/gr-qc/9811091} {arXiv:gr-qc/9811091} \BibitemShut
  {NoStop}%
\bibitem [{\citenamefont {Buonanno}\ and\ \citenamefont
  {Damour}(2000)}]{Buonanno:2000ef}%
  \BibitemOpen
  \bibfield  {author} {\bibinfo {author} {\bibfnamefont {A.}~\bibnamefont
  {Buonanno}}\ and\ \bibinfo {author} {\bibfnamefont {T.}~\bibnamefont
  {Damour}},\ }\bibfield  {title} {\bibinfo {title} {{Transition from inspiral
  to plunge in binary black hole coalescences}},\ }\href
  {https://doi.org/10.1103/PhysRevD.62.064015} {\bibfield  {journal} {\bibinfo
  {journal} {Phys. Rev.}\ }\textbf {\bibinfo {volume} {D62}},\ \bibinfo {pages}
  {064015} (\bibinfo {year} {2000})},\ \Eprint
  {https://arxiv.org/abs/gr-qc/0001013} {arXiv:gr-qc/0001013} \BibitemShut
  {NoStop}%
\bibitem [{\citenamefont {Flanagan}\ and\ \citenamefont
  {Hinderer}(2008)}]{Flanagan:2007ix}%
  \BibitemOpen
  \bibfield  {author} {\bibinfo {author} {\bibfnamefont {E.~E.}\ \bibnamefont
  {Flanagan}}\ and\ \bibinfo {author} {\bibfnamefont {T.}~\bibnamefont
  {Hinderer}},\ }\bibfield  {title} {\bibinfo {title} {{Constraining neutron
  star tidal Love numbers with gravitational wave detectors}},\ }\href
  {https://doi.org/10.1103/PhysRevD.77.021502} {\bibfield  {journal} {\bibinfo
  {journal} {Phys.Rev.}\ }\textbf {\bibinfo {volume} {D77}},\ \bibinfo {pages}
  {021502} (\bibinfo {year} {2008})},\ \Eprint
  {https://arxiv.org/abs/0709.1915} {arXiv:0709.1915 [astro-ph]} \BibitemShut
  {NoStop}%
\bibitem [{\citenamefont {Binnington}\ and\ \citenamefont
  {Poisson}(2009)}]{Binnington:2009bb}%
  \BibitemOpen
  \bibfield  {author} {\bibinfo {author} {\bibfnamefont {T.}~\bibnamefont
  {Binnington}}\ and\ \bibinfo {author} {\bibfnamefont {E.}~\bibnamefont
  {Poisson}},\ }\bibfield  {title} {\bibinfo {title} {{Relativistic theory of
  tidal Love numbers}},\ }\href {https://doi.org/10.1103/PhysRevD.80.084018}
  {\bibfield  {journal} {\bibinfo  {journal} {Phys. Rev.}\ }\textbf {\bibinfo
  {volume} {D80}},\ \bibinfo {pages} {084018} (\bibinfo {year} {2009})},\
  \Eprint {https://arxiv.org/abs/0906.1366} {arXiv:0906.1366 [gr-qc]}
  \BibitemShut {NoStop}%
\bibitem [{\citenamefont {Damour}\ and\ \citenamefont
  {Nagar}(2010)}]{Damour:2009wj}%
  \BibitemOpen
  \bibfield  {author} {\bibinfo {author} {\bibfnamefont {T.}~\bibnamefont
  {Damour}}\ and\ \bibinfo {author} {\bibfnamefont {A.}~\bibnamefont {Nagar}},\
  }\bibfield  {title} {\bibinfo {title} {{Effective One Body description of
  tidal effects in inspiralling compact binaries}},\ }\href
  {https://doi.org/10.1103/PhysRevD.81.084016} {\bibfield  {journal} {\bibinfo
  {journal} {Phys. Rev. D}\ }\textbf {\bibinfo {volume} {81}},\ \bibinfo
  {pages} {084016} (\bibinfo {year} {2010})},\ \Eprint
  {https://arxiv.org/abs/0911.5041} {arXiv:0911.5041 [gr-qc]} \BibitemShut
  {NoStop}%
\bibitem [{\citenamefont {Bini}\ \emph {et~al.}(2012)\citenamefont {Bini},
  \citenamefont {Damour},\ and\ \citenamefont {Faye}}]{Bini:2012gu}%
  \BibitemOpen
  \bibfield  {author} {\bibinfo {author} {\bibfnamefont {D.}~\bibnamefont
  {Bini}}, \bibinfo {author} {\bibfnamefont {T.}~\bibnamefont {Damour}},\ and\
  \bibinfo {author} {\bibfnamefont {G.}~\bibnamefont {Faye}},\ }\bibfield
  {title} {\bibinfo {title} {{Effective action approach to higher-order
  relativistic tidal interactions in binary systems and their effective one
  body description}},\ }\href {https://doi.org/10.1103/PhysRevD.85.124034}
  {\bibfield  {journal} {\bibinfo  {journal} {Phys. Rev. D}\ }\textbf {\bibinfo
  {volume} {85}},\ \bibinfo {pages} {124034} (\bibinfo {year} {2012})},\
  \Eprint {https://arxiv.org/abs/1202.3565} {arXiv:1202.3565 [gr-qc]}
  \BibitemShut {NoStop}%
\bibitem [{\citenamefont {Vines}\ and\ \citenamefont
  {Flanagan}(2010)}]{Vines:2010ca}%
  \BibitemOpen
  \bibfield  {author} {\bibinfo {author} {\bibfnamefont {J.~E.}\ \bibnamefont
  {Vines}}\ and\ \bibinfo {author} {\bibfnamefont {E.~E.}\ \bibnamefont
  {Flanagan}},\ }\bibfield  {title} {\bibinfo {title} {{Post-1-Newtonian
  quadrupole tidal interactions in binary systems}},\ }\href
  {https://doi.org/10.1103/PhysRevD.88.024046} {\bibfield  {journal} {\bibinfo
  {journal} {Phys. Rev.}\ }\textbf {\bibinfo {volume} {D88}},\ \bibinfo {pages}
  {024046} (\bibinfo {year} {2010})},\ \Eprint
  {https://arxiv.org/abs/1009.4919} {arXiv:1009.4919 [gr-qc]} \BibitemShut
  {NoStop}%
\bibitem [{\citenamefont {Gamba}\ \emph {et~al.}(2023)\citenamefont {Gamba}
  \emph {et~al.}}]{Gamba:2023mww}%
  \BibitemOpen
  \bibfield  {author} {\bibinfo {author} {\bibfnamefont {R.}~\bibnamefont
  {Gamba}} \emph {et~al.},\ }\bibfield  {title} {\bibinfo {title}
  {{Analytically improved and numerical-relativity informed effective-one-body
  model for coalescing binary neutron stars}},\ }\href@noop {} {\  (\bibinfo
  {year} {2023})},\ \Eprint {https://arxiv.org/abs/2307.15125}
  {arXiv:2307.15125 [gr-qc]} \BibitemShut {NoStop}%
\bibitem [{\citenamefont {Schulze}\ \emph {et~al.}(2026)\citenamefont
  {Schulze}, \citenamefont {Bernuzzi}, \citenamefont {Rettegno}, \citenamefont
  {Fontbut{\'e}}, \citenamefont {Placidi},\ and\ \citenamefont
  {Damour}}]{Schulze:2026ewu}%
  \BibitemOpen
  \bibfield  {author} {\bibinfo {author} {\bibfnamefont {M.}~\bibnamefont
  {Schulze}}, \bibinfo {author} {\bibfnamefont {S.}~\bibnamefont {Bernuzzi}},
  \bibinfo {author} {\bibfnamefont {P.}~\bibnamefont {Rettegno}}, \bibinfo
  {author} {\bibfnamefont {J.}~\bibnamefont {Fontbut{\'e}}}, \bibinfo {author}
  {\bibfnamefont {A.}~\bibnamefont {Placidi}},\ and\ \bibinfo {author}
  {\bibfnamefont {T.}~\bibnamefont {Damour}},\ }\bibfield  {title} {\bibinfo
  {title} {{High-order effective-one-body tidal interactions and gravitational
  scattering}},\ }\href {https://doi.org/10.1103/j9pp-dlrz} {\bibfield
  {journal} {\bibinfo  {journal} {Phys. Rev. D}\ }\textbf {\bibinfo {volume}
  {113}},\ \bibinfo {pages} {104027} (\bibinfo {year} {2026})},\ \Eprint
  {https://arxiv.org/abs/2603.22467} {arXiv:2603.22467 [gr-qc]} \BibitemShut
  {NoStop}%
\bibitem [{\citenamefont {Steinhoff}\ \emph {et~al.}(2016)\citenamefont
  {Steinhoff}, \citenamefont {Hinderer}, \citenamefont {Buonanno},\ and\
  \citenamefont {Taracchini}}]{Steinhoff:2016rfi}%
  \BibitemOpen
  \bibfield  {author} {\bibinfo {author} {\bibfnamefont {J.}~\bibnamefont
  {Steinhoff}}, \bibinfo {author} {\bibfnamefont {T.}~\bibnamefont {Hinderer}},
  \bibinfo {author} {\bibfnamefont {A.}~\bibnamefont {Buonanno}},\ and\
  \bibinfo {author} {\bibfnamefont {A.}~\bibnamefont {Taracchini}},\ }\bibfield
   {title} {\bibinfo {title} {{Dynamical Tides in General Relativity: Effective
  Action and Effective-One-Body Hamiltonian}},\ }\href
  {https://doi.org/10.1103/PhysRevD.94.104028} {\bibfield  {journal} {\bibinfo
  {journal} {Phys. Rev.}\ }\textbf {\bibinfo {volume} {D94}},\ \bibinfo {pages}
  {104028} (\bibinfo {year} {2016})},\ \Eprint
  {https://arxiv.org/abs/1608.01907} {arXiv:1608.01907 [gr-qc]} \BibitemShut
  {NoStop}%
\bibitem [{\citenamefont {Steinhoff}\ \emph {et~al.}(2021)\citenamefont
  {Steinhoff}, \citenamefont {Hinderer}, \citenamefont {Dietrich},\ and\
  \citenamefont {Foucart}}]{Steinhoff:2021dsn}%
  \BibitemOpen
  \bibfield  {author} {\bibinfo {author} {\bibfnamefont {J.}~\bibnamefont
  {Steinhoff}}, \bibinfo {author} {\bibfnamefont {T.}~\bibnamefont {Hinderer}},
  \bibinfo {author} {\bibfnamefont {T.}~\bibnamefont {Dietrich}},\ and\
  \bibinfo {author} {\bibfnamefont {F.}~\bibnamefont {Foucart}},\ }\bibfield
  {title} {\bibinfo {title} {{Spin effects on neutron star fundamental-mode
  dynamical tides: Phenomenology and comparison to numerical simulations}},\
  }\href {https://doi.org/10.1103/PhysRevResearch.3.033129} {\bibfield
  {journal} {\bibinfo  {journal} {Phys. Rev. Res.}\ }\textbf {\bibinfo {volume}
  {3}},\ \bibinfo {pages} {033129} (\bibinfo {year} {2021})},\ \Eprint
  {https://arxiv.org/abs/2103.06100} {arXiv:2103.06100 [gr-qc]} \BibitemShut
  {NoStop}%
\bibitem [{\citenamefont {Yu}\ and\ \citenamefont {Lau}(2025)}]{Yu:2025ptm}%
  \BibitemOpen
  \bibfield  {author} {\bibinfo {author} {\bibfnamefont {H.}~\bibnamefont
  {Yu}}\ and\ \bibinfo {author} {\bibfnamefont {S.~Y.}\ \bibnamefont {Lau}},\
  }\bibfield  {title} {\bibinfo {title} {{Effective-one-body model for
  coalescing binary neutron stars: Incorporating tidal spin and enhanced
  radiation from dynamical tides}},\ }\href
  {https://doi.org/10.1103/PhysRevD.111.084029} {\bibfield  {journal} {\bibinfo
   {journal} {Phys. Rev. D}\ }\textbf {\bibinfo {volume} {111}},\ \bibinfo
  {pages} {084029} (\bibinfo {year} {2025})},\ \Eprint
  {https://arxiv.org/abs/2501.13064} {arXiv:2501.13064 [gr-qc]} \BibitemShut
  {NoStop}%
\bibitem [{\citenamefont {Damour}\ \emph {et~al.}(2012)\citenamefont {Damour},
  \citenamefont {Nagar},\ and\ \citenamefont {Villain}}]{Damour:2012yf}%
  \BibitemOpen
  \bibfield  {author} {\bibinfo {author} {\bibfnamefont {T.}~\bibnamefont
  {Damour}}, \bibinfo {author} {\bibfnamefont {A.}~\bibnamefont {Nagar}},\ and\
  \bibinfo {author} {\bibfnamefont {L.}~\bibnamefont {Villain}},\ }\bibfield
  {title} {\bibinfo {title} {{Measurability of the tidal polarizability of
  neutron stars in late-inspiral gravitational-wave signals}},\ }\href
  {https://doi.org/10.1103/PhysRevD.85.123007} {\bibfield  {journal} {\bibinfo
  {journal} {Phys.Rev.}\ }\textbf {\bibinfo {volume} {D85}},\ \bibinfo {pages}
  {123007} (\bibinfo {year} {2012})},\ \Eprint
  {https://arxiv.org/abs/1203.4352} {arXiv:1203.4352 [gr-qc]} \BibitemShut
  {NoStop}%
\bibitem [{\citenamefont {Henry}\ \emph
  {et~al.}(2020{\natexlab{a}})\citenamefont {Henry}, \citenamefont {Faye},\
  and\ \citenamefont {Blanchet}}]{Henry:2020ski}%
  \BibitemOpen
  \bibfield  {author} {\bibinfo {author} {\bibfnamefont {Q.}~\bibnamefont
  {Henry}}, \bibinfo {author} {\bibfnamefont {G.}~\bibnamefont {Faye}},\ and\
  \bibinfo {author} {\bibfnamefont {L.}~\bibnamefont {Blanchet}},\ }\bibfield
  {title} {\bibinfo {title} {{Tidal effects in the gravitational-wave phase
  evolution of compact binary systems to next-to-next-to-leading post-Newtonian
  order}},\ }\href {https://doi.org/10.1103/PhysRevD.102.044033} {\bibfield
  {journal} {\bibinfo  {journal} {Phys. Rev. D}\ }\textbf {\bibinfo {volume}
  {102}},\ \bibinfo {pages} {044033} (\bibinfo {year} {2020}{\natexlab{a}})},\
  \Eprint {https://arxiv.org/abs/2005.13367} {arXiv:2005.13367 [gr-qc]}
  \BibitemShut {NoStop}%
\bibitem [{\citenamefont {Dones}\ \emph {et~al.}(2025)\citenamefont {Dones},
  \citenamefont {Henry},\ and\ \citenamefont {Bernard}}]{Dones:2024odv}%
  \BibitemOpen
  \bibfield  {author} {\bibinfo {author} {\bibfnamefont {E.}~\bibnamefont
  {Dones}}, \bibinfo {author} {\bibfnamefont {Q.}~\bibnamefont {Henry}},\ and\
  \bibinfo {author} {\bibfnamefont {L.}~\bibnamefont {Bernard}},\ }\bibfield
  {title} {\bibinfo {title} {{Tidal contributions to the full gravitational
  waveform to the second-and-a-half post-Newtonian order}},\ }\href
  {https://doi.org/10.1103/PhysRevD.111.084043} {\bibfield  {journal} {\bibinfo
   {journal} {Phys. Rev. D}\ }\textbf {\bibinfo {volume} {111}},\ \bibinfo
  {pages} {084043} (\bibinfo {year} {2025})},\ \Eprint
  {https://arxiv.org/abs/2412.14249} {arXiv:2412.14249 [gr-qc]} \BibitemShut
  {NoStop}%
\bibitem [{\citenamefont {Dietrich}\ and\ \citenamefont
  {Hinderer}(2017)}]{Dietrich:2017feu}%
  \BibitemOpen
  \bibfield  {author} {\bibinfo {author} {\bibfnamefont {T.}~\bibnamefont
  {Dietrich}}\ and\ \bibinfo {author} {\bibfnamefont {T.}~\bibnamefont
  {Hinderer}},\ }\bibfield  {title} {\bibinfo {title} {{Comprehensive
  comparison of numerical relativity and effective-one-body results to inform
  improvements in waveform models for binary neutron star systems}},\ }\href
  {https://doi.org/10.1103/PhysRevD.95.124006} {\bibfield  {journal} {\bibinfo
  {journal} {Phys. Rev.}\ }\textbf {\bibinfo {volume} {D95}},\ \bibinfo {pages}
  {124006} (\bibinfo {year} {2017})},\ \Eprint
  {https://arxiv.org/abs/1702.02053} {arXiv:1702.02053 [gr-qc]} \BibitemShut
  {NoStop}%
\bibitem [{\citenamefont {Lee}\ \emph {et~al.}(2010)\citenamefont {Lee},
  \citenamefont {Ramirez-Ruiz},\ and\ \citenamefont {van~de Ven}}]{Lee:2009ca}%
  \BibitemOpen
  \bibfield  {author} {\bibinfo {author} {\bibfnamefont {W.~H.}\ \bibnamefont
  {Lee}}, \bibinfo {author} {\bibfnamefont {E.}~\bibnamefont {Ramirez-Ruiz}},\
  and\ \bibinfo {author} {\bibfnamefont {G.}~\bibnamefont {van~de Ven}},\
  }\bibfield  {title} {\bibinfo {title} {{Short gamma-ray bursts from
  dynamically-assembled compact binaries in globular clusters: pathways, rates,
  hydrodynamics and cosmological setting}},\ }\href
  {https://doi.org/10.1088/0004-637X/720/1/953} {\bibfield  {journal} {\bibinfo
   {journal} {Astrophys.J.}\ }\textbf {\bibinfo {volume} {720}},\ \bibinfo
  {pages} {953} (\bibinfo {year} {2010})},\ \Eprint
  {https://arxiv.org/abs/0909.2884} {arXiv:0909.2884 [astro-ph.HE]}
  \BibitemShut {NoStop}%
\bibitem [{\citenamefont {Samsing}\ \emph {et~al.}(2014)\citenamefont
  {Samsing}, \citenamefont {MacLeod},\ and\ \citenamefont
  {Ramirez-Ruiz}}]{Samsing:2013kua}%
  \BibitemOpen
  \bibfield  {author} {\bibinfo {author} {\bibfnamefont {J.}~\bibnamefont
  {Samsing}}, \bibinfo {author} {\bibfnamefont {M.}~\bibnamefont {MacLeod}},\
  and\ \bibinfo {author} {\bibfnamefont {E.}~\bibnamefont {Ramirez-Ruiz}},\
  }\bibfield  {title} {\bibinfo {title} {{The Formation of Eccentric Compact
  Binary Inspirals and the Role of Gravitational Wave Emission in Binary-Single
  Stellar Encounters}},\ }\href {https://doi.org/10.1088/0004-637X/784/1/71}
  {\bibfield  {journal} {\bibinfo  {journal} {Astrophys. J.}\ }\textbf
  {\bibinfo {volume} {784}},\ \bibinfo {pages} {71} (\bibinfo {year} {2014})},\
  \Eprint {https://arxiv.org/abs/1308.2964} {arXiv:1308.2964 [astro-ph.HE]}
  \BibitemShut {NoStop}%
\bibitem [{\citenamefont {Abbott}\ \emph {et~al.}(2021)\citenamefont {Abbott}
  \emph {et~al.}}]{LIGOScientific:2021qlt}%
  \BibitemOpen
  \bibfield  {author} {\bibinfo {author} {\bibfnamefont {R.}~\bibnamefont
  {Abbott}} \emph {et~al.} (\bibinfo {collaboration} {LIGO Scientific, KAGRA,
  VIRGO}),\ }\bibfield  {title} {\bibinfo {title} {{Observation of
  Gravitational Waves from Two Neutron Star\textendash{}Black Hole
  Coalescences}},\ }\href {https://doi.org/10.3847/2041-8213/ac082e} {\bibfield
   {journal} {\bibinfo  {journal} {Astrophys. J. Lett.}\ }\textbf {\bibinfo
  {volume} {915}},\ \bibinfo {pages} {L5} (\bibinfo {year} {2021})},\ \Eprint
  {https://arxiv.org/abs/2106.15163} {arXiv:2106.15163 [astro-ph.HE]}
  \BibitemShut {NoStop}%
\bibitem [{\citenamefont {Morras}\ \emph
  {et~al.}(2026{\natexlab{a}})\citenamefont {Morras}, \citenamefont {Pratten},\
  and\ \citenamefont {Schmidt}}]{Morras:2025xfu}%
  \BibitemOpen
  \bibfield  {author} {\bibinfo {author} {\bibfnamefont {G.}~\bibnamefont
  {Morras}}, \bibinfo {author} {\bibfnamefont {G.}~\bibnamefont {Pratten}},\
  and\ \bibinfo {author} {\bibfnamefont {P.}~\bibnamefont {Schmidt}},\
  }\bibfield  {title} {\bibinfo {title} {{Orbital Eccentricity in a Neutron
  Star{\textendash}Black Hole Merger}},\ }\href
  {https://doi.org/10.3847/2041-8213/ae474c} {\bibfield  {journal} {\bibinfo
  {journal} {Astrophys. J. Lett.}\ }\textbf {\bibinfo {volume} {1000}},\
  \bibinfo {pages} {L2} (\bibinfo {year} {2026}{\natexlab{a}})},\ \Eprint
  {https://arxiv.org/abs/2503.15393} {arXiv:2503.15393 [astro-ph.HE]}
  \BibitemShut {NoStop}%
\bibitem [{\citenamefont {Planas}\ \emph {et~al.}(2025)\citenamefont {Planas},
  \citenamefont {Husa}, \citenamefont {Ramos-Buades},\ and\ \citenamefont
  {Valencia}}]{Planas:2025plq}%
  \BibitemOpen
  \bibfield  {author} {\bibinfo {author} {\bibfnamefont {M.~d.~L.}\
  \bibnamefont {Planas}}, \bibinfo {author} {\bibfnamefont {S.}~\bibnamefont
  {Husa}}, \bibinfo {author} {\bibfnamefont {A.}~\bibnamefont {Ramos-Buades}},\
  and\ \bibinfo {author} {\bibfnamefont {J.}~\bibnamefont {Valencia}},\
  }\bibfield  {title} {\bibinfo {title} {{First Eccentric
  Inspiral{\textendash}Merger{\textendash}Ringdown Analysis of Neutron
  Star{\textendash}Black Hole Mergers}},\ }\href
  {https://doi.org/10.3847/1538-4357/ae1d7d} {\bibfield  {journal} {\bibinfo
  {journal} {Astrophys. J.}\ }\textbf {\bibinfo {volume} {995}},\ \bibinfo
  {pages} {47} (\bibinfo {year} {2025})},\ \Eprint
  {https://arxiv.org/abs/2506.01760} {arXiv:2506.01760 [astro-ph.HE]}
  \BibitemShut {NoStop}%
\bibitem [{\citenamefont {Kacanja}\ \emph {et~al.}(2025)\citenamefont
  {Kacanja}, \citenamefont {Soni},\ and\ \citenamefont
  {Nitz}}]{Kacanja:2025kpr}%
  \BibitemOpen
  \bibfield  {author} {\bibinfo {author} {\bibfnamefont {K.}~\bibnamefont
  {Kacanja}}, \bibinfo {author} {\bibfnamefont {K.}~\bibnamefont {Soni}},\ and\
  \bibinfo {author} {\bibfnamefont {A.~H.}\ \bibnamefont {Nitz}},\ }\bibfield
  {title} {\bibinfo {title} {{Eccentricity signatures in
  LIGO-Virgo-KAGRA{\textquoteright}s binary neutron star and neutron-star black
  holes}},\ }\href {https://doi.org/10.1103/jnsc-783p} {\bibfield  {journal}
  {\bibinfo  {journal} {Phys. Rev. D}\ }\textbf {\bibinfo {volume} {112}},\
  \bibinfo {pages} {122007} (\bibinfo {year} {2025})},\ \Eprint
  {https://arxiv.org/abs/2508.00179} {arXiv:2508.00179 [gr-qc]} \BibitemShut
  {NoStop}%
\bibitem [{\citenamefont {Jan}\ \emph {et~al.}(2026)\citenamefont {Jan},
  \citenamefont {Tsao}, \citenamefont {O'Shaughnessy}, \citenamefont
  {Shoemaker},\ and\ \citenamefont {Laguna}}]{Jan:2025fps}%
  \BibitemOpen
  \bibfield  {author} {\bibinfo {author} {\bibfnamefont {A.}~\bibnamefont
  {Jan}}, \bibinfo {author} {\bibfnamefont {B.-J.}\ \bibnamefont {Tsao}},
  \bibinfo {author} {\bibfnamefont {R.}~\bibnamefont {O'Shaughnessy}}, \bibinfo
  {author} {\bibfnamefont {D.}~\bibnamefont {Shoemaker}},\ and\ \bibinfo
  {author} {\bibfnamefont {P.}~\bibnamefont {Laguna}},\ }\bibfield  {title}
  {\bibinfo {title} {{GW200105: A detailed study of eccentricity in the neutron
  star-black hole binary}},\ }\href {https://doi.org/10.1103/zjmc-117s}
  {\bibfield  {journal} {\bibinfo  {journal} {Phys. Rev. D}\ }\textbf {\bibinfo
  {volume} {113}},\ \bibinfo {pages} {024018} (\bibinfo {year} {2026})},\
  \Eprint {https://arxiv.org/abs/2508.12460} {arXiv:2508.12460 [gr-qc]}
  \BibitemShut {NoStop}%
\bibitem [{\citenamefont {Stegmann}\ and\ \citenamefont
  {Klencki}(2025)}]{Stegmann:2025clo}%
  \BibitemOpen
  \bibfield  {author} {\bibinfo {author} {\bibfnamefont {J.}~\bibnamefont
  {Stegmann}}\ and\ \bibinfo {author} {\bibfnamefont {J.}~\bibnamefont
  {Klencki}},\ }\bibfield  {title} {\bibinfo {title} {{Orbital Eccentricity and
  Spin{\textendash}Orbit Misalignment Are Evidence that Neutron
  Star{\textendash}Black Hole Mergers Form through Triple Star Evolution}},\
  }\href {https://doi.org/10.3847/2041-8213/ae055b} {\bibfield  {journal}
  {\bibinfo  {journal} {Astrophys. J. Lett.}\ }\textbf {\bibinfo {volume}
  {991}},\ \bibinfo {pages} {L54} (\bibinfo {year} {2025})},\ \Eprint
  {https://arxiv.org/abs/2506.09121} {arXiv:2506.09121 [astro-ph.HE]}
  \BibitemShut {NoStop}%
\bibitem [{\citenamefont {Romero-Shaw}\ \emph {et~al.}(2026)\citenamefont
  {Romero-Shaw}, \citenamefont {Stegmann}, \citenamefont {Morras},
  \citenamefont {Dorozsmai},\ and\ \citenamefont
  {Zevin}}]{Romero-Shaw:2025otx}%
  \BibitemOpen
  \bibfield  {author} {\bibinfo {author} {\bibfnamefont {I.}~\bibnamefont
  {Romero-Shaw}}, \bibinfo {author} {\bibfnamefont {J.}~\bibnamefont
  {Stegmann}}, \bibinfo {author} {\bibfnamefont {G.}~\bibnamefont {Morras}},
  \bibinfo {author} {\bibfnamefont {A.}~\bibnamefont {Dorozsmai}},\ and\
  \bibinfo {author} {\bibfnamefont {M.}~\bibnamefont {Zevin}},\ }\bibfield
  {title} {\bibinfo {title} {{Astrophysical implications of eccentricity in
  gravitational waves from neutron star-black hole binaries}},\ }\href
  {https://doi.org/10.1093/mnras/stag323} {\bibfield  {journal} {\bibinfo
  {journal} {Mon. Not. Roy. Astron. Soc.}\ }\textbf {\bibinfo {volume} {547}},\
  \bibinfo {pages} {stag323} (\bibinfo {year} {2026})},\ \Eprint
  {https://arxiv.org/abs/2512.16289} {arXiv:2512.16289 [astro-ph.HE]}
  \BibitemShut {NoStop}%
\bibitem [{\citenamefont {Bini}\ and\ \citenamefont
  {Damour}(2012)}]{Bini:2012ji}%
  \BibitemOpen
  \bibfield  {author} {\bibinfo {author} {\bibfnamefont {D.}~\bibnamefont
  {Bini}}\ and\ \bibinfo {author} {\bibfnamefont {T.}~\bibnamefont {Damour}},\
  }\bibfield  {title} {\bibinfo {title} {{Gravitational radiation reaction
  along general orbits in the effective one-body formalism}},\ }\href
  {https://doi.org/10.1103/PhysRevD.86.124012} {\bibfield  {journal} {\bibinfo
  {journal} {Phys.Rev.}\ }\textbf {\bibinfo {volume} {D86}},\ \bibinfo {pages}
  {124012} (\bibinfo {year} {2012})},\ \Eprint
  {https://arxiv.org/abs/1210.2834} {arXiv:1210.2834 [gr-qc]} \BibitemShut
  {NoStop}%
\bibitem [{\citenamefont {Placidi}\ \emph {et~al.}(2022)\citenamefont
  {Placidi}, \citenamefont {Albanesi}, \citenamefont {Nagar}, \citenamefont
  {Orselli}, \citenamefont {Bernuzzi},\ and\ \citenamefont
  {Grignani}}]{Placidi:2021rkh}%
  \BibitemOpen
  \bibfield  {author} {\bibinfo {author} {\bibfnamefont {A.}~\bibnamefont
  {Placidi}}, \bibinfo {author} {\bibfnamefont {S.}~\bibnamefont {Albanesi}},
  \bibinfo {author} {\bibfnamefont {A.}~\bibnamefont {Nagar}}, \bibinfo
  {author} {\bibfnamefont {M.}~\bibnamefont {Orselli}}, \bibinfo {author}
  {\bibfnamefont {S.}~\bibnamefont {Bernuzzi}},\ and\ \bibinfo {author}
  {\bibfnamefont {G.}~\bibnamefont {Grignani}},\ }\bibfield  {title} {\bibinfo
  {title} {{Exploiting Newton-factorized, 2PN-accurate waveform multipoles in
  effective-one-body models for spin-aligned noncircularized binaries}},\
  }\href {https://doi.org/10.1103/PhysRevD.105.104030} {\bibfield  {journal}
  {\bibinfo  {journal} {Phys. Rev. D}\ }\textbf {\bibinfo {volume} {105}},\
  \bibinfo {pages} {104030} (\bibinfo {year} {2022})},\ \Eprint
  {https://arxiv.org/abs/2112.05448} {arXiv:2112.05448 [gr-qc]} \BibitemShut
  {NoStop}%
\bibitem [{\citenamefont {Gamboa}\ \emph
  {et~al.}(2025{\natexlab{a}})\citenamefont {Gamboa}, \citenamefont {Khalil},\
  and\ \citenamefont {Buonanno}}]{Gamboa:2024imd}%
  \BibitemOpen
  \bibfield  {author} {\bibinfo {author} {\bibfnamefont {A.}~\bibnamefont
  {Gamboa}}, \bibinfo {author} {\bibfnamefont {M.}~\bibnamefont {Khalil}},\
  and\ \bibinfo {author} {\bibfnamefont {A.}~\bibnamefont {Buonanno}},\
  }\bibfield  {title} {\bibinfo {title} {{Third post-Newtonian dynamics for
  eccentric orbits and aligned spins in the effective-one-body waveform model
  seobnrv5ehm}},\ }\href {https://doi.org/10.1103/rb1c-nx5f} {\bibfield
  {journal} {\bibinfo  {journal} {Phys. Rev. D}\ }\textbf {\bibinfo {volume}
  {112}},\ \bibinfo {pages} {044037} (\bibinfo {year} {2025}{\natexlab{a}})},\
  \Eprint {https://arxiv.org/abs/2412.12831} {arXiv:2412.12831 [gr-qc]}
  \BibitemShut {NoStop}%
\bibitem [{\citenamefont {Nagar}\ \emph {et~al.}(2024)\citenamefont {Nagar},
  \citenamefont {Gamba}, \citenamefont {Rettegno}, \citenamefont {Fantini},\
  and\ \citenamefont {Bernuzzi}}]{Nagar:2024dzj}%
  \BibitemOpen
  \bibfield  {author} {\bibinfo {author} {\bibfnamefont {A.}~\bibnamefont
  {Nagar}}, \bibinfo {author} {\bibfnamefont {R.}~\bibnamefont {Gamba}},
  \bibinfo {author} {\bibfnamefont {P.}~\bibnamefont {Rettegno}}, \bibinfo
  {author} {\bibfnamefont {V.}~\bibnamefont {Fantini}},\ and\ \bibinfo {author}
  {\bibfnamefont {S.}~\bibnamefont {Bernuzzi}},\ }\bibfield  {title} {\bibinfo
  {title} {{Effective-one-body waveform model for noncircularized, planar,
  coalescing black hole binaries: The importance of radiation reaction}},\
  }\href {https://doi.org/10.1103/PhysRevD.110.084001} {\bibfield  {journal}
  {\bibinfo  {journal} {Phys. Rev. D}\ }\textbf {\bibinfo {volume} {110}},\
  \bibinfo {pages} {084001} (\bibinfo {year} {2024})},\ \Eprint
  {https://arxiv.org/abs/2404.05288} {arXiv:2404.05288 [gr-qc]} \BibitemShut
  {NoStop}%
\bibitem [{\citenamefont {Gamboa}\ \emph
  {et~al.}(2025{\natexlab{b}})\citenamefont {Gamboa} \emph
  {et~al.}}]{Gamboa:2024hli}%
  \BibitemOpen
  \bibfield  {author} {\bibinfo {author} {\bibfnamefont {A.}~\bibnamefont
  {Gamboa}} \emph {et~al.},\ }\bibfield  {title} {\bibinfo {title} {{Accurate
  waveforms for eccentric, aligned-spin binary black holes: The multipolar
  effective-one-body model seobnrv5ehm}},\ }\href
  {https://doi.org/10.1103/jxrc-z298} {\bibfield  {journal} {\bibinfo
  {journal} {Phys. Rev. D}\ }\textbf {\bibinfo {volume} {112}},\ \bibinfo
  {pages} {044038} (\bibinfo {year} {2025}{\natexlab{b}})},\ \Eprint
  {https://arxiv.org/abs/2412.12823} {arXiv:2412.12823 [gr-qc]} \BibitemShut
  {NoStop}%
\bibitem [{\citenamefont {Gamboa}\ \emph
  {et~al.}(2026{\natexlab{a}})\citenamefont {Gamboa} \emph
  {et~al.}}]{Gamboa:2026jht}%
  \BibitemOpen
  \bibfield  {author} {\bibinfo {author} {\bibfnamefont {A.}~\bibnamefont
  {Gamboa}} \emph {et~al.},\ }\bibfield  {title} {\bibinfo {title} {{Accurate
  waveforms for generic planar-orbit binary black holes: The multipolar
  effective-one-body model SEOBNRv6EHM}},\ }\href
  {https://doi.org/10.1103/shbg-989s} {\bibfield  {journal} {\bibinfo
  {journal} {Phys. Rev. D}\ }\textbf {\bibinfo {volume} {114}},\ \bibinfo
  {pages} {104010} (\bibinfo {year} {2026}{\natexlab{a}})},\ \Eprint
  {https://arxiv.org/abs/2605.28715} {arXiv:2605.28715 [gr-qc]} \BibitemShut
  {NoStop}%
\bibitem [{\citenamefont {Gamboa}\ \emph
  {et~al.}(2026{\natexlab{b}})\citenamefont {Gamboa}, \citenamefont {Pompili},
  \citenamefont {Buonanno}, \citenamefont {Sebastiani}, \citenamefont
  {Enficiaud}, \citenamefont {Boyle}, \citenamefont {Kidder}, \citenamefont
  {Pfeiffer}, \citenamefont {Ramos-Buades},\ and\ \citenamefont
  {Scheel}}]{Gamboa:2026ybr}%
  \BibitemOpen
  \bibfield  {author} {\bibinfo {author} {\bibfnamefont {A.}~\bibnamefont
  {Gamboa}}, \bibinfo {author} {\bibfnamefont {L.}~\bibnamefont {Pompili}},
  \bibinfo {author} {\bibfnamefont {A.}~\bibnamefont {Buonanno}}, \bibinfo
  {author} {\bibfnamefont {L.}~\bibnamefont {Sebastiani}}, \bibinfo {author}
  {\bibfnamefont {R.}~\bibnamefont {Enficiaud}}, \bibinfo {author}
  {\bibfnamefont {M.}~\bibnamefont {Boyle}}, \bibinfo {author} {\bibfnamefont
  {L.~E.}\ \bibnamefont {Kidder}}, \bibinfo {author} {\bibfnamefont {H.~P.}\
  \bibnamefont {Pfeiffer}}, \bibinfo {author} {\bibfnamefont {A.}~\bibnamefont
  {Ramos-Buades}},\ and\ \bibinfo {author} {\bibfnamefont {M.~A.}\ \bibnamefont
  {Scheel}},\ }\bibfield  {title} {\bibinfo {title} {{Enabling
  gravitational-wave astronomy with spin-precessing black holes on generic
  orbits}},\ }\href@noop {} {\  (\bibinfo {year} {2026}{\natexlab{b}})},\
  \Eprint {https://arxiv.org/abs/2609.01568} {arXiv:2609.01568 [gr-qc]}
  \BibitemShut {NoStop}%
\bibitem [{\citenamefont {Henry}(2026)}]{Henry:2026bqh}%
  \BibitemOpen
  \bibfield  {author} {\bibinfo {author} {\bibfnamefont {Q.}~\bibnamefont
  {Henry}},\ }\bibfield  {title} {\bibinfo {title} {{Adiabatic tides in compact
  binaries on quasi-elliptic orbits: Radiation at the second-and-a-half
  relative post-Newtonian order}},\ }\href@noop {} {\  (\bibinfo {year}
  {2026})},\ \Eprint {https://arxiv.org/abs/2601.01794} {arXiv:2601.01794
  [gr-qc]} \BibitemShut {NoStop}%
\bibitem [{\citenamefont {Markin}\ \emph {et~al.}(2026)\citenamefont {Markin},
  \citenamefont {Morr{\'a}s},\ and\ \citenamefont {Dietrich}}]{Markin:2026qff}%
  \BibitemOpen
  \bibfield  {author} {\bibinfo {author} {\bibfnamefont {I.}~\bibnamefont
  {Markin}}, \bibinfo {author} {\bibfnamefont {G.}~\bibnamefont {Morr{\'a}s}},\
  and\ \bibinfo {author} {\bibfnamefont {T.}~\bibnamefont {Dietrich}},\
  }\bibfield  {title} {\bibinfo {title} {{Numerical simulations of low-mass
  black hole-neutron star mergers with moderate eccentricities}},\ }\href@noop
  {} {\  (\bibinfo {year} {2026})},\ \Eprint {https://arxiv.org/abs/2610.21560}
  {arXiv:2610.21560 [gr-qc]} \BibitemShut {NoStop}%
\bibitem [{\citenamefont {Fontbut{\'e}}\ \emph {et~al.}(2025)\citenamefont
  {Fontbut{\'e}}, \citenamefont {Bernuzzi}, \citenamefont {Rettegno},
  \citenamefont {Albanesi},\ and\ \citenamefont {Tichy}}]{Fontbute:2025vdv}%
  \BibitemOpen
  \bibfield  {author} {\bibinfo {author} {\bibfnamefont {J.}~\bibnamefont
  {Fontbut{\'e}}}, \bibinfo {author} {\bibfnamefont {S.}~\bibnamefont
  {Bernuzzi}}, \bibinfo {author} {\bibfnamefont {P.}~\bibnamefont {Rettegno}},
  \bibinfo {author} {\bibfnamefont {S.}~\bibnamefont {Albanesi}},\ and\
  \bibinfo {author} {\bibfnamefont {W.}~\bibnamefont {Tichy}},\ }\bibfield
  {title} {\bibinfo {title} {{Gravitational scattering of two neutron stars}},\
  }\href {https://doi.org/10.1103/d7j1-wsp4} {\bibfield  {journal} {\bibinfo
  {journal} {Phys. Rev. D}\ }\textbf {\bibinfo {volume} {112}},\ \bibinfo
  {pages} {L121501} (\bibinfo {year} {2025})},\ \Eprint
  {https://arxiv.org/abs/2506.11204} {arXiv:2506.11204 [gr-qc]} \BibitemShut
  {NoStop}%
\bibitem [{\citenamefont {Henry}\ \emph
  {et~al.}(2020{\natexlab{b}})\citenamefont {Henry}, \citenamefont {Faye},\
  and\ \citenamefont {Blanchet}}]{Henry:2020pzq}%
  \BibitemOpen
  \bibfield  {author} {\bibinfo {author} {\bibfnamefont {Q.}~\bibnamefont
  {Henry}}, \bibinfo {author} {\bibfnamefont {G.}~\bibnamefont {Faye}},\ and\
  \bibinfo {author} {\bibfnamefont {L.}~\bibnamefont {Blanchet}},\ }\bibfield
  {title} {\bibinfo {title} {{Hamiltonian for tidal interactions in compact
  binary systems to next-to-next-to-leading post-Newtonian order}},\ }\href
  {https://doi.org/10.1103/PhysRevD.102.124074} {\bibfield  {journal} {\bibinfo
   {journal} {Phys. Rev. D}\ }\textbf {\bibinfo {volume} {102}},\ \bibinfo
  {pages} {124074} (\bibinfo {year} {2020}{\natexlab{b}})},\ \Eprint
  {https://arxiv.org/abs/2009.12332} {arXiv:2009.12332 [gr-qc]} \BibitemShut
  {NoStop}%
\bibitem [{\citenamefont {Henry}\ \emph
  {et~al.}(2020{\natexlab{c}})\citenamefont {Henry}, \citenamefont {Faye},\
  and\ \citenamefont {Blanchet}}]{Henry:2019xhg}%
  \BibitemOpen
  \bibfield  {author} {\bibinfo {author} {\bibfnamefont {Q.}~\bibnamefont
  {Henry}}, \bibinfo {author} {\bibfnamefont {G.}~\bibnamefont {Faye}},\ and\
  \bibinfo {author} {\bibfnamefont {L.}~\bibnamefont {Blanchet}},\ }\bibfield
  {title} {\bibinfo {title} {{Tidal effects in the equations of motion of
  compact binary systems to next-to-next-to-leading post-Newtonian order}},\
  }\href {https://doi.org/10.1103/PhysRevD.101.064047} {\bibfield  {journal}
  {\bibinfo  {journal} {Phys. Rev. D}\ }\textbf {\bibinfo {volume} {101}},\
  \bibinfo {pages} {064047} (\bibinfo {year} {2020}{\natexlab{c}})},\ \Eprint
  {https://arxiv.org/abs/1912.01920} {arXiv:1912.01920 [gr-qc]} \BibitemShut
  {NoStop}%
\bibitem [{\citenamefont {Damour}\ \emph {et~al.}(2000)\citenamefont {Damour},
  \citenamefont {Jaranowski},\ and\ \citenamefont
  {Sch{\"a}fer}}]{Damour:2000we}%
  \BibitemOpen
  \bibfield  {author} {\bibinfo {author} {\bibfnamefont {T.}~\bibnamefont
  {Damour}}, \bibinfo {author} {\bibfnamefont {P.}~\bibnamefont {Jaranowski}},\
  and\ \bibinfo {author} {\bibfnamefont {G.}~\bibnamefont {Sch{\"a}fer}},\
  }\bibfield  {title} {\bibinfo {title} {{On the determination of the last
  stable orbit for circular general relativistic binaries at the third
  postNewtonian approximation}},\ }\href
  {https://doi.org/10.1103/PhysRevD.62.084011} {\bibfield  {journal} {\bibinfo
  {journal} {Phys. Rev.}\ }\textbf {\bibinfo {volume} {D62}},\ \bibinfo {pages}
  {084011} (\bibinfo {year} {2000})},\ \Eprint
  {https://arxiv.org/abs/gr-qc/0005034} {arXiv:gr-qc/0005034 [gr-qc]}
  \BibitemShut {NoStop}%
\bibitem [{\citenamefont {Iyer}\ and\ \citenamefont
  {Will}(1993)}]{Iyer:1993xi}%
  \BibitemOpen
  \bibfield  {author} {\bibinfo {author} {\bibfnamefont {B.~R.}\ \bibnamefont
  {Iyer}}\ and\ \bibinfo {author} {\bibfnamefont {C.~M.}\ \bibnamefont
  {Will}},\ }\bibfield  {title} {\bibinfo {title} {{Post-Newtonian
  gravitational radiation reaction for two-body systems}},\ }\href
  {https://doi.org/10.1103/PhysRevLett.70.113} {\bibfield  {journal} {\bibinfo
  {journal} {Phys. Rev. Lett.}\ }\textbf {\bibinfo {volume} {70}},\ \bibinfo
  {pages} {113} (\bibinfo {year} {1993})}\BibitemShut {NoStop}%
\bibitem [{\citenamefont {Iyer}\ and\ \citenamefont
  {Will}(1995)}]{Iyer:1995rn}%
  \BibitemOpen
  \bibfield  {author} {\bibinfo {author} {\bibfnamefont {B.~R.}\ \bibnamefont
  {Iyer}}\ and\ \bibinfo {author} {\bibfnamefont {C.~M.}\ \bibnamefont
  {Will}},\ }\bibfield  {title} {\bibinfo {title} {{Post-Newtonian
  gravitational radiation reaction for two-body systems: Nonspinning bodies}},\
  }\href {https://doi.org/10.1103/PhysRevD.52.6882} {\bibfield  {journal}
  {\bibinfo  {journal} {Phys. Rev. D}\ }\textbf {\bibinfo {volume} {52}},\
  \bibinfo {pages} {6882} (\bibinfo {year} {1995})}\BibitemShut {NoStop}%
\bibitem [{\citenamefont {Buonanno}\ \emph {et~al.}(2006)\citenamefont
  {Buonanno}, \citenamefont {Chen},\ and\ \citenamefont
  {Damour}}]{Buonanno:2005xu}%
  \BibitemOpen
  \bibfield  {author} {\bibinfo {author} {\bibfnamefont {A.}~\bibnamefont
  {Buonanno}}, \bibinfo {author} {\bibfnamefont {Y.}~\bibnamefont {Chen}},\
  and\ \bibinfo {author} {\bibfnamefont {T.}~\bibnamefont {Damour}},\
  }\bibfield  {title} {\bibinfo {title} {{Transition from inspiral to plunge in
  precessing binaries of spinning black holes}},\ }\href
  {https://doi.org/10.1103/PhysRevD.74.104005} {\bibfield  {journal} {\bibinfo
  {journal} {Phys. Rev.}\ }\textbf {\bibinfo {volume} {D74}},\ \bibinfo {pages}
  {104005} (\bibinfo {year} {2006})},\ \Eprint
  {https://arxiv.org/abs/gr-qc/0508067} {arXiv:gr-qc/0508067} \BibitemShut
  {NoStop}%
\bibitem [{\citenamefont {Schott}(1915)}]{Schott}%
  \BibitemOpen
  \bibfield  {author} {\bibinfo {author} {\bibfnamefont {G.}~\bibnamefont
  {Schott}},\ }\bibfield  {title} {\bibinfo {title} {Vi. on the motion of the
  lorentz electron},\ }\href {https://doi.org/10.1080/14786440108635280}
  {\bibfield  {journal} {\bibinfo  {journal} {The London, Edinburgh, and Dublin
  Philosophical Magazine and Journal of Science}\ }\textbf {\bibinfo {volume}
  {29}},\ \bibinfo {pages} {49} (\bibinfo {year} {1915})},\ \Eprint
  {https://arxiv.org/abs/https://doi.org/10.1080/14786440108635280}
  {https://doi.org/10.1080/14786440108635280} \BibitemShut {NoStop}%
\bibitem [{\citenamefont {Dietrich}\ \emph {et~al.}(2017)\citenamefont
  {Dietrich}, \citenamefont {Bernuzzi},\ and\ \citenamefont
  {Tichy}}]{Dietrich:2017aum}%
  \BibitemOpen
  \bibfield  {author} {\bibinfo {author} {\bibfnamefont {T.}~\bibnamefont
  {Dietrich}}, \bibinfo {author} {\bibfnamefont {S.}~\bibnamefont {Bernuzzi}},\
  and\ \bibinfo {author} {\bibfnamefont {W.}~\bibnamefont {Tichy}},\ }\bibfield
   {title} {\bibinfo {title} {{Closed-form tidal approximants for binary
  neutron star gravitational waveforms constructed from high-resolution
  numerical relativity simulations}},\ }\href
  {https://doi.org/10.1103/PhysRevD.96.121501} {\bibfield  {journal} {\bibinfo
  {journal} {Phys. Rev.}\ }\textbf {\bibinfo {volume} {D96}},\ \bibinfo {pages}
  {121501} (\bibinfo {year} {2017})},\ \Eprint
  {https://arxiv.org/abs/1706.02969} {arXiv:1706.02969 [gr-qc]} \BibitemShut
  {NoStop}%
\bibitem [{\citenamefont {Dietrich}\ \emph {et~al.}(2018)\citenamefont
  {Dietrich}, \citenamefont {Radice}, \citenamefont {Bernuzzi}, \citenamefont
  {Zappa}, \citenamefont {Perego}, \citenamefont {Brügmann}, \citenamefont
  {Chaurasia}, \citenamefont {Dudi}, \citenamefont {Tichy},\ and\ \citenamefont
  {Ujevic}}]{Dietrich:2018phi}%
  \BibitemOpen
  \bibfield  {author} {\bibinfo {author} {\bibfnamefont {T.}~\bibnamefont
  {Dietrich}}, \bibinfo {author} {\bibfnamefont {D.}~\bibnamefont {Radice}},
  \bibinfo {author} {\bibfnamefont {S.}~\bibnamefont {Bernuzzi}}, \bibinfo
  {author} {\bibfnamefont {F.}~\bibnamefont {Zappa}}, \bibinfo {author}
  {\bibfnamefont {A.}~\bibnamefont {Perego}}, \bibinfo {author} {\bibfnamefont
  {B.}~\bibnamefont {Brügmann}}, \bibinfo {author} {\bibfnamefont {S.~V.}\
  \bibnamefont {Chaurasia}}, \bibinfo {author} {\bibfnamefont {R.}~\bibnamefont
  {Dudi}}, \bibinfo {author} {\bibfnamefont {W.}~\bibnamefont {Tichy}},\ and\
  \bibinfo {author} {\bibfnamefont {M.}~\bibnamefont {Ujevic}},\ }\bibfield
  {title} {\bibinfo {title} {{CoRe database of binary neutron star merger
  waveforms}},\ }\href {https://doi.org/10.1088/1361-6382/aaebc0} {\bibfield
  {journal} {\bibinfo  {journal} {Class. Quant. Grav.}\ }\textbf {\bibinfo
  {volume} {35}},\ \bibinfo {pages} {24LT01} (\bibinfo {year} {2018})},\
  \Eprint {https://arxiv.org/abs/1806.01625} {arXiv:1806.01625 [gr-qc]}
  \BibitemShut {NoStop}%
\bibitem [{\citenamefont {Gonzalez}\ \emph {et~al.}(2023)\citenamefont
  {Gonzalez} \emph {et~al.}}]{Gonzalez:2022mgo}%
  \BibitemOpen
  \bibfield  {author} {\bibinfo {author} {\bibfnamefont {A.}~\bibnamefont
  {Gonzalez}} \emph {et~al.},\ }\bibfield  {title} {\bibinfo {title} {{Second
  release of the CoRe database of binary neutron star merger waveforms}},\
  }\href {https://doi.org/10.1088/1361-6382/acc231} {\bibfield  {journal}
  {\bibinfo  {journal} {Class. Quant. Grav.}\ }\textbf {\bibinfo {volume}
  {40}},\ \bibinfo {pages} {085011} (\bibinfo {year} {2023})},\ \Eprint
  {https://arxiv.org/abs/2210.16366} {arXiv:2210.16366 [gr-qc]} \BibitemShut
  {NoStop}%
\bibitem [{\citenamefont {Kiuchi}\ \emph {et~al.}(2017)\citenamefont {Kiuchi},
  \citenamefont {Kawaguchi}, \citenamefont {Kyutoku}, \citenamefont
  {Sekiguchi}, \citenamefont {Shibata},\ and\ \citenamefont
  {Taniguchi}}]{Kiuchi:2017pte}%
  \BibitemOpen
  \bibfield  {author} {\bibinfo {author} {\bibfnamefont {K.}~\bibnamefont
  {Kiuchi}}, \bibinfo {author} {\bibfnamefont {K.}~\bibnamefont {Kawaguchi}},
  \bibinfo {author} {\bibfnamefont {K.}~\bibnamefont {Kyutoku}}, \bibinfo
  {author} {\bibfnamefont {Y.}~\bibnamefont {Sekiguchi}}, \bibinfo {author}
  {\bibfnamefont {M.}~\bibnamefont {Shibata}},\ and\ \bibinfo {author}
  {\bibfnamefont {K.}~\bibnamefont {Taniguchi}},\ }\bibfield  {title} {\bibinfo
  {title} {{Sub-radian-accuracy gravitational waveforms of coalescing binary
  neutron stars in numerical relativity}},\ }\href
  {https://doi.org/10.1103/PhysRevD.96.084060} {\bibfield  {journal} {\bibinfo
  {journal} {Phys. Rev.}\ }\textbf {\bibinfo {volume} {D96}},\ \bibinfo {pages}
  {084060} (\bibinfo {year} {2017})},\ \Eprint
  {https://arxiv.org/abs/1708.08926} {arXiv:1708.08926 [astro-ph.HE]}
  \BibitemShut {NoStop}%
\bibitem [{\citenamefont {Chaurasia}\ \emph {et~al.}(2018)\citenamefont
  {Chaurasia}, \citenamefont {Dietrich}, \citenamefont {Johnson-McDaniel},
  \citenamefont {Ujevic}, \citenamefont {Tichy},\ and\ \citenamefont
  {Br\"ugmann}}]{Chaurasia:2018zhg}%
  \BibitemOpen
  \bibfield  {author} {\bibinfo {author} {\bibfnamefont {S.~V.}\ \bibnamefont
  {Chaurasia}}, \bibinfo {author} {\bibfnamefont {T.}~\bibnamefont {Dietrich}},
  \bibinfo {author} {\bibfnamefont {N.~K.}\ \bibnamefont {Johnson-McDaniel}},
  \bibinfo {author} {\bibfnamefont {M.}~\bibnamefont {Ujevic}}, \bibinfo
  {author} {\bibfnamefont {W.}~\bibnamefont {Tichy}},\ and\ \bibinfo {author}
  {\bibfnamefont {B.}~\bibnamefont {Br\"ugmann}},\ }\bibfield  {title}
  {\bibinfo {title} {{Gravitational waves and mass ejecta from binary neutron
  star mergers: Effect of large eccentricities}},\ }\href
  {https://doi.org/10.1103/PhysRevD.98.104005} {\bibfield  {journal} {\bibinfo
  {journal} {Phys. Rev. D}\ }\textbf {\bibinfo {volume} {98}},\ \bibinfo
  {pages} {104005} (\bibinfo {year} {2018})},\ \Eprint
  {https://arxiv.org/abs/1807.06857} {arXiv:1807.06857 [gr-qc]} \BibitemShut
  {NoStop}%
\bibitem [{\citenamefont {Damour}\ and\ \citenamefont
  {Nagar}(2007)}]{Damour:2007xr}%
  \BibitemOpen
  \bibfield  {author} {\bibinfo {author} {\bibfnamefont {T.}~\bibnamefont
  {Damour}}\ and\ \bibinfo {author} {\bibfnamefont {A.}~\bibnamefont {Nagar}},\
  }\bibfield  {title} {\bibinfo {title} {{Faithful Effective-One-Body waveforms
  of small-mass-ratio coalescing black-hole binaries}},\ }\href
  {https://doi.org/10.1103/PhysRevD.76.064028} {\bibfield  {journal} {\bibinfo
  {journal} {Phys. Rev.}\ }\textbf {\bibinfo {volume} {D76}},\ \bibinfo {pages}
  {064028} (\bibinfo {year} {2007})},\ \Eprint
  {https://arxiv.org/abs/0705.2519} {arXiv:0705.2519 [gr-qc]} \BibitemShut
  {NoStop}%
\bibitem [{\citenamefont {Damour}\ \emph {et~al.}(2009)\citenamefont {Damour},
  \citenamefont {Iyer},\ and\ \citenamefont {Nagar}}]{Damour:2008gu}%
  \BibitemOpen
  \bibfield  {author} {\bibinfo {author} {\bibfnamefont {T.}~\bibnamefont
  {Damour}}, \bibinfo {author} {\bibfnamefont {B.~R.}\ \bibnamefont {Iyer}},\
  and\ \bibinfo {author} {\bibfnamefont {A.}~\bibnamefont {Nagar}},\ }\bibfield
   {title} {\bibinfo {title} {{Improved resummation of post-Newtonian
  multipolar waveforms from circularized compact binaries}},\ }\href
  {https://doi.org/10.1103/PhysRevD.79.064004} {\bibfield  {journal} {\bibinfo
  {journal} {Phys. Rev.}\ }\textbf {\bibinfo {volume} {D79}},\ \bibinfo {pages}
  {064004} (\bibinfo {year} {2009})},\ \Eprint
  {https://arxiv.org/abs/0811.2069} {arXiv:0811.2069 [gr-qc]} \BibitemShut
  {NoStop}%
\bibitem [{\citenamefont {Pan}\ \emph {et~al.}(2011)\citenamefont {Pan},
  \citenamefont {Buonanno}, \citenamefont {Fujita}, \citenamefont {Racine},\
  and\ \citenamefont {Tagoshi}}]{Pan:2010hz}%
  \BibitemOpen
  \bibfield  {author} {\bibinfo {author} {\bibfnamefont {Y.}~\bibnamefont
  {Pan}}, \bibinfo {author} {\bibfnamefont {A.}~\bibnamefont {Buonanno}},
  \bibinfo {author} {\bibfnamefont {R.}~\bibnamefont {Fujita}}, \bibinfo
  {author} {\bibfnamefont {E.}~\bibnamefont {Racine}},\ and\ \bibinfo {author}
  {\bibfnamefont {H.}~\bibnamefont {Tagoshi}},\ }\bibfield  {title} {\bibinfo
  {title} {{Post-Newtonian factorized multipolar waveforms for spinning,
  non-precessing black-hole binaries}},\ }\href
  {https://doi.org/10.1103/PhysRevD.83.064003} {\bibfield  {journal} {\bibinfo
  {journal} {Phys.Rev.}\ }\textbf {\bibinfo {volume} {D83}},\ \bibinfo {pages}
  {064003} (\bibinfo {year} {2011})},\ \Eprint
  {https://arxiv.org/abs/1006.0431} {arXiv:1006.0431 [gr-qc]} \BibitemShut
  {NoStop}%
\bibitem [{\citenamefont {Chiaramello}\ and\ \citenamefont
  {Nagar}(2020)}]{Chiaramello:2020ehz}%
  \BibitemOpen
  \bibfield  {author} {\bibinfo {author} {\bibfnamefont {D.}~\bibnamefont
  {Chiaramello}}\ and\ \bibinfo {author} {\bibfnamefont {A.}~\bibnamefont
  {Nagar}},\ }\bibfield  {title} {\bibinfo {title} {{Faithful analytical
  effective-one-body waveform model for spin-aligned, moderately eccentric,
  coalescing black hole binaries}},\ }\href
  {https://doi.org/10.1103/PhysRevD.101.101501} {\bibfield  {journal} {\bibinfo
   {journal} {Phys. Rev. D}\ }\textbf {\bibinfo {volume} {101}},\ \bibinfo
  {pages} {101501} (\bibinfo {year} {2020})},\ \Eprint
  {https://arxiv.org/abs/2001.11736} {arXiv:2001.11736 [gr-qc]} \BibitemShut
  {NoStop}%
\bibitem [{\citenamefont {Nagar}\ \emph {et~al.}(2021)\citenamefont {Nagar},
  \citenamefont {Bonino},\ and\ \citenamefont {Rettegno}}]{Nagar:2021gss}%
  \BibitemOpen
  \bibfield  {author} {\bibinfo {author} {\bibfnamefont {A.}~\bibnamefont
  {Nagar}}, \bibinfo {author} {\bibfnamefont {A.}~\bibnamefont {Bonino}},\ and\
  \bibinfo {author} {\bibfnamefont {P.}~\bibnamefont {Rettegno}},\ }\bibfield
  {title} {\bibinfo {title} {{Effective one-body multipolar waveform model for
  spin-aligned, quasicircular, eccentric, hyperbolic black hole binaries}},\
  }\href {https://doi.org/10.1103/PhysRevD.103.104021} {\bibfield  {journal}
  {\bibinfo  {journal} {Phys. Rev. D}\ }\textbf {\bibinfo {volume} {103}},\
  \bibinfo {pages} {104021} (\bibinfo {year} {2021})},\ \Eprint
  {https://arxiv.org/abs/2101.08624} {arXiv:2101.08624 [gr-qc]} \BibitemShut
  {NoStop}%
\bibitem [{\citenamefont {Albanesi}\ \emph {et~al.}(2025)\citenamefont
  {Albanesi}, \citenamefont {Gamba}, \citenamefont {Bernuzzi}, \citenamefont
  {Fontbut{\'e}}, \citenamefont {Gonzalez},\ and\ \citenamefont
  {Nagar}}]{Albanesi:2025txj}%
  \BibitemOpen
  \bibfield  {author} {\bibinfo {author} {\bibfnamefont {S.}~\bibnamefont
  {Albanesi}}, \bibinfo {author} {\bibfnamefont {R.}~\bibnamefont {Gamba}},
  \bibinfo {author} {\bibfnamefont {S.}~\bibnamefont {Bernuzzi}}, \bibinfo
  {author} {\bibfnamefont {J.}~\bibnamefont {Fontbut{\'e}}}, \bibinfo {author}
  {\bibfnamefont {A.}~\bibnamefont {Gonzalez}},\ and\ \bibinfo {author}
  {\bibfnamefont {A.}~\bibnamefont {Nagar}},\ }\bibfield  {title} {\bibinfo
  {title} {{Effective-one-body modeling for generic compact binaries with
  arbitrary orbits}},\ }\href {https://doi.org/10.1103/3snf-w1x7} {\bibfield
  {journal} {\bibinfo  {journal} {Phys. Rev. D}\ }\textbf {\bibinfo {volume}
  {112}},\ \bibinfo {pages} {L121503} (\bibinfo {year} {2025})},\ \Eprint
  {https://arxiv.org/abs/2503.14580} {arXiv:2503.14580 [gr-qc]} \BibitemShut
  {NoStop}%
\bibitem [{\citenamefont {Nagar}\ and\ \citenamefont
  {Shah}(2016)}]{Nagar:2016ayt}%
  \BibitemOpen
  \bibfield  {author} {\bibinfo {author} {\bibfnamefont {A.}~\bibnamefont
  {Nagar}}\ and\ \bibinfo {author} {\bibfnamefont {A.}~\bibnamefont {Shah}},\
  }\bibfield  {title} {\bibinfo {title} {{Factorization and resummation: A new
  paradigm to improve gravitational wave amplitudes}},\ }\href
  {https://doi.org/10.1103/PhysRevD.94.104017} {\bibfield  {journal} {\bibinfo
  {journal} {Phys. Rev.}\ }\textbf {\bibinfo {volume} {D94}},\ \bibinfo {pages}
  {104017} (\bibinfo {year} {2016})},\ \Eprint
  {https://arxiv.org/abs/1606.00207} {arXiv:1606.00207 [gr-qc]} \BibitemShut
  {NoStop}%
\bibitem [{\citenamefont {Messina}\ \emph {et~al.}(2018)\citenamefont
  {Messina}, \citenamefont {Maldarella},\ and\ \citenamefont
  {Nagar}}]{Messina:2018ghh}%
  \BibitemOpen
  \bibfield  {author} {\bibinfo {author} {\bibfnamefont {F.}~\bibnamefont
  {Messina}}, \bibinfo {author} {\bibfnamefont {A.}~\bibnamefont
  {Maldarella}},\ and\ \bibinfo {author} {\bibfnamefont {A.}~\bibnamefont
  {Nagar}},\ }\bibfield  {title} {\bibinfo {title} {{Factorization and
  resummation: A new paradigm to improve gravitational wave amplitudes. II: the
  higher multipolar modes}},\ }\href
  {https://doi.org/10.1103/PhysRevD.97.084016} {\bibfield  {journal} {\bibinfo
  {journal} {Phys. Rev.}\ }\textbf {\bibinfo {volume} {D97}},\ \bibinfo {pages}
  {084016} (\bibinfo {year} {2018})},\ \Eprint
  {https://arxiv.org/abs/1801.02366} {arXiv:1801.02366 [gr-qc]} \BibitemShut
  {NoStop}%
\bibitem [{\citenamefont {Nagar}\ \emph {et~al.}(2019)\citenamefont {Nagar},
  \citenamefont {Pratten}, \citenamefont {Riemenschneider},\ and\ \citenamefont
  {Gamba}}]{Nagar:2019wds}%
  \BibitemOpen
  \bibfield  {author} {\bibinfo {author} {\bibfnamefont {A.}~\bibnamefont
  {Nagar}}, \bibinfo {author} {\bibfnamefont {G.}~\bibnamefont {Pratten}},
  \bibinfo {author} {\bibfnamefont {G.}~\bibnamefont {Riemenschneider}},\ and\
  \bibinfo {author} {\bibfnamefont {R.}~\bibnamefont {Gamba}},\ }\bibfield
  {title} {\bibinfo {title} {{A Multipolar Effective One Body Model for
  Non-Spinning Black Hole Binaries}},\ }\href@noop {} {\  (\bibinfo {year}
  {2019})},\ \Eprint {https://arxiv.org/abs/1904.09550} {arXiv:1904.09550
  [gr-qc]} \BibitemShut {NoStop}%
\bibitem [{\citenamefont {Nagar}\ \emph {et~al.}(2020)\citenamefont {Nagar},
  \citenamefont {Riemenschneider}, \citenamefont {Pratten}, \citenamefont
  {Rettegno},\ and\ \citenamefont {Messina}}]{Nagar:2020pcj}%
  \BibitemOpen
  \bibfield  {author} {\bibinfo {author} {\bibfnamefont {A.}~\bibnamefont
  {Nagar}}, \bibinfo {author} {\bibfnamefont {G.}~\bibnamefont
  {Riemenschneider}}, \bibinfo {author} {\bibfnamefont {G.}~\bibnamefont
  {Pratten}}, \bibinfo {author} {\bibfnamefont {P.}~\bibnamefont {Rettegno}},\
  and\ \bibinfo {author} {\bibfnamefont {F.}~\bibnamefont {Messina}},\
  }\bibfield  {title} {\bibinfo {title} {{Multipolar effective one body
  waveform model for spin-aligned black hole binaries}},\ }\href
  {https://doi.org/10.1103/PhysRevD.102.024077} {\bibfield  {journal} {\bibinfo
   {journal} {Phys. Rev. D}\ }\textbf {\bibinfo {volume} {102}},\ \bibinfo
  {pages} {024077} (\bibinfo {year} {2020})},\ \Eprint
  {https://arxiv.org/abs/2001.09082} {arXiv:2001.09082 [gr-qc]} \BibitemShut
  {NoStop}%
\bibitem [{\citenamefont {Rettegno}\ \emph {et~al.}(2026)\citenamefont
  {Rettegno}, \citenamefont {Placidi},\ and\ \citenamefont
  {Jain}}]{Rettegno:inprep}%
  \BibitemOpen
  \bibfield  {author} {\bibinfo {author} {\bibfnamefont {P.}~\bibnamefont
  {Rettegno}}, \bibinfo {author} {\bibfnamefont {A.}~\bibnamefont {Placidi}},\
  and\ \bibinfo {author} {\bibfnamefont {T.}~\bibnamefont {Jain}},\ }\bibfield
  {title} {\bibinfo {title} {{In preparation}}} (\bibinfo {year}
  {2026})\BibitemShut {NoStop}%
\bibitem [{\citenamefont {Albanesi}\ \emph {et~al.}(2022)\citenamefont
  {Albanesi}, \citenamefont {Placidi}, \citenamefont {Nagar}, \citenamefont
  {Orselli},\ and\ \citenamefont {Bernuzzi}}]{Albanesi:2022xge}%
  \BibitemOpen
  \bibfield  {author} {\bibinfo {author} {\bibfnamefont {S.}~\bibnamefont
  {Albanesi}}, \bibinfo {author} {\bibfnamefont {A.}~\bibnamefont {Placidi}},
  \bibinfo {author} {\bibfnamefont {A.}~\bibnamefont {Nagar}}, \bibinfo
  {author} {\bibfnamefont {M.}~\bibnamefont {Orselli}},\ and\ \bibinfo {author}
  {\bibfnamefont {S.}~\bibnamefont {Bernuzzi}},\ }\bibfield  {title} {\bibinfo
  {title} {{New avenue for accurate analytical waveforms and fluxes for
  eccentric compact binaries}},\ }\href
  {https://doi.org/10.1103/PhysRevD.105.L121503} {\bibfield  {journal}
  {\bibinfo  {journal} {Phys. Rev. D}\ }\textbf {\bibinfo {volume} {105}},\
  \bibinfo {pages} {L121503} (\bibinfo {year} {2022})},\ \Eprint
  {https://arxiv.org/abs/2203.16286} {arXiv:2203.16286 [gr-qc]} \BibitemShut
  {NoStop}%
\bibitem [{\citenamefont {Bernuzzi}\ \emph {et~al.}(2015)\citenamefont
  {Bernuzzi}, \citenamefont {Nagar}, \citenamefont {Dietrich},\ and\
  \citenamefont {Damour}}]{Bernuzzi:2014owa}%
  \BibitemOpen
  \bibfield  {author} {\bibinfo {author} {\bibfnamefont {S.}~\bibnamefont
  {Bernuzzi}}, \bibinfo {author} {\bibfnamefont {A.}~\bibnamefont {Nagar}},
  \bibinfo {author} {\bibfnamefont {T.}~\bibnamefont {Dietrich}},\ and\
  \bibinfo {author} {\bibfnamefont {T.}~\bibnamefont {Damour}},\ }\bibfield
  {title} {\bibinfo {title} {{Modeling the Dynamics of Tidally Interacting
  Binary Neutron Stars up to the Merger}},\ }\href
  {https://doi.org/10.1103/PhysRevLett.114.161103} {\bibfield  {journal}
  {\bibinfo  {journal} {Phys.Rev.Lett.}\ }\textbf {\bibinfo {volume} {114}},\
  \bibinfo {pages} {161103} (\bibinfo {year} {2015})},\ \Eprint
  {https://arxiv.org/abs/1412.4553} {arXiv:1412.4553 [gr-qc]} \BibitemShut
  {NoStop}%
\bibitem [{\citenamefont {Nagar}\ \emph {et~al.}(2018)\citenamefont {Nagar}
  \emph {et~al.}}]{Nagar:2018zoe}%
  \BibitemOpen
  \bibfield  {author} {\bibinfo {author} {\bibfnamefont {A.}~\bibnamefont
  {Nagar}} \emph {et~al.},\ }\bibfield  {title} {\bibinfo {title} {{Time-domain
  effective-one-body gravitational waveforms for coalescing compact binaries
  with nonprecessing spins, tides and self-spin effects}},\ }\href
  {https://doi.org/10.1103/PhysRevD.98.104052} {\bibfield  {journal} {\bibinfo
  {journal} {Phys. Rev.}\ }\textbf {\bibinfo {volume} {D98}},\ \bibinfo {pages}
  {104052} (\bibinfo {year} {2018})},\ \Eprint
  {https://arxiv.org/abs/1806.01772} {arXiv:1806.01772 [gr-qc]} \BibitemShut
  {NoStop}%
\bibitem [{\citenamefont {Akcay}\ \emph {et~al.}(2019)\citenamefont {Akcay},
  \citenamefont {Bernuzzi}, \citenamefont {Messina}, \citenamefont {Nagar},
  \citenamefont {Ortiz},\ and\ \citenamefont {Rettegno}}]{Akcay:2018yyh}%
  \BibitemOpen
  \bibfield  {author} {\bibinfo {author} {\bibfnamefont {S.}~\bibnamefont
  {Akcay}}, \bibinfo {author} {\bibfnamefont {S.}~\bibnamefont {Bernuzzi}},
  \bibinfo {author} {\bibfnamefont {F.}~\bibnamefont {Messina}}, \bibinfo
  {author} {\bibfnamefont {A.}~\bibnamefont {Nagar}}, \bibinfo {author}
  {\bibfnamefont {N.}~\bibnamefont {Ortiz}},\ and\ \bibinfo {author}
  {\bibfnamefont {P.}~\bibnamefont {Rettegno}},\ }\bibfield  {title} {\bibinfo
  {title} {{Effective-one-body multipolar waveform for tidally interacting
  binary neutron stars up to merger}},\ }\href
  {https://doi.org/10.1103/PhysRevD.99.044051} {\bibfield  {journal} {\bibinfo
  {journal} {Phys. Rev.}\ }\textbf {\bibinfo {volume} {D99}},\ \bibinfo {pages}
  {044051} (\bibinfo {year} {2019})},\ \Eprint
  {https://arxiv.org/abs/1812.02744} {arXiv:1812.02744 [gr-qc]} \BibitemShut
  {NoStop}%
\bibitem [{\citenamefont {Hinderer}\ \emph {et~al.}(2016)\citenamefont
  {Hinderer} \emph {et~al.}}]{Hinderer:2016eia}%
  \BibitemOpen
  \bibfield  {author} {\bibinfo {author} {\bibfnamefont {T.}~\bibnamefont
  {Hinderer}} \emph {et~al.},\ }\bibfield  {title} {\bibinfo {title} {{Effects
  of neutron-star dynamic tides on gravitational waveforms within the
  effective-one-body approach}},\ }\href
  {https://doi.org/10.1103/PhysRevLett.116.181101} {\bibfield  {journal}
  {\bibinfo  {journal} {Phys. Rev. Lett.}\ }\textbf {\bibinfo {volume} {116}},\
  \bibinfo {pages} {181101} (\bibinfo {year} {2016})},\ \Eprint
  {https://arxiv.org/abs/1602.00599} {arXiv:1602.00599 [gr-qc]} \BibitemShut
  {NoStop}%
\bibitem [{\citenamefont {Haberland}\ \emph {et~al.}(2025)\citenamefont
  {Haberland}, \citenamefont {Buonanno},\ and\ \citenamefont
  {Steinhoff}}]{Haberland:2025luz}%
  \BibitemOpen
  \bibfield  {author} {\bibinfo {author} {\bibfnamefont {M.}~\bibnamefont
  {Haberland}}, \bibinfo {author} {\bibfnamefont {A.}~\bibnamefont
  {Buonanno}},\ and\ \bibinfo {author} {\bibfnamefont {J.}~\bibnamefont
  {Steinhoff}},\ }\bibfield  {title} {\bibinfo {title} {{Modeling matter(s) in
  SEOBNRv5THM: Generating fast and accurate effective-one-body waveforms for
  spin-aligned binary neutron stars}},\ }\href
  {https://doi.org/10.1103/d3ns-h77x} {\bibfield  {journal} {\bibinfo
  {journal} {Phys. Rev. D}\ }\textbf {\bibinfo {volume} {112}},\ \bibinfo
  {pages} {084024} (\bibinfo {year} {2025})},\ \Eprint
  {https://arxiv.org/abs/2503.18934} {arXiv:2503.18934 [gr-qc]} \BibitemShut
  {NoStop}%
\bibitem [{\citenamefont {Haberland}\ and\ \citenamefont
  {Buonanno}(2026)}]{Haberland:2026xvj}%
  \BibitemOpen
  \bibfield  {author} {\bibinfo {author} {\bibfnamefont {M.}~\bibnamefont
  {Haberland}}\ and\ \bibinfo {author} {\bibfnamefont {A.}~\bibnamefont
  {Buonanno}},\ }\bibfield  {title} {\bibinfo {title} {{Speed and accuracy for
  long signals: Frequency-domain effective-one-body waveforms for compact
  binary coalescences}},\ }\href@noop {} {\  (\bibinfo {year} {2026})},\
  \Eprint {https://arxiv.org/abs/2606.02690} {arXiv:2606.02690 [gr-qc]}
  \BibitemShut {NoStop}%
\bibitem [{\citenamefont {Damour}\ and\ \citenamefont
  {Gopakumar}(2006)}]{Damour:2006tr}%
  \BibitemOpen
  \bibfield  {author} {\bibinfo {author} {\bibfnamefont {T.}~\bibnamefont
  {Damour}}\ and\ \bibinfo {author} {\bibfnamefont {A.}~\bibnamefont
  {Gopakumar}},\ }\bibfield  {title} {\bibinfo {title} {{Gravitational recoil
  during binary black hole coalescence using the effective one body
  approach}},\ }\href {https://doi.org/10.1103/PhysRevD.73.124006} {\bibfield
  {journal} {\bibinfo  {journal} {Phys. Rev.}\ }\textbf {\bibinfo {volume}
  {D73}},\ \bibinfo {pages} {124006} (\bibinfo {year} {2006})},\ \Eprint
  {https://arxiv.org/abs/gr-qc/0602117} {arXiv:gr-qc/0602117} \BibitemShut
  {NoStop}%
\bibitem [{\citenamefont {Bernuzzi}\ \emph {et~al.}(2012)\citenamefont
  {Bernuzzi}, \citenamefont {Nagar}, \citenamefont {Thierfelder},\ and\
  \citenamefont {Br{\"u}gmann}}]{Bernuzzi:2012ci}%
  \BibitemOpen
  \bibfield  {author} {\bibinfo {author} {\bibfnamefont {S.}~\bibnamefont
  {Bernuzzi}}, \bibinfo {author} {\bibfnamefont {A.}~\bibnamefont {Nagar}},
  \bibinfo {author} {\bibfnamefont {M.}~\bibnamefont {Thierfelder}},\ and\
  \bibinfo {author} {\bibfnamefont {B.}~\bibnamefont {Br{\"u}gmann}},\
  }\bibfield  {title} {\bibinfo {title} {{Tidal effects in binary neutron star
  coalescence}},\ }\href {https://doi.org/10.1103/PhysRevD.86.044030}
  {\bibfield  {journal} {\bibinfo  {journal} {Phys.Rev.}\ }\textbf {\bibinfo
  {volume} {D86}},\ \bibinfo {pages} {044030} (\bibinfo {year} {2012})},\
  \Eprint {https://arxiv.org/abs/1205.3403} {arXiv:1205.3403 [gr-qc]}
  \BibitemShut {NoStop}%
\bibitem [{\citenamefont {Gonzalez}\ \emph {et~al.}(2026)\citenamefont
  {Gonzalez}, \citenamefont {Bernuzzi}, \citenamefont {Rashti}, \citenamefont
  {Brandoli},\ and\ \citenamefont {Gamba}}]{Gonzalez:2025xba}%
  \BibitemOpen
  \bibfield  {author} {\bibinfo {author} {\bibfnamefont {A.}~\bibnamefont
  {Gonzalez}}, \bibinfo {author} {\bibfnamefont {S.}~\bibnamefont {Bernuzzi}},
  \bibinfo {author} {\bibfnamefont {A.}~\bibnamefont {Rashti}}, \bibinfo
  {author} {\bibfnamefont {F.}~\bibnamefont {Brandoli}},\ and\ \bibinfo
  {author} {\bibfnamefont {R.}~\bibnamefont {Gamba}},\ }\bibfield  {title}
  {\bibinfo {title} {{Black-hole{\textendash}neutron-star mergers: New
  numerical-relativity simulations and multipolar effective-one-body model with
  spin precession and eccentricity}},\ }\href
  {https://doi.org/10.1103/n7hg-cc2l} {\bibfield  {journal} {\bibinfo
  {journal} {Phys. Rev. D}\ }\textbf {\bibinfo {volume} {113}},\ \bibinfo
  {pages} {124032} (\bibinfo {year} {2026})},\ \Eprint
  {https://arxiv.org/abs/2507.00113} {arXiv:2507.00113 [gr-qc]} \BibitemShut
  {NoStop}%
\bibitem [{\citenamefont {Morras}\ \emph {et~al.}(2025)\citenamefont {Morras},
  \citenamefont {Pratten},\ and\ \citenamefont {Schmidt}}]{Morras:2025nlp}%
  \BibitemOpen
  \bibfield  {author} {\bibinfo {author} {\bibfnamefont {G.}~\bibnamefont
  {Morras}}, \bibinfo {author} {\bibfnamefont {G.}~\bibnamefont {Pratten}},\
  and\ \bibinfo {author} {\bibfnamefont {P.}~\bibnamefont {Schmidt}},\
  }\bibfield  {title} {\bibinfo {title} {{Improved post-Newtonian waveform
  model for inspiralling precessing-eccentric compact binaries}},\ }\href
  {https://doi.org/10.1103/PhysRevD.111.084052} {\bibfield  {journal} {\bibinfo
   {journal} {Phys. Rev. D}\ }\textbf {\bibinfo {volume} {111}},\ \bibinfo
  {pages} {084052} (\bibinfo {year} {2025})},\ \Eprint
  {https://arxiv.org/abs/2502.03929} {arXiv:2502.03929 [gr-qc]} \BibitemShut
  {NoStop}%
\bibitem [{\citenamefont {Morras}\ \emph
  {et~al.}(2026{\natexlab{b}})\citenamefont {Morras}, \citenamefont {Pratten},
  \citenamefont {Schmidt},\ and\ \citenamefont {Buonanno}}]{Morras:2026fho}%
  \BibitemOpen
  \bibfield  {author} {\bibinfo {author} {\bibfnamefont {G.}~\bibnamefont
  {Morras}}, \bibinfo {author} {\bibfnamefont {G.}~\bibnamefont {Pratten}},
  \bibinfo {author} {\bibfnamefont {P.}~\bibnamefont {Schmidt}},\ and\ \bibinfo
  {author} {\bibfnamefont {A.}~\bibnamefont {Buonanno}},\ }\bibfield  {title}
  {\bibinfo {title} {{Post-Newtonian inspiral waveform model for eccentric
  precessing binaries with higher-order modes and matter effects}},\ }\href
  {https://doi.org/10.1103/lxtg-6psv} {\bibfield  {journal} {\bibinfo
  {journal} {Phys. Rev. D}\ }\textbf {\bibinfo {volume} {114}},\ \bibinfo
  {pages} {044032} (\bibinfo {year} {2026}{\natexlab{b}})},\ \Eprint
  {https://arxiv.org/abs/2604.11903} {arXiv:2604.11903 [gr-qc]} \BibitemShut
  {NoStop}%
\bibitem [{\citenamefont {Abbott}\ \emph {et~al.}(2017)\citenamefont {Abbott}
  \emph {et~al.}}]{TheLIGOScientific:2017qsa}%
  \BibitemOpen
  \bibfield  {author} {\bibinfo {author} {\bibfnamefont {B.~P.}\ \bibnamefont
  {Abbott}} \emph {et~al.} (\bibinfo {collaboration} {Virgo, LIGO
  Scientific}),\ }\bibfield  {title} {\bibinfo {title} {{GW170817: Observation
  of Gravitational Waves from a Binary Neutron Star Inspiral}},\ }\href
  {https://doi.org/10.1103/PhysRevLett.119.161101} {\bibfield  {journal}
  {\bibinfo  {journal} {Phys. Rev. Lett.}\ }\textbf {\bibinfo {volume} {119}},\
  \bibinfo {pages} {161101} (\bibinfo {year} {2017})},\ \Eprint
  {https://arxiv.org/abs/1710.05832} {arXiv:1710.05832 [gr-qc]} \BibitemShut
  {NoStop}%
\bibitem [{\citenamefont {Peters}(1964)}]{Peters:1964zz}%
  \BibitemOpen
  \bibfield  {author} {\bibinfo {author} {\bibfnamefont {P.~C.}\ \bibnamefont
  {Peters}},\ }\bibfield  {title} {\bibinfo {title} {{Gravitational Radiation
  and the Motion of Two Point Masses}},\ }\href
  {https://doi.org/10.1103/PhysRev.136.B1224} {\bibfield  {journal} {\bibinfo
  {journal} {Phys. Rev.}\ }\textbf {\bibinfo {volume} {136}},\ \bibinfo {pages}
  {B1224} (\bibinfo {year} {1964})}\BibitemShut {NoStop}%
\bibitem [{\citenamefont {Branchesi}\ \emph {et~al.}(2023)\citenamefont
  {Branchesi} \emph {et~al.}}]{Branchesi:2023mws}%
  \BibitemOpen
  \bibfield  {author} {\bibinfo {author} {\bibfnamefont {M.}~\bibnamefont
  {Branchesi}} \emph {et~al.},\ }\bibfield  {title} {\bibinfo {title} {{Science
  with the Einstein Telescope: a comparison of different designs}},\ }\href
  {https://doi.org/10.1088/1475-7516/2023/07/068} {\bibfield  {journal}
  {\bibinfo  {journal} {JCAP}\ }\textbf {\bibinfo {volume} {07}},\ \bibinfo
  {pages} {068}},\ \Eprint {https://arxiv.org/abs/2303.15923} {arXiv:2303.15923
  [gr-qc]} \BibitemShut {NoStop}%
\bibitem [{\citenamefont {Lindblom}\ \emph {et~al.}(2008)\citenamefont
  {Lindblom}, \citenamefont {Owen},\ and\ \citenamefont
  {Brown}}]{Lindblom:2008cm}%
  \BibitemOpen
  \bibfield  {author} {\bibinfo {author} {\bibfnamefont {L.}~\bibnamefont
  {Lindblom}}, \bibinfo {author} {\bibfnamefont {B.~J.}\ \bibnamefont {Owen}},\
  and\ \bibinfo {author} {\bibfnamefont {D.~A.}\ \bibnamefont {Brown}},\
  }\bibfield  {title} {\bibinfo {title} {{Model Waveform Accuracy Standards for
  Gravitational Wave Data Analysis}},\ }\href
  {https://doi.org/10.1103/PhysRevD.78.124020} {\bibfield  {journal} {\bibinfo
  {journal} {Phys.Rev.}\ }\textbf {\bibinfo {volume} {D78}},\ \bibinfo {pages}
  {124020} (\bibinfo {year} {2008})},\ \Eprint
  {https://arxiv.org/abs/0809.3844} {arXiv:0809.3844 [gr-qc]} \BibitemShut
  {NoStop}%
\bibitem [{\citenamefont {Ye}\ \emph {et~al.}(2020)\citenamefont {Ye},
  \citenamefont {Fong}, \citenamefont {Kremer}, \citenamefont {Rodriguez},
  \citenamefont {Chatterjee}, \citenamefont {Fragione},\ and\ \citenamefont
  {Rasio}}]{Ye:2019xvf}%
  \BibitemOpen
  \bibfield  {author} {\bibinfo {author} {\bibfnamefont {C.~S.}\ \bibnamefont
  {Ye}}, \bibinfo {author} {\bibfnamefont {W.-f.}\ \bibnamefont {Fong}},
  \bibinfo {author} {\bibfnamefont {K.}~\bibnamefont {Kremer}}, \bibinfo
  {author} {\bibfnamefont {C.~L.}\ \bibnamefont {Rodriguez}}, \bibinfo {author}
  {\bibfnamefont {S.}~\bibnamefont {Chatterjee}}, \bibinfo {author}
  {\bibfnamefont {G.}~\bibnamefont {Fragione}},\ and\ \bibinfo {author}
  {\bibfnamefont {F.~A.}\ \bibnamefont {Rasio}},\ }\bibfield  {title} {\bibinfo
  {title} {{On the Rate of Neutron Star Binary Mergers from Globular
  Clusters}},\ }\href {https://doi.org/10.3847/2041-8213/ab5dc5} {\bibfield
  {journal} {\bibinfo  {journal} {Astrophys. J. Lett.}\ }\textbf {\bibinfo
  {volume} {888}},\ \bibinfo {pages} {L10} (\bibinfo {year} {2020})},\ \Eprint
  {https://arxiv.org/abs/1910.10740} {arXiv:1910.10740 [astro-ph.HE]}
  \BibitemShut {NoStop}%
\bibitem [{\citenamefont {Gamba}\ and\ \citenamefont
  {Bernuzzi}(2022)}]{Gamba:2022mgx}%
  \BibitemOpen
  \bibfield  {author} {\bibinfo {author} {\bibfnamefont {R.}~\bibnamefont
  {Gamba}}\ and\ \bibinfo {author} {\bibfnamefont {S.}~\bibnamefont
  {Bernuzzi}},\ }\bibfield  {title} {\bibinfo {title} {{Resonant tides in
  binary neutron star mergers: analytical-numerical relativity study}},\
  }\href@noop {} {\  (\bibinfo {year} {2022})},\ \Eprint
  {https://arxiv.org/abs/2207.13106} {arXiv:2207.13106 [gr-qc]} \BibitemShut
  {NoStop}%
\bibitem [{\citenamefont {Gold}\ \emph {et~al.}(2012)\citenamefont {Gold},
  \citenamefont {Bernuzzi}, \citenamefont {Thierfelder}, \citenamefont
  {Br{\"u}gmann},\ and\ \citenamefont {Pretorius}}]{Gold:2011df}%
  \BibitemOpen
  \bibfield  {author} {\bibinfo {author} {\bibfnamefont {R.}~\bibnamefont
  {Gold}}, \bibinfo {author} {\bibfnamefont {S.}~\bibnamefont {Bernuzzi}},
  \bibinfo {author} {\bibfnamefont {M.}~\bibnamefont {Thierfelder}}, \bibinfo
  {author} {\bibfnamefont {B.}~\bibnamefont {Br{\"u}gmann}},\ and\ \bibinfo
  {author} {\bibfnamefont {F.}~\bibnamefont {Pretorius}},\ }\bibfield  {title}
  {\bibinfo {title} {{Eccentric binary neutron star mergers}},\ }\href
  {https://doi.org/10.1103/PhysRevD.86.121501} {\bibfield  {journal} {\bibinfo
  {journal} {Phys.Rev.}\ }\textbf {\bibinfo {volume} {D86}},\ \bibinfo {pages}
  {121501} (\bibinfo {year} {2012})},\ \Eprint
  {https://arxiv.org/abs/1109.5128} {arXiv:1109.5128 [gr-qc]} \BibitemShut
  {NoStop}%
\bibitem [{\citenamefont {Chirenti}\ \emph {et~al.}(2017)\citenamefont
  {Chirenti}, \citenamefont {Gold},\ and\ \citenamefont
  {Miller}}]{Chirenti:2016xys}%
  \BibitemOpen
  \bibfield  {author} {\bibinfo {author} {\bibfnamefont {C.}~\bibnamefont
  {Chirenti}}, \bibinfo {author} {\bibfnamefont {R.}~\bibnamefont {Gold}},\
  and\ \bibinfo {author} {\bibfnamefont {M.~C.}\ \bibnamefont {Miller}},\
  }\bibfield  {title} {\bibinfo {title} {{Gravitational waves from f-modes
  excited by the inspiral of highly eccentric neutron star binaries}},\ }\href
  {https://doi.org/10.3847/1538-4357/aa5ebb} {\bibfield  {journal} {\bibinfo
  {journal} {Astrophys. J.}\ }\textbf {\bibinfo {volume} {837}},\ \bibinfo
  {pages} {67} (\bibinfo {year} {2017})},\ \Eprint
  {https://arxiv.org/abs/1612.07097} {arXiv:1612.07097 [astro-ph.HE]}
  \BibitemShut {NoStop}%
\bibitem [{\citenamefont {Harris}\ \emph {et~al.}(2020)\citenamefont {Harris}
  \emph {et~al.}}]{Harris:2020xlr}%
  \BibitemOpen
  \bibfield  {author} {\bibinfo {author} {\bibfnamefont {C.~R.}\ \bibnamefont
  {Harris}} \emph {et~al.},\ }\bibfield  {title} {\bibinfo {title} {{Array
  programming with NumPy}},\ }\href {https://doi.org/10.1038/s41586-020-2649-2}
  {\bibfield  {journal} {\bibinfo  {journal} {Nature}\ }\textbf {\bibinfo
  {volume} {585}},\ \bibinfo {pages} {357} (\bibinfo {year} {2020})},\ \Eprint
  {https://arxiv.org/abs/2006.10256} {arXiv:2006.10256 [cs.MS]} \BibitemShut
  {NoStop}%
\bibitem [{\citenamefont {Virtanen}\ \emph {et~al.}(2020)\citenamefont
  {Virtanen} \emph {et~al.}}]{Virtanen:2019joe}%
  \BibitemOpen
  \bibfield  {author} {\bibinfo {author} {\bibfnamefont {P.}~\bibnamefont
  {Virtanen}} \emph {et~al.},\ }\bibfield  {title} {\bibinfo {title} {{SciPy
  1.0--Fundamental Algorithms for Scientific Computing in Python}},\ }\href
  {https://doi.org/10.1038/s41592-019-0686-2} {\bibfield  {journal} {\bibinfo
  {journal} {Nature Meth.}\ }\textbf {\bibinfo {volume} {17}},\ \bibinfo
  {pages} {261} (\bibinfo {year} {2020})},\ \Eprint
  {https://arxiv.org/abs/1907.10121} {arXiv:1907.10121 [cs.MS]} \BibitemShut
  {NoStop}%
\bibitem [{\citenamefont {Hunter}(2007)}]{Hunter:2007ouj}%
  \BibitemOpen
  \bibfield  {author} {\bibinfo {author} {\bibfnamefont {J.~D.}\ \bibnamefont
  {Hunter}},\ }\bibfield  {title} {\bibinfo {title} {{Matplotlib: A 2D Graphics
  Environment}},\ }\href {https://doi.org/10.1109/MCSE.2007.55} {\bibfield
  {journal} {\bibinfo  {journal} {Comput. Sci. Eng.}\ }\textbf {\bibinfo
  {volume} {9}},\ \bibinfo {pages} {90} (\bibinfo {year} {2007})}\BibitemShut
  {NoStop}%
\bibitem [{\citenamefont {{The TEOBResumS team}}(2026)}]{PyART}%
  \BibitemOpen
  \bibfield  {author} {\bibinfo {author} {\bibnamefont {{The TEOBResumS
  team}}},\ }\href@noop {} {\bibinfo {title} {{PyART: Python Analytical
  Relativity Toolkit}}},\ \bibinfo {howpublished}
  {\url{https://github.com/RoxGamba/PyART}} (\bibinfo {year}
  {2026})\BibitemShut {NoStop}%
\bibitem [{\citenamefont {Nitz}\ \emph {et~al.}(2025)\citenamefont {Nitz} \emph
  {et~al.}}]{pycbc}%
  \BibitemOpen
  \bibfield  {author} {\bibinfo {author} {\bibfnamefont {A.}~\bibnamefont
  {Nitz}} \emph {et~al.},\ }\href@noop {} {\bibinfo {title} {{gwastro/pycbc:
  PyCBC Release v2.9.0}}},\ \bibinfo {howpublished}
  {\url{https://github.com/gwastro/pycbc}} (\bibinfo {year} {2025})\BibitemShut
  {NoStop}%
\bibitem [{\citenamefont {{LIGO Scientific Collaboration}}(2018)}]{lalsuite}%
  \BibitemOpen
  \bibfield  {author} {\bibinfo {author} {\bibnamefont {{LIGO Scientific
  Collaboration}}},\ }\href {https://doi.org/10.7935/GT1W-FZ16} {\bibinfo
  {title} {{LIGO} {A}lgorithm {L}ibrary - {LALS}uite}},\ \bibinfo
  {howpublished} {free software (GPL)} (\bibinfo {year} {2018})\BibitemShut
  {NoStop}%
\bibitem [{\citenamefont {Wette}(2020)}]{Wette:2020air}%
  \BibitemOpen
  \bibfield  {author} {\bibinfo {author} {\bibfnamefont {K.}~\bibnamefont
  {Wette}},\ }\bibfield  {title} {\bibinfo {title} {{SWIGLAL: Python and Octave
  interfaces to the LALSuite gravitational-wave data analysis libraries}},\
  }\href {https://doi.org/10.1016/j.softx.2020.100634} {\bibfield  {journal}
  {\bibinfo  {journal} {SoftwareX}\ }\textbf {\bibinfo {volume} {12}},\
  \bibinfo {pages} {100634} (\bibinfo {year} {2020})},\ \Eprint
  {https://arxiv.org/abs/2012.09552} {arXiv:2012.09552 [astro-ph.IM]}
  \BibitemShut {NoStop}%
\bibitem [{\citenamefont {Mihaylov}\ \emph {et~al.}(2025)\citenamefont
  {Mihaylov}, \citenamefont {Ossokine}, \citenamefont {Buonanno}, \citenamefont
  {Estelles}, \citenamefont {Pompili}, \citenamefont {P\"urrer},\ and\
  \citenamefont {Ramos-Buades}}]{Mihaylov:2023bkc}%
  \BibitemOpen
  \bibfield  {author} {\bibinfo {author} {\bibfnamefont {D.~P.}\ \bibnamefont
  {Mihaylov}}, \bibinfo {author} {\bibfnamefont {S.}~\bibnamefont {Ossokine}},
  \bibinfo {author} {\bibfnamefont {A.}~\bibnamefont {Buonanno}}, \bibinfo
  {author} {\bibfnamefont {H.}~\bibnamefont {Estelles}}, \bibinfo {author}
  {\bibfnamefont {L.}~\bibnamefont {Pompili}}, \bibinfo {author} {\bibfnamefont
  {M.}~\bibnamefont {P\"urrer}},\ and\ \bibinfo {author} {\bibfnamefont
  {A.}~\bibnamefont {Ramos-Buades}},\ }\bibfield  {title} {\bibinfo {title}
  {{pySEOBNR: a software package for the next generation of effective-one-body
  multipolar waveform models}},\ }\href
  {https://doi.org/10.1016/j.softx.2025.102080} {\bibfield  {journal} {\bibinfo
   {journal} {SoftwareX}\ }\textbf {\bibinfo {volume} {30}},\ \bibinfo {pages}
  {102080} (\bibinfo {year} {2025})},\ \Eprint
  {https://arxiv.org/abs/2303.18203} {arXiv:2303.18203 [gr-qc]} \BibitemShut
  {NoStop}%
\bibitem [{\citenamefont {de~Andrade}\ \emph {et~al.}(2001)\citenamefont
  {de~Andrade}, \citenamefont {Blanchet},\ and\ \citenamefont
  {Faye}}]{deAndrade:2000gf}%
  \BibitemOpen
  \bibfield  {author} {\bibinfo {author} {\bibfnamefont {V.~C.}\ \bibnamefont
  {de~Andrade}}, \bibinfo {author} {\bibfnamefont {L.}~\bibnamefont
  {Blanchet}},\ and\ \bibinfo {author} {\bibfnamefont {G.}~\bibnamefont
  {Faye}},\ }\bibfield  {title} {\bibinfo {title} {{Third postNewtonian
  dynamics of compact binaries: Noetherian conserved quantities and equivalence
  between the harmonic coordinate and ADM Hamiltonian formalisms}},\ }\href
  {https://doi.org/10.1088/0264-9381/18/5/301} {\bibfield  {journal} {\bibinfo
  {journal} {Class. Quant. Grav.}\ }\textbf {\bibinfo {volume} {18}},\ \bibinfo
  {pages} {753} (\bibinfo {year} {2001})},\ \Eprint
  {https://arxiv.org/abs/gr-qc/0011063} {arXiv:gr-qc/0011063} \BibitemShut
  {NoStop}%
\end{thebibliography}%
\end{document}